\documentclass{main}

\usepackage{fancyhdr}
\usepackage{subcaption}
\usepackage[font=footnotesize]{caption}
\usepackage{amsmath}
\usepackage{amssymb}
\usepackage{doi}
\usepackage{xurl}
\usepackage{xspace}

\DeclareUnicodeCharacter{2212}{\ensuremath{-}}

\newcommand{\dint}{{\rm d}}
\newcommand{\xpom}{x_{I\!\!P}}
\newcommand{\sartre}{Sar\emph{t}re\xspace}

\begin{document}

\title{\Large Photon transverse momentum and interference in exclusive $J/\psi$ and $\phi$ photoproduction in ultra-peripheral collisions with the \sartre\ event generator}
\author{Tobias Toll \footnote{tobiastoll@iitd.ac.in}, Vaidehi Nattoja \footnote{phz228021@iitd.ac.in} }
\address{
Indian Institute of Technology Delhi, Hauz Khas, New Delhi 110016, India
}

\maketitle
\begin{abstract}
In ultra-peripheral collisions (UPCs), exclusive vector meson photoproduction is one of the cleanest probes of the gluon density at small $x$ in protons and nuclei. A complete description has to include the transverse momentum of the photon and, for identical beams, the interference between the amplitudes in which either beam particle radiates the photon. We present an implementation of exclusive $J/\psi$ and $\phi$ photoproduction in UPCs in the \sartre event generator that includes these effects at the amplitude level, with the interference for identical beams, for nucleus--nucleus, proton--nucleus and proton--proton collisions. The amplitude is evaluated in coordinate space, with the photon field and the dipole amplitude given by the species of the two beam particles. In Pb+Pb collisions the interference lowers the coherent spectrum at the smallest $p_T^2$ by up to a factor of two, also at forward rapidity, and the photon transverse momentum smears out the diffractive minima. For $J/\psi$ with the MZ dipole parameters, the calculation agrees near midrapidity with the ATLAS data at $\sqrt{s_{NN}}=5.36$ TeV. Depending on the parameter set and the ultra-peripheral condition, it lies 35-75\% above the ALICE midrapidity cross section at 2.76 TeV and 15-50\% above it at 5.02 TeV. It reproduces the shape of the LHCb transverse-momentum spectrum at 5.02~TeV, including the diffractive minimum. We also show how the nuclear radius, the ultra-peripheral condition, and the charm-quark mass affect the result for two dipole parametrisations. For Au+Au collisions at $\sqrt{s_{NN}}=200$~GeV the dipole amplitude has to be extrapolated beyond $\xpom=0.01$. The coherent cross section with a forward neutron agrees with PHENIX, and adding incoherent production keeps the calculation within $1.5\sigma$ of it. Compared with STAR, the calculation describes the incoherent spectrum without any normalisation, and the shape of the coherent spectrum apart from the depth of the first diffractive minimum. For proton targets, the calculation describes the ALICE p+Pb data, and with the MZ parameters the LHCb p+p data at 7 and 13~TeV to within about 10\%. Refitting only the strange-quark mass to HERA $\phi$ photoproduction, the calculation also describes coherent $\phi$ production measured by CMS in Pb+Pb collisions at 5.36~TeV very well.
\end{abstract}


\section{Introduction}
\label{sec:intro}
In ultra-peripheral collisions (UPC) at hadron colliders such as the large hadron collider (LHC) or the relativistic heavy-ion collider (RHIC), the colliding protons or nuclei pass by each other at an impact parameter which is larger than the beam-particles' combined radii. In such large impact parameters, strong-force interactions are suppressed, and instead the long-range electromagnetic interaction dominates. Therefore, these interactions are at a quantum level described by photon exchange between the beam particles, with a photon flux which goes like the square of the photon-emitting hadron's charge, and thus give rise to the same deep inelastic scattering (DIS) phenomena that are found at lepton-hadron colliders, such as HERA, or the future electron-ion collider (EIC) and Large Hadron-electron collider (LHeC). The caveat is that at these large impact parameters, the photon's virtuality is near naught, and can therefore not provide a perturbative scale for the interaction. Such a scale must instead be found in the final state.

A remarkably clean process for studying perturbative QCD at small $x$ is that of exclusive diffraction of heavy vector mesons. In these interactions one of the two beam-particles emits a pseudo-real photon which splits into a $q\bar q$ colour dipole, while the other beam particle emits a so-called pomeron, a colourless combination of gluons, which interacts with the colour dipole, and turns it into a vector meson. At small $x$, the lifetime of the dipole is much longer than the interaction time, and thus the process factorises. Due to the large energies available at the LHC, these interactions reach a similar photon-target energy as was available at HERA for $A+A$ collisions, and larger energies at $p+A$ or $p+p$ collisions, enabling pomeron momentum fractions $\xpom$ to reach values as low as $10^{-5}$ in heavy nuclear collisions. The colourless exchange results in a rapidity gap $\Delta y$ in the detector, without any hadronic activity in a region $\Delta y\sim \log(1/\xpom)$, which is the reason these processes are so clean: there is only one particle produced in the central detector, which undergoes a subsequent two-particle decay.

This process is not only clean, it is an excellent testing ground for investigating a saturated state of matter, known as the Colour Glass Condensate (CGC). At small values of $x$, the gluon wave functions begin to overlap, which leads to the phenomenon of saturation. This can be studied in systems where the saturation scale $Q_S$ becomes perturbative. Due to the Lorentz contraction of the gluonic wave function in dense targets, a heavy nucleus gives an oomph to the saturation scale $Q_S^2\propto A^{1/3}$. Further, in diffraction the cross section is proportional to the target's gluon density \emph{squared}.

There are two classes of diffractive events: coherent and incoherent. As the exchanged pomeron has the quantum numbers of the vacuum, the target stays intact in the interaction, and in coherent events the dipole interacts with the entire target coherently. In incoherent diffraction, the dipole interacts with a subsection of the target which results in an excitation, which leads to the target subsequently de-exciting, either by emitting one or many particles, or by breaking up. In the Good-Walker picture, the coherent cross section is given by the square of the first moment of interaction amplitudes, while the incoherent cross section is given by the amplitude's variance. The coherent cross section thus contains information about the target's average geometry, while the incoherent cross section encodes event-by-event gluon fluctuations inside the target.

All this is true in any diffractive event. However, there is a  phenomenon that makes the coherent interaction in UPC unique: quantum interference between the beam particles. Since the initial state and the final state of the target are identical, there is no way to measure which of the beam particles was the target and which emitted the photon, and therefore these processes have to be added at the level of their quantum amplitudes: they interfere. This interference is destructive at small transverse momenta $p_T$ of the final state, most strongly at small rapidities. It becomes constructive at somewhat larger $p_T$ and quickly averages out after that.

At lepton--hadron colliders, exclusive diffraction gives direct access to the Mandelstam $t$-variable. This is useful, as $t=-\Delta^2$, where $\vec \Delta$ is the pomeron's transverse momentum which is the Fourier conjugate of the impact parameter between the dipole and the target. The $t$-spectrum thus contains information about the target's transverse geometry. However, due to the interference in UPC, $\Delta$ is no longer an observable, and neither is the photon's transverse momentum $\vec k$. Only their sum,  the vector meson's transverse momentum $\vec p_T=\vec \Delta+\vec k$, is an observable. For incoherent diffraction, the interference is suppressed, and $t$ and $k_T$ become in principle observable. The coherent cross section completely dominates at small $p_T$ while the incoherent cross section dominates at large $p_T$.

UPC is currently a vibrant field of experimental and theoretical progress, and there is a growing rich set of measurements from ALICE~\protect\cite{ALICE:2021gpt,ALICE:2019tqa,ALICE:2021tyx,ALICE:2013wjo,ALICE:2012yye,ALICE:2026mlg,ALICE:2018oyo,ALICE:2014eof,ALICE:2023mfc}, CMS~\protect\cite{CMS:2023snh,CMS:2016itn,CMS:2025lsm}, ATLAS~\protect\cite{ATLAS:2025aav}, and LHCb~\protect\cite{LHCb:2022ahs,LHCb:2014acg,LHCb:2024pcz}  at the LHC and from STAR~\protect\cite{Schmidke:2021upc,STAR:2023vvb} and PHENIX~\protect\cite{PHENIX:2009xtn} at RHIC. In this paper we present an implementation of all these phenomena in the \sartre event generator framework \cite{Toll:2012mb,Toll:2013gda}, including the amplitude level interference and photon $k_T$ terms (in an earlier version of \sartre, these were not implemented). We also have an implementation of an effective strange-quark mass which enables us to describe $\phi$-mesons in the final state. Other event generators also describe UPC physics, in particular the widely used STARlight generator~\cite{Klein:2016yzr}, which includes the interference terms and uses a $W$-slope parametrisation for the photon-target cross section, with different Mandelstam-$t$ form factors for the coherent and incoherent interactions. What makes \sartre\ unique is its combination of  amplitude-level, impact parameter-dependent dipole amplitudes with saturation and configuration averaging, inside an event generator with a fully implemented Good-Walker calculation of the coherent and incoherent cross sections. This also lends itself naturally to different kinds of nucleon and subnucleon gluon configurations, such as subnucleon hotspots in the target.

This paper is organised as follows: In the next section we describe the theoretical framework of the dipole model and how the differential cross section is calculated, and how it is implemented in \sartre. In section \ref{sec:results} we show comparisons to data from all LHC and RHIC experiments. We show results from different parametrisations of the dipole model as well as variations of it, for exclusive $J/\psi$ and $\phi$ production. We finish with conclusions and outlook.

\section{Theoretical Framework}
\label{sec:theory}

\subsection{Exclusive diffraction in the dipole model}

\begin{figure}[htp]
    \centering
    \includegraphics[width=0.42\linewidth]{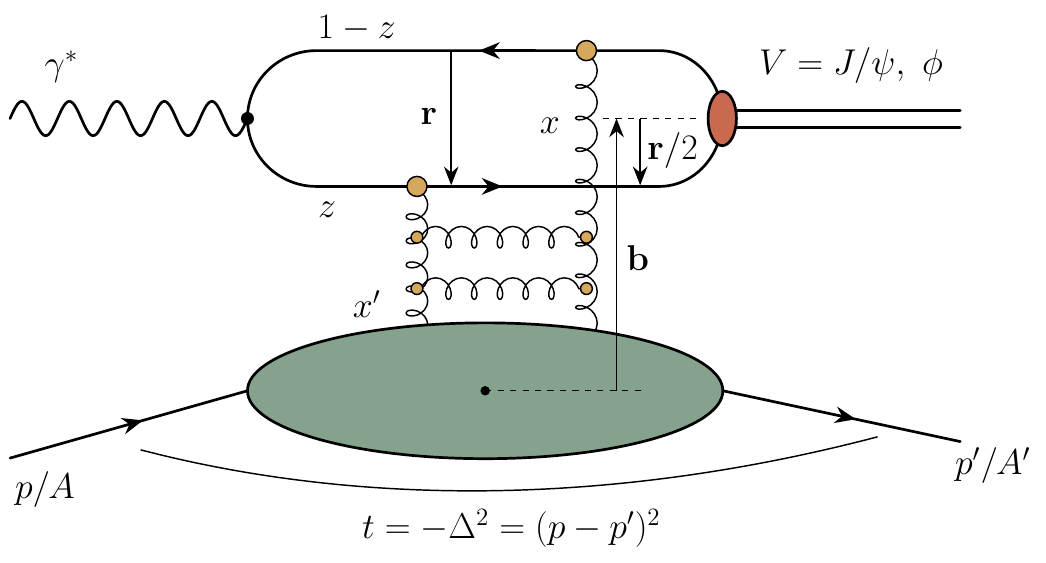}
    \caption{Exclusive vector meson production in the dipole picture. The
    photon fluctuates into a $q\bar q$ dipole of transverse size
    $\mathbf{r}$, which scatters off the target at impact parameter
    $\mathbf{b}$ and forms the vector meson $V$.}
    \label{fig:dipole}
\end{figure}

In the dipole picture~\cite{Kowalski:2006hc} (Fig.~\ref{fig:dipole}), long before the photon reaches the target, it separates into a colour-neutral $q\bar q$ pair. After elastically scattering off the target, the pair recombines into the vector meson. The amplitude for the dipole-target interaction is:
\begin{equation} \mathcal{A}_{T,L}^{\gamma^*p \to Vp}(x,Q,\Delta) = i\int \mathrm{d}^2\mathbf{r}\int_{0}^{1}\frac{\mathrm{d}z}{4\pi}\int \mathrm{d}^2\mathbf{b}\; (\Psi_V^*\Psi)_{T,L}\,e^{-i\left[\mathbf{b}-\left(\tfrac12-z\right)\mathbf{r}\right]\cdot\boldsymbol{\Delta}}\,2N(\mathbf{r},\mathbf{b},x)
\label{eq:dipoleamp}
\end{equation}

where $\mathbf{r}$ is the transverse size of the dipole, $z$ the fraction of the photon's longitudinal momentum taken by the quark, $\mathbf{b}$ is the impact parameter, and $\boldsymbol{\Delta}$ denotes the momentum transfer, with $t=-\Delta^2$. $\mathbf{b}$ and $\mathbf{\Delta}$ are Fourier conjugates. $(\Psi_V^*\Psi)_{T,L}$ is the overlap of the photon and vector-meson light-cone wave functions. We use the Boosted Gaussian $J/\psi$ wave function \cite{Kowalski:2006hc}.
The dipole--target cross section per unit impact parameter is $2N\equiv\mathrm{d}\sigma_{q\bar q}/\mathrm{d}^2\mathbf{b}$, and it is twice the imaginary part of the dipole scattering amplitude~\cite{Golec-Biernat:1999qor}.

The dipole model assumes that the dipole's lifetime is much longer than the interaction time. The amount of fluctuations in an interaction is given by:
\begin{eqnarray}
    \frac{\Delta r}{r}\approx2m_p x r_p
    \label{eq:xvar}
\end{eqnarray}
which must be much smaller than 1. The proton mass is $m_p$, and $r_p$ is the proton's radius. With $r_p\sim0.6$ fm, allowing for a 5\% variation limits $x$ to $x\lesssim 0.01$ for proton targets, which the dipole model has been fitted to.

We employ the impact-parameter dependent saturation model (IPsat, also known as bSat) for $N$~\cite{Kowalski:2003hm,Kowalski:2006hc},
\begin{equation}
    N(r,b,x)=1-\exp\left(-\frac{\pi^2}{2N_c}\,r^2\alpha_s(\mu^2)\,xg(x,\mu^2)\,T_p(b)\right), \quad T_p(b)=\frac{1}{2\pi B_p}\exp\left(-\frac{b^2}{2B_p}\right)
\label{eq:bsat}
\end{equation}
with $\mu^2=\mu_0^2+C/r^2$ and the gluon density at the initial scale, $xg(x,\mu_0^2)=A_g x^{-\lambda_g}(1-x)^{5.6}$, evolved with DGLAP. There are several fits to HERA data of the parameters $A_g$, $\lambda_g$, $C$, $\mu_0$, $B_p$, and $m_c$ \cite{Mantysaari:2018nng,Sambasivam:2019gdd,Kowalski:2006hc}. In this paper, we compare the MZ~\cite{Mantysaari:2018nng} and STU~\cite{Sambasivam:2019gdd} fits to combined HERA data.

\subsection{Nuclear targets}
We suppose that for a nucleus the dipole scatters independently off each nucleon. This leads to the Glauber--Gribov picture~\cite{Kowalski:2003hm}
\begin{equation}
    N_A=1-\exp\left(-\frac{\pi^{2}}{2N_{c}}r^{2}\alpha_s(\mu^2)xg(x,\mu^2)\sum_{i=1}^{A}T_p(|\mathbf{b}-\mathbf{b}_{i}|)\right)
\end{equation}
The transverse positions $\mathbf{b}_i$ of the nucleons are chosen event by event from a Woods--Saxon distribution, $\rho(r)=\rho_0/\big(1+\exp[(r-R_A)/a]\big)$, with the nuclear radii $R_A=6.62$~fm for lead and  $R_A=6.37$~fm for gold and the skin thickness $a=0.55$~fm. On top of this the nucleons have fluctuating substructure in the form of hotspots as in the MS hotspot model~\cite{Mantysaari:2016jaz,Mantysaari:2016ykx,Kumar:2021zbn}. The nucleon thickness then becomes $T_p(\mathbf{b})=N_q^{-1}\sum_{j=1}^{N_q}T_q(|\mathbf{b}-\mathbf b_{q,j}|)$. Each nucleon contains $N_q=3$ hotspots, whose centres are drawn from a Gaussian of width $B_{qc}=4.5$~GeV$^{-2}$ and shifted so that their centre of mass coincides with the centre of the nucleon. Each hotspot has the modified Gaussian profile $T_q(b)\propto 1/[\exp(b^2/2B_q)-S_g]$ with $B_q=1.26$~GeV$^{-2}$ and $S_g=0.3$. Its saturation scale fluctuates log-normally with width $\sigma=0.5$, normalised to unit mean. These parameters were fitted to HERA incoherent data with the STU parameter set~\cite{Kumar:2021zbn}, and we use them for both parameter sets. Since the hotspots mainly affect the event-by-event fluctuations, we use them only for incoherent production.

\subsection{Coherent and incoherent scattering}
According to the Good--Walker picture~\cite{Good:1960ba}, the coherent cross section (when the target remains intact) is calculated by averaging the amplitude over target configurations. The incoherent cross section is given by its variance:
\begin{equation}
\frac{\dint\sigma_{\text{coh}}}{\dint t}=\frac{1}{16\pi}\left|\langle \mathcal{A} \rangle_\Omega\right|^2,
\qquad
\frac{\dint\sigma_{\text{inc}}}{\dint t}=\frac{1}{16\pi}\left(\langle |\mathcal{A}|^2 \rangle_\Omega-|\langle \mathcal{A} \rangle_\Omega|^2\right).
\label{eq:inc}
\end{equation}
Coherent production thus probes the average gluon distribution and dominates at small $|t|$. For greater $|t|$ the fluctuations dominate. For the coherent cross section we use the optical approximation:
\begin{eqnarray}
    \left<N_A\right>_\Omega
    =1-\left(1-\frac{T_A(b)}{2A}\sigma_p(r, \xpom)\right)^A \label{eq:optical}
\end{eqnarray}
where $T_A(b)$ is the two-dimensional projection of the Woods--Saxon distribution normalized to $A$, and $\sigma_p(r, \xpom)=\int\dint^2\vec b  ~{\rm d}\sigma_p/{\rm d}^2b$.

\subsection{The Wave Overlap}
\label{sec:waveoverlap}
The wave overlap is given by \cite{Kowalski:2006hc}:
\begin{eqnarray}
    (\Psi_V^*\Psi)_T=\hat e_fe\frac{N_C}{\pi z(1-z)}\left[
    m_f^2K_0(\epsilon r)\phi_T(r, z)-\left(z^2+(1-z)^2\right)\epsilon K_1(\epsilon r)\partial_r\phi_T(r, z)
    \right]
    \label{eq:wf}
\end{eqnarray}
where the scale $\epsilon^2=z(1-z)Q^2+m_f^2=m_f^2$ for photoproduction and $\hat e_f$ is the quark charge for flavour $f$ in units of the electron's charge. We use the Boosted Gaussian wave function $\phi_T$ given by:

\begin{eqnarray}
    \phi_T(r, z)=N_T\,z(1-z)\exp\left(-\frac{m_f^2\mathcal{R}^2}{8\,z(1-z)}-\frac{2\,z(1-z)r^2}{\mathcal{R}^2}+\frac{m_f^2\mathcal{R}^2}{2}\right)
    \label{eq:BG}
\end{eqnarray}

where $N_T$ and $\mathcal{R}$ are parameters, and the longitudinal wave function $\phi_L$ has the same form with $N_T$ replaced by $N_L$. The parameters $\mathcal{R}$, $N_T$ and $N_L$ are fixed by the normalisation of the transverse and longitudinal wave functions and by the vector-meson decay width~\cite{Kowalski:2006hc}:
\begin{eqnarray}
    1&=&\frac{N_C}{2\pi}\int_0^1\frac{\dint z}{z^2(1-z)^2}
    \int\dint^2\mathbf{r}\left\{
        m_f^2\phi_T^2+\left[z^2+(1-z)^2\right]\left(\partial_r\phi_T\right)^2
    \right\}, \nonumber \\
    1&=&\frac{N_C}{2\pi}\int_0^1\dint z
    \int\dint^2\mathbf{r}\left[
        M_V\phi_L+\delta\,\frac{m_f^2-\nabla_r^2}{M_V\,z(1-z)}\,\phi_L
    \right]^2, \nonumber \\
    f_{V,T}&=&\hat e_f\,\frac{N_C}{2\pi M_V}\int_0^1\frac{\dint z}{z^2(1-z)^2}
    \Big\{m_f^2-\left[z^2+(1-z)^2\right]\nabla_r^2\Big\}\,\phi_T(r,z)\Big|_{r=0}, \nonumber \\
    f_{V,L}&=&\hat e_f\,\frac{N_C}{\pi}\int_0^1\dint z
    \left[M_V+\delta\,\frac{m_f^2-\nabla_r^2}{M_V\,z(1-z)}\right]\phi_L(r,z)\Big|_{r=0}, \nonumber \\
    \Gamma_{V\to e^+e^-}&=&\frac{4\pi\alpha_{\rm em}^2f_{V,L}^2}{3M_V}
    \label{eq:wfnorm}
\end{eqnarray}

It should be noted that for perturbative physics, the dipole size $r$ needs to be kept small. This is achieved in two ways, either by $\epsilon=m_f$ being large or the resulting vector meson radius $\mathcal{R}$ being small. For $J/\psi$ production, the charm mass $m_c\approx1.3$--$1.4~{\rm GeV}$ and the radius $\mathcal{R}\approx1.5~{\rm GeV}^{-1}$ keep the dipole size small. The wave-function parameters used in this paper are listed in Table~\ref{tab:bg}.

\begin{table}[htbp]
\centering
\begin{tabular}{llcccc}
\hline
Set & Meson & $m_f$ [GeV] & $\mathcal{R}$ [GeV$^{-1}$] & $N_T$ & $N_L$ \\
\hline
MZ  & $J/\psi$ & 1.321  & 1.5140 & 0.5942 & 0.5910 \\
STU & $J/\psi$ & 1.428  & 1.4921 & 0.5776 & 0.5741 \\
MZ  & $\phi$   & 0.3648 & 3.1754 & 0.7377 & 0.7227 \\
STU & $\phi$   & 0.3650 & 3.1752 & 0.7375 & 0.7226 \\
\hline
\end{tabular}
\caption{Boosted Gaussian wave-function parameters, Eq.~(\ref{eq:BG}), used for the $J/\psi$ and $\phi$ with the MZ and STU parameter sets. For the $J/\psi$, $m_f$ is the charm mass from each HERA fit. For the $\phi$, it is the effective strange-quark mass we fit to HERA photoproduction data (Sec.~\ref{sec:phi}). At each quark mass, $\mathcal{R}$, $N_T$ and $N_L$ follow from the normalisation and the leptonic decay width, Eq.~(\ref{eq:wfnorm}).}
\label{tab:bg}
\end{table}

However, for light vector mesons, such as $\rho$ and $\phi$, there is no such mechanism for keeping the dipole interaction perturbative. For $\rho$ mesons especially, there is no hard scale present in the interaction, and we do not simulate their production in \sartre. For $\phi$ mesons, the somewhat larger mass $m_\phi\simeq 1~{\rm GeV}$ should be possible to simulate. However, the meson mass does not enter the photoproduction overlap. In order to simulate these events a sufficiently large strange-quark mass in the photon wave function can act as an effective confinement scale that keeps the dipoles small. We discuss this further in section \ref{sec:phi}.

\subsection{Real-part and skewedness corrections}
\label{sec:corrections}

We make two corrections following Ref.~\cite{Kowalski:2006hc}. The amplitude in Eq. \eqref{eq:dipoleamp} is purely imaginary, and to take into account its real part we multiply the cross section by $(1+\beta^2)$ with $\beta=\tan(\pi\lambda_{\mathcal{A}}/2)$ and $\lambda_{\mathcal{A}}=\partial\ln\mathcal{A}/\partial\ln(1/\xpom)$.
Additionally, the two gluons that were exchanged have different momentum fractions. This skewedness can be incorporated by multiplying the amplitude by~\cite{Shuvaev:1999ce}:
\begin{equation}
R_g(\lambda_{xg})=\frac{2^{2\lambda_{xg}+3}}{\sqrt{\pi}}\,
\frac{\Gamma(\lambda_{xg}+5/2)}{\Gamma(\lambda_{xg}+4)},
\qquad
\lambda_{xg}=\frac{\partial\ln\left[xg(x,\mu^2)\right]}{\partial\ln(1/x)} .
\label{eq:skewedness}
\end{equation}
Note that $\lambda_{\mathcal{A}}$ and $\lambda_{xg}$ denote local slopes, unlike the global parameter $\lambda_g$. All results shown in this paper include both the real-part and the skewedness corrections.

\subsection{UPCs with Photon Flux and Interference in \sartre}
\label{sec:upc-main}

In a collision $A_1 + A_2 \to A_1 + A_2 + V$, each beam
particle is either a proton or a nucleus, with charge $Z_i$ and mass number $A_i$. Beam~1 moves along the $+z$-axis. The rapidity $y$ of the vector meson is given in the nucleon--nucleon centre-of-mass frame. The photons are quasi-real with  $Q^2\simeq0$ and only transversely polarised photons contribute.

In the equivalent-photon approximation the cross section is usually written as~\cite{Sambasivam:2019gdd}
\begin{equation}
    \sigma_X = \int \mathrm{d}\omega\,\frac{\mathrm{d}N_\gamma}{\mathrm{d}\omega}\,
    \sigma_{\gamma X}(\omega) .
    \label{eq:epa}
\end{equation}
This expression omits the transverse momentum of the photon as well as the interference between beam~1 and beam~2 radiating the photon. Both effects are important mainly at small transverse momenta~\cite{Mantysaari:2022sux}. In order to take these phenomena into account they have to enter the cross section at amplitude level. Following Ref.~\cite{Mantysaari:2022sux}:
\begin{equation}
    \frac{\mathrm{d}\sigma}{\mathrm{d}p_T^2\,\mathrm{d}y}
    =
    \frac{1}{4\pi}
    \int \mathrm{d}^2\mathbf{B}\;
    P_{\mathrm{nohad}}(|\mathbf{B}|)\,
    \sum_{j=x,y}
    \bigl|\bigl\langle \mathcal{M}^{j}(y,\mathbf{p_T},\mathbf{B})
    \bigr\rangle_{\Omega}\bigr|^{2}.
    \label{eq:xsec}
\end{equation}
Here $\mathbf{p_T}$ is the transverse momentum of the vector meson,
$\mathbf{B}$ the impact parameter between the beams and $j$ the photon
polarisation. The average over target configurations is taken at the
amplitude level, as required for coherent production, and
$P_{\mathrm{nohad}}$ removes collisions in which the beams interact
hadronically.

We have implemented two choices for $P_{\mathrm{nohad}}$. The simplest is a
sharp cut, $P_{\mathrm{nohad}}=\theta(B-B_{\min})$ with $B_{\min}=R_1+R_2$.
Here $R_i$ is the Woods-Saxon radius for a nucleus and $1$~fm for a proton,
which gives $B_{\min}\simeq7.6$~fm in p+Pb. The other choice, following STARlight~\cite{Klein:1999qj,Klein:2016yzr}, is the Glauber
probability that no hadronic interaction takes place,
\begin{equation}
    P_{\mathrm{nohad}}(B) =
    \begin{cases}
        \exp\!\left[-\sigma_{NN}\,T_{A_1A_2}(B)\right],
            & \text{two nuclei}, \\[2pt]
        \exp\!\left[-\sigma_{NN}\,T_{A}(B)\right],
            & \text{nucleus } A \text{ and proton}, \\[2pt]
        \left[1-e^{-B^{2}/2b_{0}^{2}}\right]^{2},
            & \text{two protons}.
    \end{cases}
    \label{eq:pnohad}
\end{equation}
$T_A(\mathbf{s})=\int\mathrm{d}z\,\rho_A(\mathbf{s},z)$ is the nuclear
thickness function and $T_{A_1A_2}(\mathbf{B})=\int\mathrm{d}^2\mathbf{s}\,T_{A_1}(\mathbf{s})T_{A_2}(\mathbf{s}-\mathbf{B})$ the overlap function. For the nucleon--nucleon cross section $\sigma_{NN}$ we use, as STARlight~\cite{Klein:2016yzr}, the coefficients of the PDG parametrisation of the total $pp$ cross section~\cite{ParticleDataGroup:2014cgo} with $s_0=1~\mathrm{GeV}^2$:
\begin{equation}
    \sigma_{NN}(s) = Z^{pp} + B^{pp}\ln^2\!\left(\frac{s}{s_0}\right)
    + Y_1\left(\frac{s_0}{s}\right)^{\eta_1}
    - Y_2\left(\frac{s_0}{s}\right)^{\eta_2},
    \label{eq:sigmaNN}
\end{equation}
with $Z^{pp}=33.73$~mb, $B^{pp}=0.2838$~mb, $Y_1=13.67$~mb, $Y_2=7.77$~mb, $\eta_1=0.412$, $\eta_2=0.5626$ and $s_0=1~\mathrm{GeV}^2$. This gives $\sigma_{NN}\approx116$~mb at $\sqrt{s_{NN}}=5.02$~TeV. Finally, $b_0^2=19.8~\mathrm{GeV}^{-2}$ is the width of the Gaussian elastic profile of the proton.

\subsection{UPC amplitude in coordinate space}
\label{sec:upc}

\begin{figure}[htbp]
\begin{subfigure}{0.49\textwidth}
\centering
\includegraphics[width=0.6\linewidth]{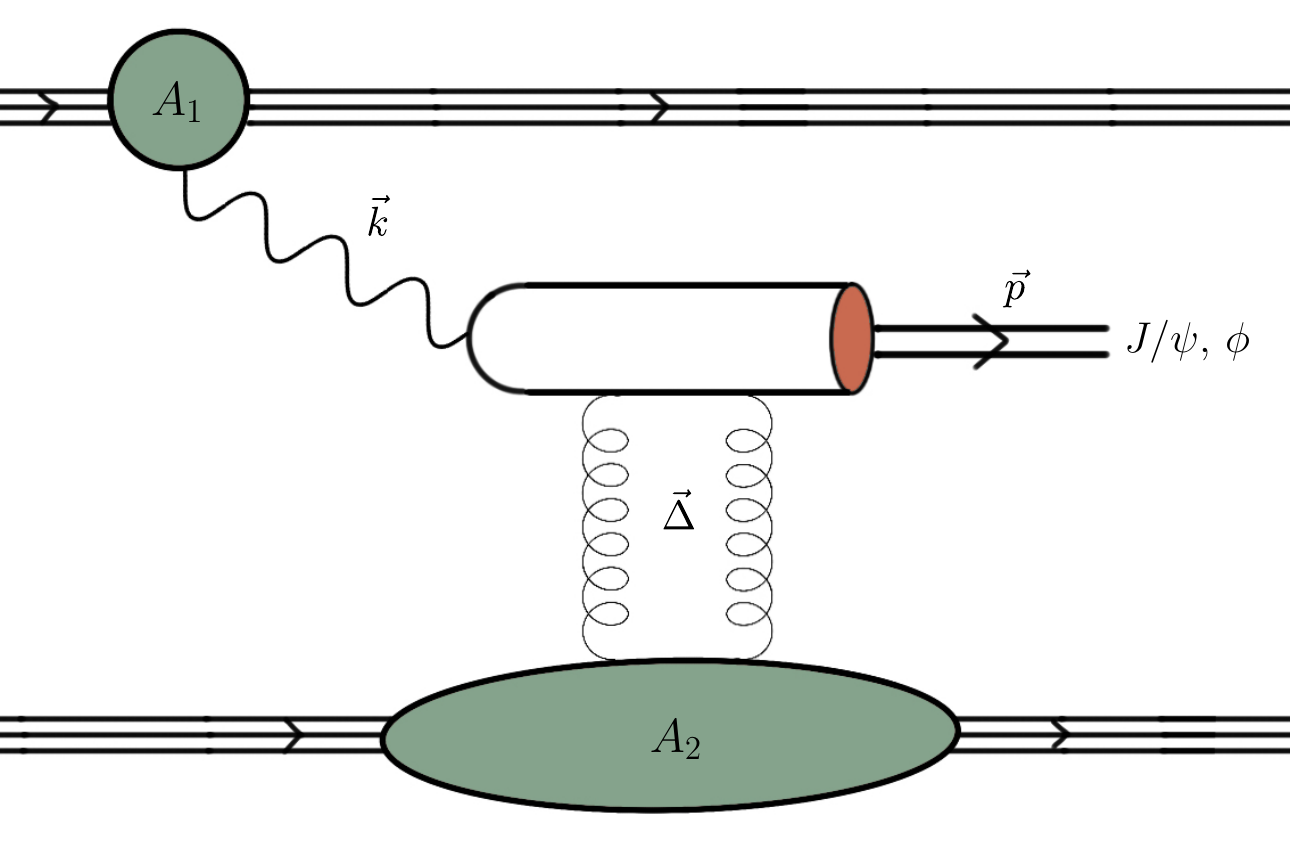}
\caption{Beam 1 emits the photon.}
\label{fig:fd1}
\end{subfigure}
\begin{subfigure}{0.49\textwidth}
\centering
\includegraphics[width=0.6\linewidth]{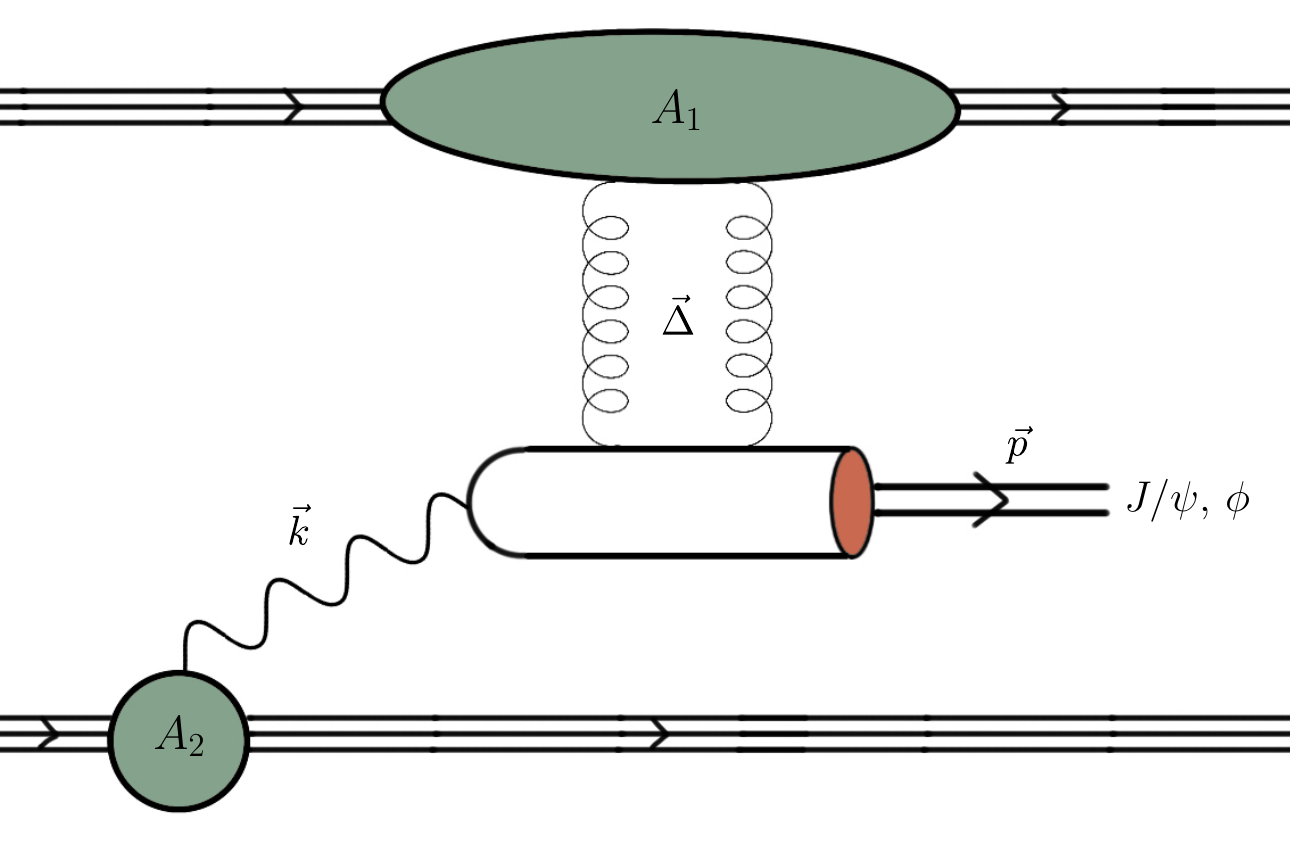}
\caption{Beam 2 emits the photon.}
\label{fig:fd2}
\end{subfigure}
\caption{Photon emission from either beam particle in UPCs. For identical beams the
two amplitudes interfere.}
\label{fig:fd}
\end{figure}

The amplitude $\mathcal{M}^j$ has one term for each beam particle that can emit the photon
(Fig.~\ref{fig:fd}). Each term is a convolution of the photon field of one beam particle with the target amplitude of the other. This can be expressed in coordinate space as \cite{Mantysaari:2022sux}:
\begin{equation}
    \mathcal{M}^{j}(y,\mathbf{p_T},\mathbf{B})
    =
    \int \mathrm{d}^2\mathbf{b}\; e^{-i\mathbf{p_T}\cdot\mathbf{b}}
    \Bigl[
        \widetilde{\mathcal{A}}_{2}(y, \mathbf{p_T}, \mathbf{b})\,
        \widetilde{F}^{j}_{1}(y,\mathbf{b}-\mathbf{B})
        +
        \widetilde{\mathcal{A}}_{1}(-y, \mathbf{p_T}, \mathbf{b})\,
        \widetilde{F}^{j}_{2}(-y,\mathbf{b}+\mathbf{B})\,
        e^{-i\mathbf{p_T}\cdot\mathbf{B}}
    \Bigr]
    \label{eq:MinB}
\end{equation}
The vector $\mathbf{b}$ is measured from the centre of whichever beam particle acts as the target. The index on $\widetilde{\mathcal{A}}_i$ labels the target and the one on $\widetilde{F}^j_i$ the beam particle that emits the photon. Beam~1 thus radiates in the first (``$+$'') term and beam~2 in the second (``$-$'') term. A photon--target amplitude evaluated at rapidity $y$ probes its target at
\begin{equation}
    \xpom(y) = \frac{m_T}{\sqrt{s_{NN}}}\,e^{-y},
    \qquad
    x_{\gamma}(y) = \frac{m_T}{\sqrt{s_{NN}}}\,e^{+y},
    \qquad
    \omega(y) = \tfrac12\, m_T\, e^{+y},
    \label{eq:xpom}
\end{equation}
where $m_T=\sqrt{M_V^2+p_T^2}$, and $x_\gamma$ and $\omega$ are the momentum fraction and energy of the photon. At positive rapidity it is therefore beam~1 that emits the harder photons, and beam~2 is probed at smaller $\xpom$, and vice versa.

When both beams are the same species ($Z_1=Z_2$ and $A_1=A_2$),
Eq.~\eqref{eq:MinB} reduces to the expression
\begin{equation}
    \mathcal{M}^{j}(y,\mathbf{p_T},\mathbf{B})
    =
    \int \mathrm{d}^2\mathbf{b}\; e^{-i\mathbf{p_T}\cdot\mathbf{b}}
    \Bigl[
        \widetilde{\mathcal{A}}(y, \mathbf{p_T}, \mathbf{b})\,
        \widetilde{F}^{j}(y,\mathbf{b}-\mathbf{B})
        +
        \widetilde{\mathcal{A}}(-y, \mathbf{p_T}, \mathbf{b})\,
        \widetilde{F}^{j}(-y,\mathbf{b}+\mathbf{B})\,
        e^{-i\mathbf{p_T}\cdot\mathbf{B}}
    \Bigr]
    \label{eq:MinB-sym}
\end{equation}

The interference comes from the phase $e^{-i\mathbf{p_T}\cdot\mathbf{B}}$
between the two terms. At $y=0$ the two
terms are equally large and interfere destructively, and the coherent
cross section vanishes at $\mathbf{p_T}=0$.

In p+Pb collisions, the lead nucleus' photon flux is larger by a factor of $Z_{\mathrm{Pb}}^2\approx6700$, and, since its target is the proton, it extends to $p_T^2\sim1/B_p$. The photon from the proton scatters off the nucleus and is limited to $p_T^2\lesssim1/R_A^2$. Although the final state is the same in both cases, the two amplitudes only overlap at $p_T^2\lesssim1/R_A^2$. Integrated over $\mathbf{p_T}$, their interference is proportional to the overlap of the proton and the nucleus in the transverse plane, which is negligible in ultra-peripheral collisions. It therefore affects the shape of the spectrum at very small $p_T$, but not $\mathrm{d}\sigma/\mathrm{d}y$, which is all we compare with here. We thus ignore the interference when the beams are different and add the two processes at cross section level:
\begin{equation}
    \sum_j \bigl|\mathcal{M}^{j}\bigr|^2
    \;\longrightarrow\;
    \sum_j \Bigl(
        \bigl|\mathcal{M}^{j}_{+}\bigr|^2 + \bigl|\mathcal{M}^{j}_{-}\bigr|^2
    \Bigr),
    \label{eq:incohsum}
\end{equation}
where $\mathcal{M}^j_\pm$ are the two terms of Eq.~\eqref{eq:MinB}.

The photon-target amplitude is given by the dipole model of
Sec.~\ref{sec:theory}:
\begin{align}
    -i\widetilde{\mathcal{A}}_{i}(y,p_T,b)
    &=
    \int \mathrm{d}^2\mathbf{r} \int_0^1 \frac{\mathrm{d}z}{4\pi}\,
    \bigl[\Psi^{*}_{V}\Psi_{\gamma}\bigr]_T(\mathbf{r},z)\,
    e^{\,i\left(\tfrac12-z\right)\mathbf{r}\cdot\mathbf{p}_T}\,
    N_{i}\bigl(\mathbf{r},\mathbf{b},x_{I\!\!P}(y)\bigr) \nonumber\\
    &=
    \int_{0}^{1}\mathrm{d}z
    \int_{0}^{r_{\max}}\mathrm{d}r\;
    \frac{r}{2}\,
    \bigl[\Psi^{*}_{V}\Psi_{\gamma}\bigr]_T(r,z)\;
    J_0\big((\tfrac12-z)rp_T\big)\,
    N_i\bigl(r,b,x_{I\!\!P}(y)\bigr).
    \label{eq:Atilde}
\end{align}
Unlike Eq.~\eqref{eq:dipoleamp}, we evaluate the phase at the meson transverse momentum, i.e.\ we approximate the momentum transfer to the target by $\boldsymbol{\Delta}\simeq\mathbf{p}_T$.\footnote{The exact phase is $(\tfrac12-z)\mathbf{r}\cdot(\mathbf{p}_T-\mathbf{k})$, with $\mathbf{k}$ the photon transverse momentum. Since $(\tfrac12-z)r\lesssim0.2$~fm is small compared with $B\geq B_{\min}$, and the overlap is symmetric under $z\to1-z$, neglecting $\mathbf{k}$ changes the amplitude by less than $10^{-4}$ for both the $J/\psi$ and the $\phi$. In return, $\widetilde{\mathcal{A}}_i$ does not depend on $\mathbf{k}$ and can be tabulated.} For a nuclear target $N_i$ is the configuration average $\langle N_A\rangle_\Omega$, and for a proton it is given by Eq.~\eqref{eq:bsat}.

The photon field of beam particle $i$ is~\cite{Mantysaari:2022sux}
\begin{equation}
    \widetilde{F}^{j}_{i}(y,\mathbf{B})
    =
    2Z_i\alpha_{\mathrm{em}}^{1/2}
    \int \frac{\mathrm{d}^2\mathbf{k}}{(2\pi)^2}\,
    e^{i\mathbf{k}\cdot\mathbf{B}}\,
    k^{j}\,
    \frac{F_i\!\left(k^{2}+x_\gamma^{2}m_{N}^{2}\right)}
         {k^{2}+x_\gamma^{2}m_{N}^{2}}
    =
    i\,\frac{B^{j}}{B}\,
    \frac{Z_i\alpha_{\mathrm{em}}^{1/2}}{\pi}
    \int_{0}^{\infty} \mathrm{d}k\,
    k^{2} J_{1}(kB)
    \frac{F_i\!\left(k^{2}+x_\gamma^{2}m_{N}^{2}\right)}
         {k^{2}+x_\gamma^{2}m_{N}^{2}},
    \label{eq:Ftilde}
\end{equation}
with $x_\gamma=x_\gamma(y)$, $m_N$ the nucleon mass and $F_i$ the electromagnetic form factor. Since $x_\gamma m_N=\omega/\gamma$, and
$\gamma=\sqrt{s_{NN}}/(2m_N)$ is the same for both beams in the
nucleon--nucleon frame, the photon fields of the two beam particles differ only in $Z_i$ and $F_i$. For
nuclei we take a hard sphere of radius $R_A$ folded with a Yukawa potential
of range $a_Y=0.7$~fm~\cite{Klein:1999qj},
\begin{equation}
    F_{A}(k^{2})
    =
    \frac{4\pi\rho_{0}}{k^{3}A}\,
    \frac{\sin(kR_{A}) - kR_{A}\cos(kR_{A})}{a_Y^{2}k^{2}+1},
    \label{eq:formfactor}
\end{equation}
and for the proton a Gaussian form factor,
$F_p(k^2)=\exp(-B_Fk^2/2)$ with $B_F=4~\mathrm{GeV}^{-2}$.

In p+Pb running at the LHC the two beams have the same rigidity. The nucleon--nucleon frame therefore moves relative to the laboratory frame by $\tfrac12\ln(A_{\mathrm{Pb}}/Z_{\mathrm{Pb}})\simeq0.465$ in the proton direction. We generate the p+Pb events with the actual beam energies per nucleon, and \sartre{} gives the rapidity in the laboratory frame, $y_{\mathrm{lab}}=y_{NN}+0.465$ with $y>0$ along the proton beam. Since ALICE publishes its p+Pb data in this frame, neither the data nor the calculation needs to be shifted.

\subsection{Numerical evaluation}
\label{sec:numerics}
After averaging, $\widetilde{\mathcal{A}}_i$ is a function of only $|\mathbf{b}|$, and $\widetilde{F}^j_i$ is a function of only $|\mathbf{B}|$ up to a directional factor $B^j/B$. Both can consequently be stored once per $(p_T^2,y)$ in 1-d lookup tables. The four-dimensional integral in $\mathbf{b}$ and $\mathbf{B}$ then only needs interpolation and quadrature. Each of the two terms gets its dipole amplitude and its $\mathbf{b}$-range from the target and its photon field from the other beam particle. No extra treatment beyond Eq.~\eqref{eq:incohsum} is thus needed for asymmetric systems.

In each target the $\mathbf{b}$ integral runs up to $b_{\max}=R_A+5a$ for a nuclear target and $1~\mathrm{fm}+5a$ for a proton target, with $a=0.55$~fm. The $\mathbf{B}$ integral starts at $B_{\min}$ for the sharp cut-off, and at $B\simeq0.2$~fm for the Glauber $P_{\mathrm{nohad}}$, which is negligible below that. Since each photon field falls off exponentially beyond $\gamma/\omega$, we cut the $\mathbf{B}$ integral at twenty times the larger of $\gamma/\omega(y)$ and $\gamma/\omega(-y)$. We use Gauss--Legendre quadrature for the radial integrals and a uniform rule for the azimuthal ones. Because the $\mathbf{B}$ integral oscillates with $p_T$, we split it into shells of width $\pi/p_T$ and integrate each shell adaptively. Generating a coherent cross section table takes approximately 8--9 hours on a single core and generating $10^6$ events takes about 8--10 minutes for Pb+Pb.

For incoherent production, there is no interference as only the target is excited by the interaction. We therefore use the factorised form of Eq.~\eqref{eq:epa} with $t=-p_T^2$, and add the contributions in which either beam particle is the target:
\begin{eqnarray}
    \frac{\mathrm{d}\sigma_{\mathrm{inc}}}{\mathrm{d}p_T^2\,\mathrm{d}y}
    =
        n_1\bigl(\omega(y)\bigr)\,
    \frac{\mathrm{d}\sigma^{\gamma A_2}_{\mathrm{inc}}}{\mathrm{d}t}
    \bigl(\xpom(y)\bigr)
    +
    n_2\bigl(\omega(-y)\bigr)\,
    \frac{\mathrm{d}\sigma^{\gamma A_1}_{\mathrm{inc}}}{\mathrm{d}t}
    \bigl(\xpom(-y)\bigr).
    \label{eq:incoherent-upc}
\end{eqnarray}

The photon flux $n_i(\omega)=\omega\,\mathrm{d}N_\gamma/\mathrm{d}\omega$ of beam particle $i$ is that of a point charge $Z_i$, integrated over impact parameter with the $P_{\mathrm{nohad}}$ from Eq.~(\ref{eq:pnohad}), and $\mathrm{d}\sigma^{\gamma A}_{\mathrm{inc}}/\mathrm{d}t$ is taken from Eq.~\eqref{eq:inc}.

\begin{equation}
  n_i(\omega)=\int \mathrm{d}^2\mathbf{B}\;P_{\rm nohad}(B)\,\frac{Z_i^2\alpha_{\rm em}\,\omega^2}{\pi^2\gamma^2}
  \left[K_1^2(\xi)+\frac{1}{\gamma^2}K_0^2(\xi)\right],
  \qquad \xi=\frac{\omega B}{\gamma}
   \label{eq:flux}
\end{equation}

The incoherent flux uses this $P_{\rm nohad}$ irrespective of the ultra-peripheral condition used for the coherent part.

\section{Results}
\label{sec:results}

In this section we compare the \sartre\ event generator with UPC measurements at the LHC and RHIC. For each setting we generate one million events. Unless stated otherwise, we use $R_A=6.62$~fm for Pb, 6.37~fm for Au. Every curve includes both real-part and skewedness corrections of Sec.~\ref{sec:corrections}.

The dipole amplitude is constrained by HERA data for
$\xpom\leq0.01$, but several of the measurements probe larger
values. We therefore extend the tables beyond this limit, up to $\xpom=0.02$ for lead and to the values given in Sec.~\ref{sec:res-auau} for gold, without further constraint from data. Above $\xpom=0.01$ the results are an extrapolation. Where one of the two photon directions needs $\xpom$ beyond the table range, its contribution is missing, which causes a sharp drop in the rapidity distributions.

We use two different parametrisations, the STU parameters found in \cite{Sambasivam:2019gdd} and the MZ parameters found in \cite{Mantysaari:2018nng}. Both give a similarly good description of HERA data. The STU parametrisation includes a damping of large dipoles in the dipole amplitude. However, at these energies, for lead targets, the dipole amplitude is near the black disk limit and this is not expected to have a large effect. The resulting charm masses in the fits are different, which make the wave-overlap parameters, described in section \ref{sec:waveoverlap}, differ. We find that this is what causes the main difference between the parametrisations.

\subsection{\texorpdfstring{$J/\psi$}{J/psi} production at the LHC and RHIC}
\subsubsection{Pb+Pb collisions at \texorpdfstring{$\sqrt{s_{NN}}=5.02$}{sqrt(sNN)=5.02}~TeV}
\label{sec:res-pbpb5020}

We begin by comparing measurements of Pb+Pb collisions at $5.02$~TeV by the four LHC experiments encompassing both the rapidity and the transverse-momentum dependence. We utilise them to explore the dependence of the result on parameters that are not well constrained or not constrained at all by HERA data, namely $P_{\rm nohad}$, in the sharp cut-off or Glauber prescription, the nuclear radius, and the charm-quark mass of the model. No normalisation factor has been applied to \sartre.

\begin{figure*}[htbp]
\centering
\begin{subfigure}[b]{0.48\textwidth}
    \centering
    \includegraphics[width=\linewidth]{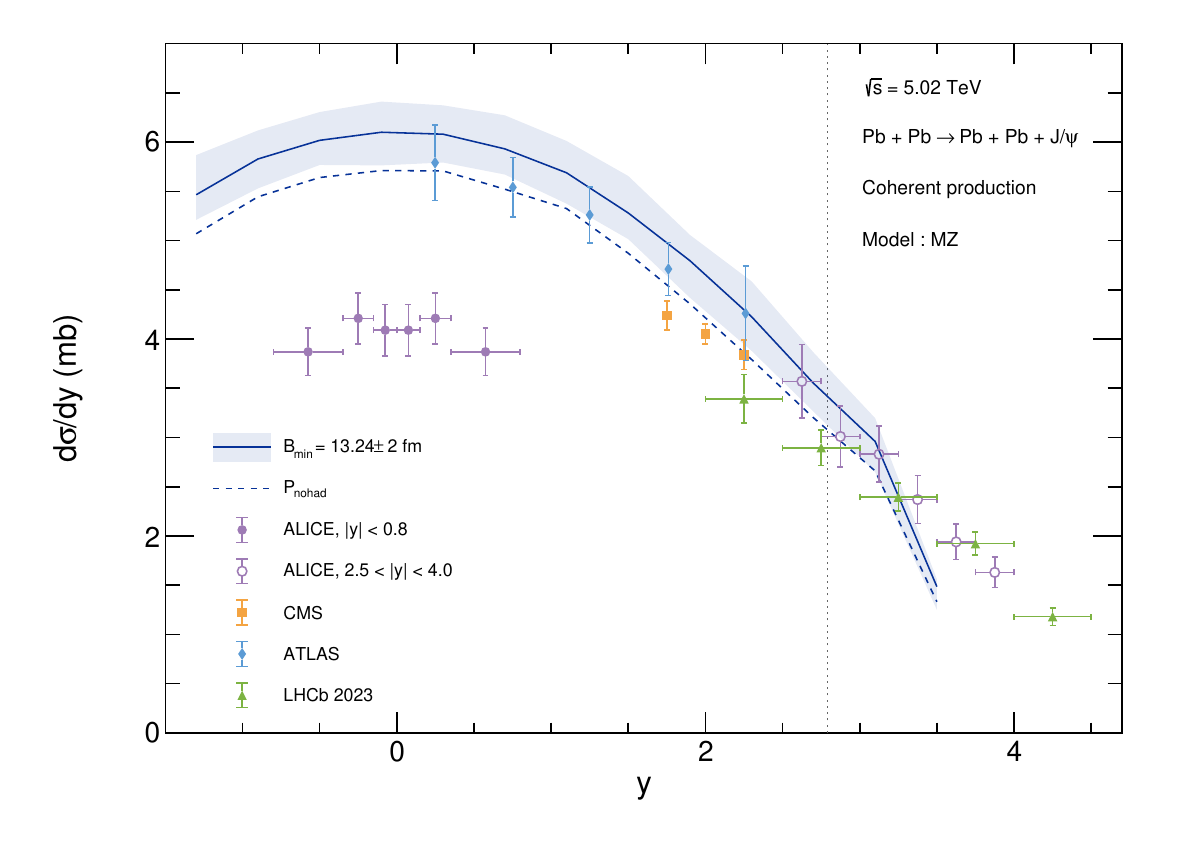}
    \caption{Ultra-peripheral condition (MZ).}
    \label{fig:dy-limits-MZ}
\end{subfigure}
\begin{subfigure}[b]{0.48\textwidth}
    \centering
    \includegraphics[width=\linewidth]{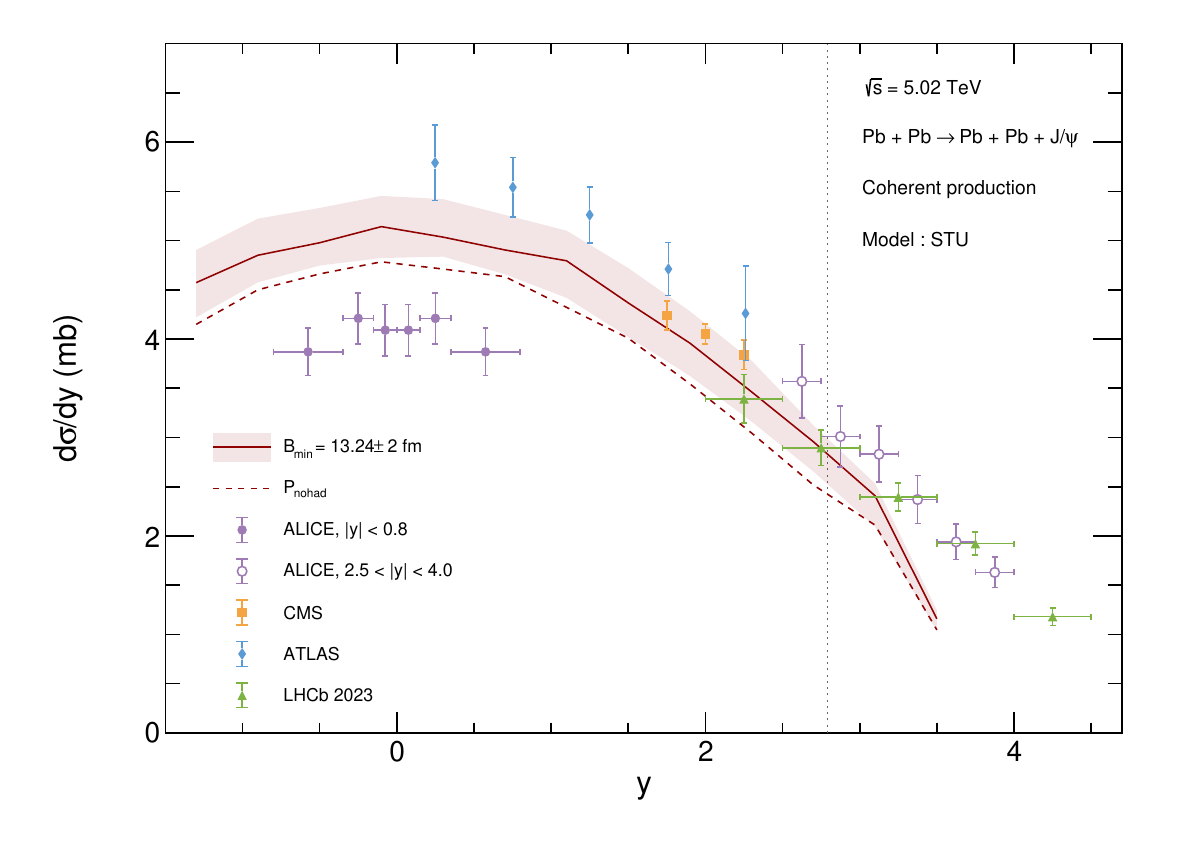}
    \caption{Ultra-peripheral condition (STU).}
    \label{fig:dy-limits-STU}
\end{subfigure}
\\[1ex]
\begin{subfigure}[b]{0.48\textwidth}
    \centering
    \includegraphics[width=\linewidth]{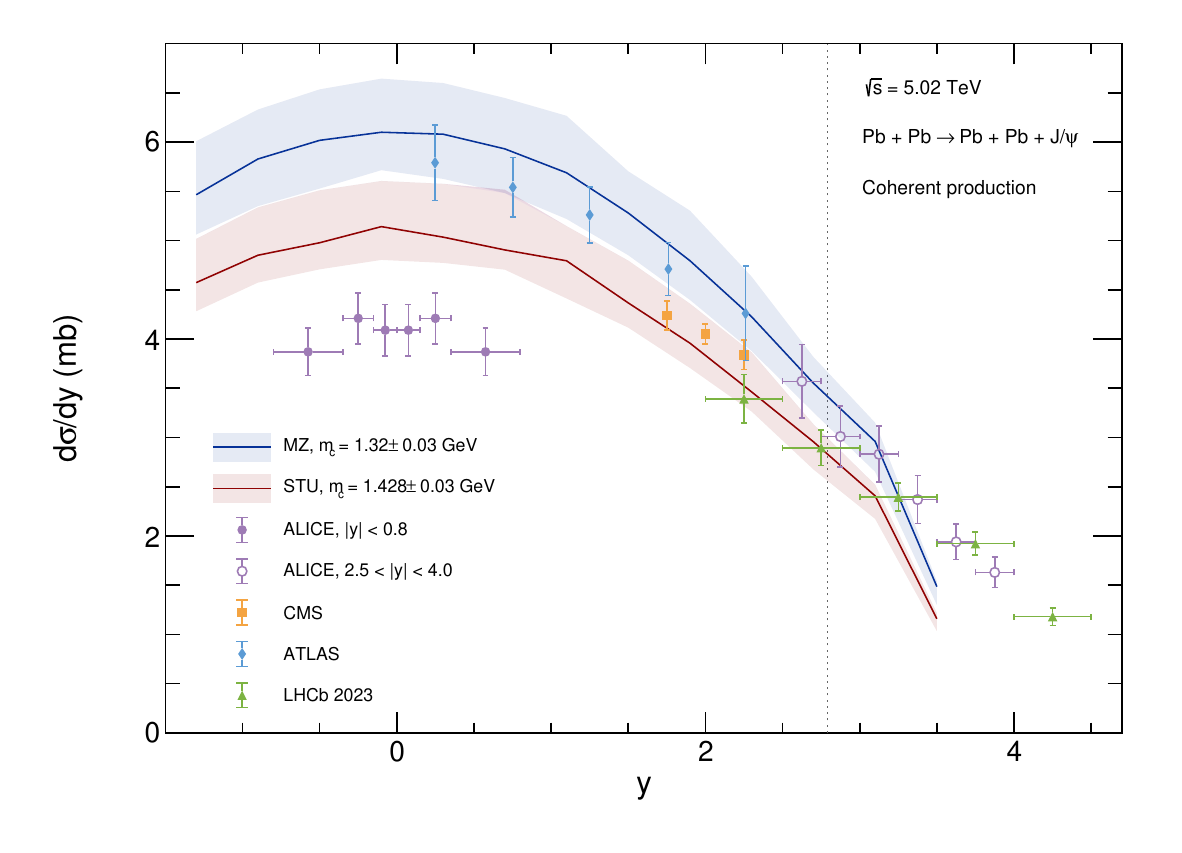}
    \caption{Charm-quark mass ($B$ cut-off).}
    \label{fig:dy-mc-B}
\end{subfigure}
\begin{subfigure}[b]{0.48\textwidth}
    \centering
    \includegraphics[width=\linewidth]{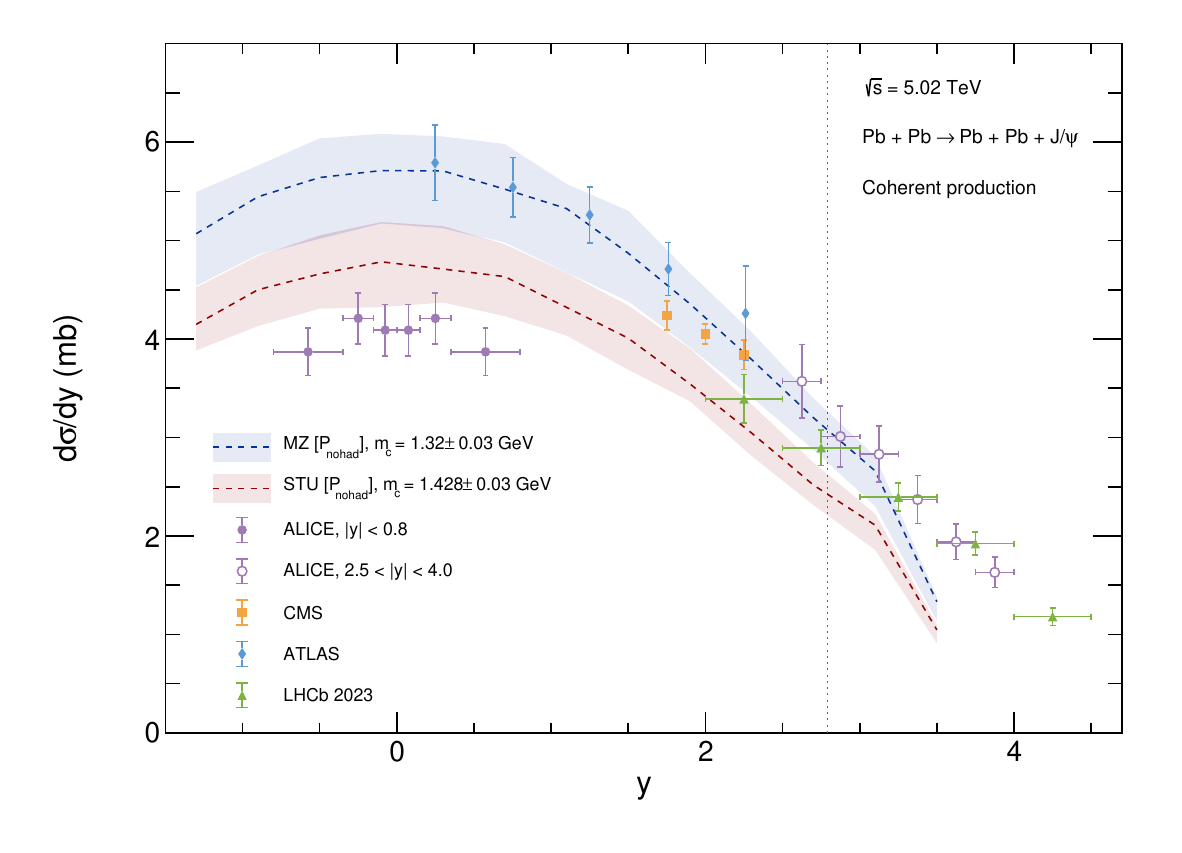}
    \caption{Charm-quark mass ($P_{\mathrm{nohad}}$).}
    \label{fig:dy-mc-Pnohad}
\end{subfigure}
\caption{Rapidity distribution of coherent $J/\psi$ photoproduction in
Pb+Pb UPCs at $\sqrt{s_{NN}}=5.02$~TeV compared with
ALICE~\protect\cite{ALICE:2021gpt,ALICE:2019tqa}, CMS~\protect\cite{CMS:2023snh},
ATLAS~\protect\cite{ATLAS:2025aav} and LHCb~\protect\cite{LHCb:2022ahs} data. The ATLAS
points are the $5.36$~TeV measurement extrapolated to $5.02$~TeV by
ATLAS. (\subref{fig:dy-limits-MZ}),(\subref{fig:dy-limits-STU})~Sharp cut-off $B_{\min}=13.24\pm2$~fm and
Glauber $P_{\mathrm{nohad}}$ for MZ and STU parameter sets. (\subref{fig:dy-mc-B}),(\subref{fig:dy-mc-Pnohad})~Variation of the charm-quark mass by $\pm0.03$~GeV around $m_c=1.32$~GeV (MZ) and $1.428$~GeV (STU) with the wave function re-determined at each mass, for the sharp cut-off and the Glauber $P_{\mathrm{nohad}}$. The dotted vertical lines mark $\xpom=0.01$ and beyond them the curves are an extrapolation.}
\label{fig:dy-5020}
\end{figure*}

The rapidity distribution is shown in Fig.~\ref{fig:dy-5020}, where $\xpom<0.01$ corresponds to $|y|<2.8$. Near midrapidity the data sets from different experiments are not fully consistent. The ATLAS points are clearly above the ALICE measurement. The calculation agrees with ATLAS and lies above ALICE. At larger rapidities the tension between the measurements is lessened, and the calculation describes the CMS data in $1.6<|y|<2.4$, the ALICE data in $2.5<|y|<3.5$ and the LHCb data up to $y\simeq3.5$. In Figs.~\ref{fig:dy-limits-MZ} and~\ref{fig:dy-limits-STU} we show the sharp cut-off $B_{\min}$ with a band from varying it by $\pm 2$ fm. We see that the Glauber $P_{\rm nohad}$ lies below the $B_{\min}$ cut-off curve. The model parameters, including the charm mass, have been fitted to inclusive electroproduction DIS HERA data, as well as charm tagged $F_2^c$ data. In the photon wave function the dipole size enters through $K_0(m_f r)$. In photoproduction, the charm mass sets the size of the dipole, $r\sim1/m_c$. The $J/\psi$ photoproduction cross section is therefore more sensitive to $m_c$ than the electroproduction data it was fitted to. This is also the main difference between the MZ and STU parameter sets in photoproduction, which use $m_c=1.32$~GeV and $1.428$~GeV respectively. To account for that, in Figs.~\ref{fig:dy-mc-B} and~\ref{fig:dy-mc-Pnohad}, we vary the charm mass by $\pm 0.03$ GeV around the fitted central value, resulting in the MZ and STU bands approaching each other.

\begin{figure*}[htbp]
\centering
\begin{subfigure}[b]{0.48\textwidth}
    \centering
    \includegraphics[width=\linewidth]{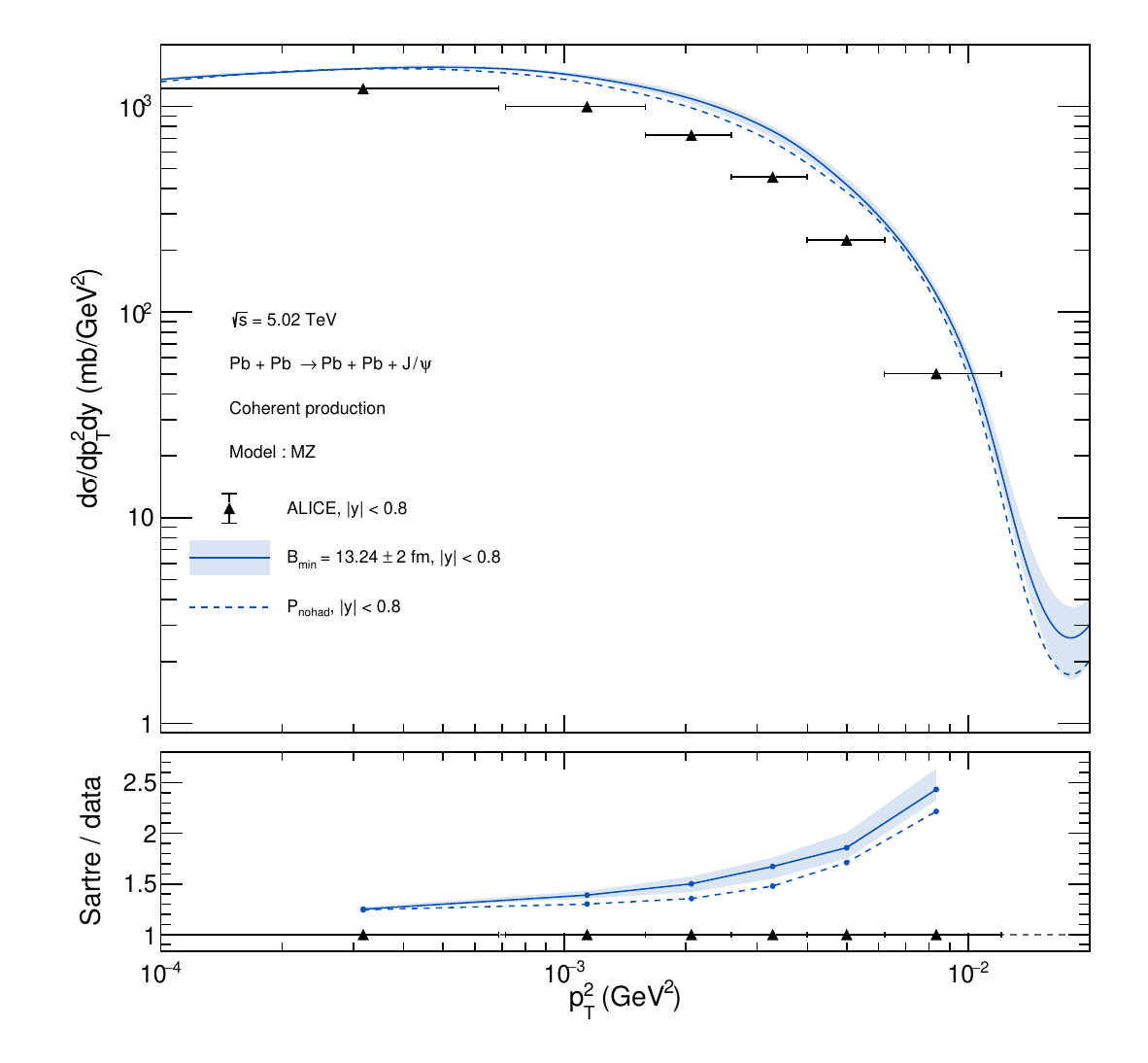}
    \caption{ALICE, $|y|<0.8$ (MZ).}
    \label{fig:pt-alice-limits-MZ}
\end{subfigure}
\hfill
\begin{subfigure}[b]{0.48\textwidth}
    \centering
    \includegraphics[width=\linewidth]{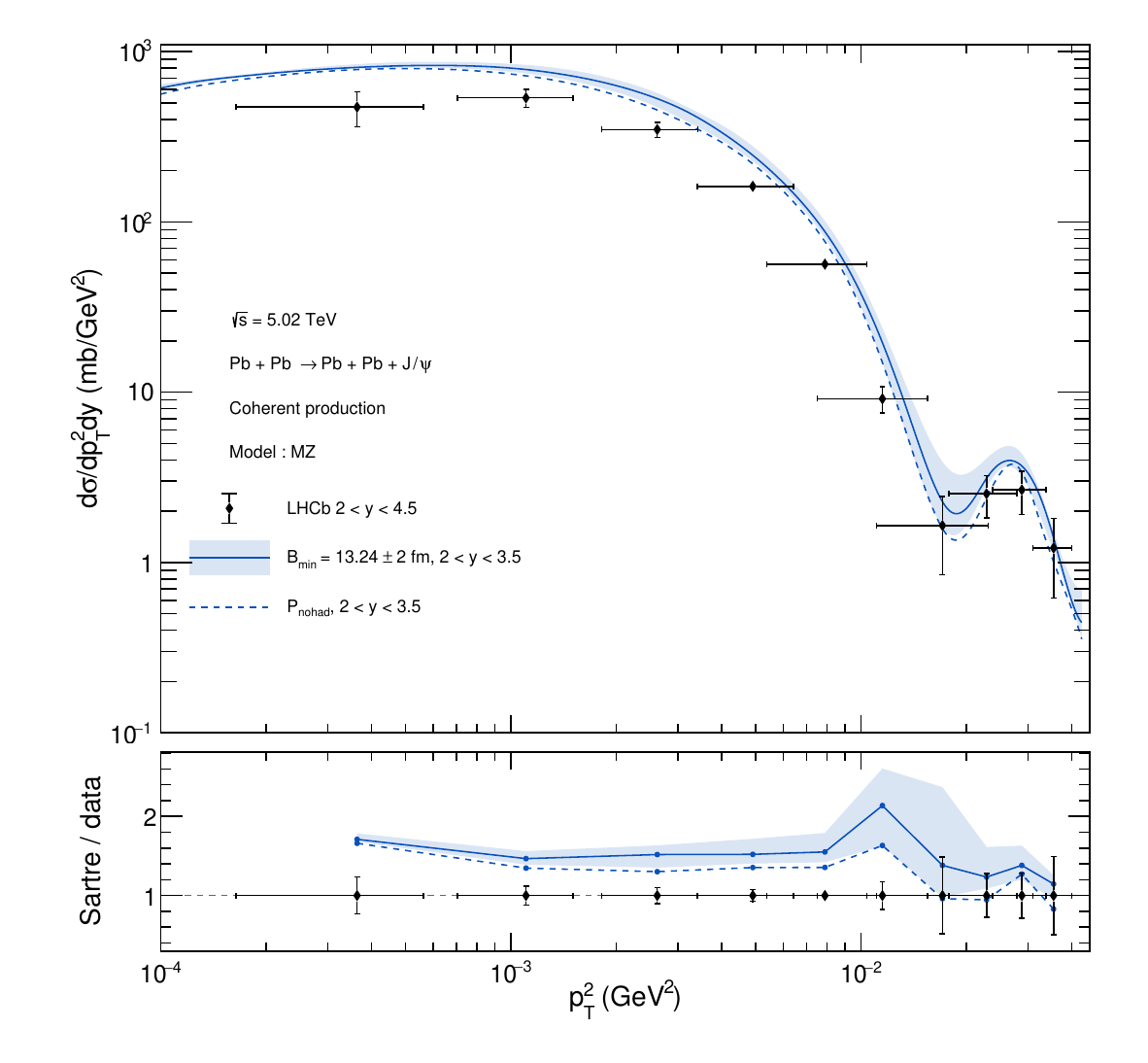}
    \caption{LHCb, $2<y<3.5$ (MZ).}
    \label{fig:pt-lhcb-limits-MZ}
\end{subfigure}
\\[1ex]
\begin{subfigure}[b]{0.48\textwidth}
    \centering
    \includegraphics[width=\linewidth]{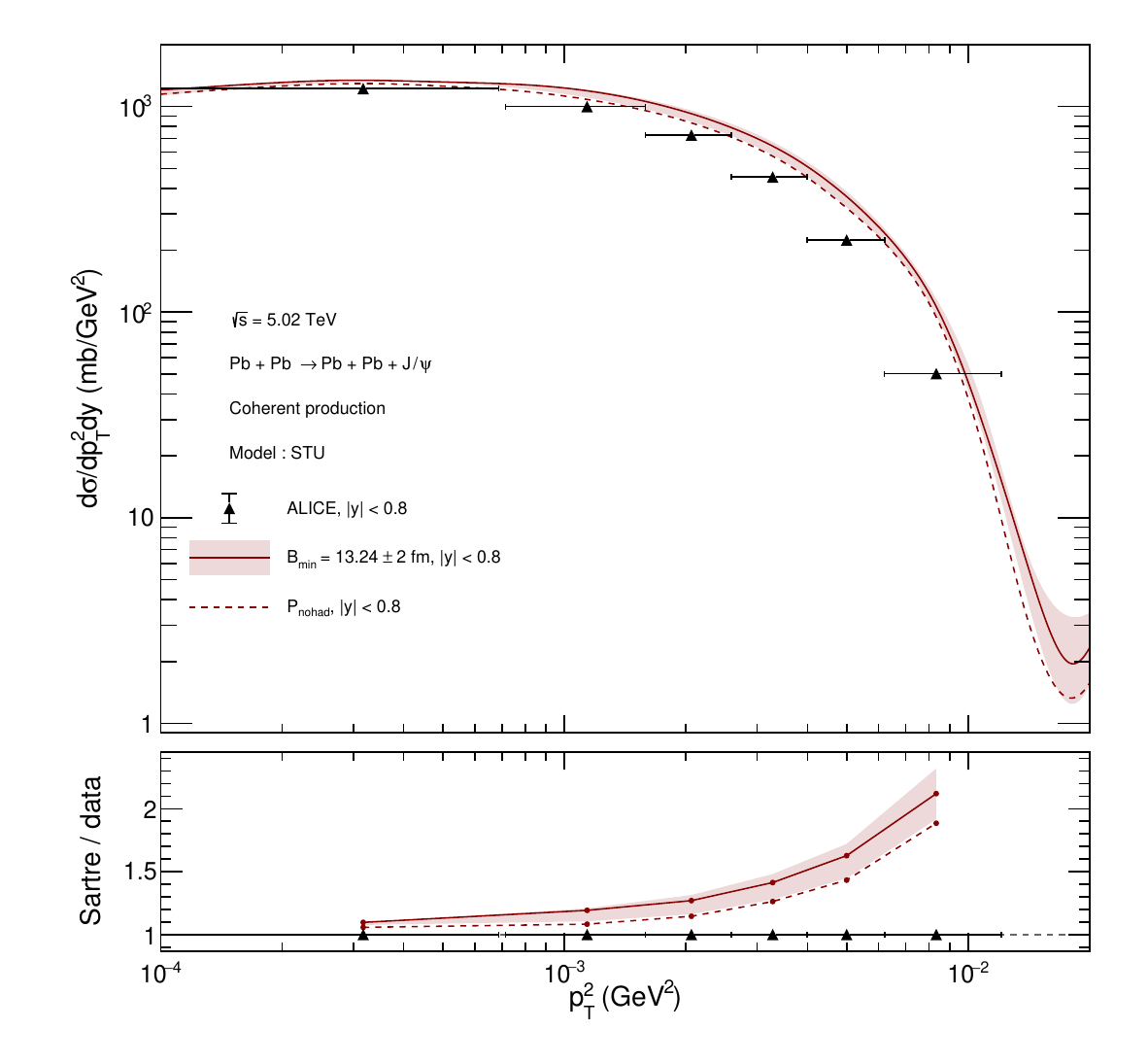}
    \caption{ALICE, $|y|<0.8$ (STU).}
    \label{fig:pt-alice-limits-STU}
\end{subfigure}
\hfill
\begin{subfigure}[b]{0.48\textwidth}
    \centering
    \includegraphics[width=\linewidth]{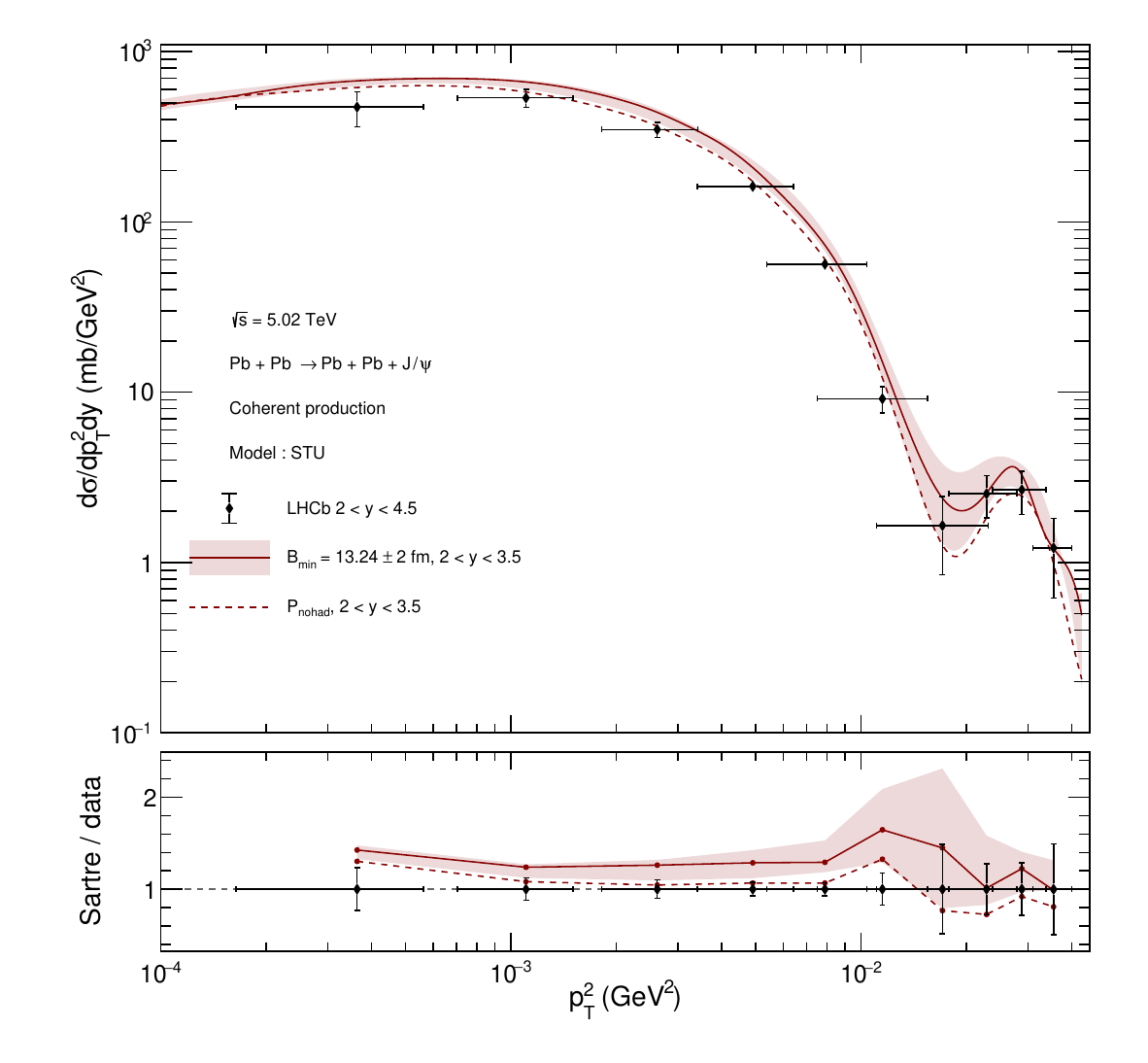}
    \caption{LHCb, $2<y<3.5$ (STU).}
    \label{fig:pt-lhcb-limits-STU}
\end{subfigure}
\caption{Transverse momentum spectra of coherent $J/\psi$ photoproduction
in Pb+Pb UPCs at $\sqrt{s_{NN}}=5.02$~TeV: sensitivity to the
ultra-peripheral condition. Bands: sharp cut-off $B_{\min}=13.24\pm2$~fm, compared with the Glauber $P_{\mathrm{nohad}}$ prescription. Top: MZ parameter
set. Bottom: STU parameter set. Left: $|y|<0.8$ compared with ALICE~\protect\cite{ALICE:2021tyx}. Right: forward rapidity compared with LHCb~\protect\cite{LHCb:2022ahs}. The calculation covers $2<y<3.5$ and the data
$2<y<4.5$.}
\label{fig:pt-5020}
\end{figure*}

\begin{figure*}[p]
\centering
\begin{subfigure}[b]{0.48\textwidth}
    \centering
    \includegraphics[width=\linewidth]{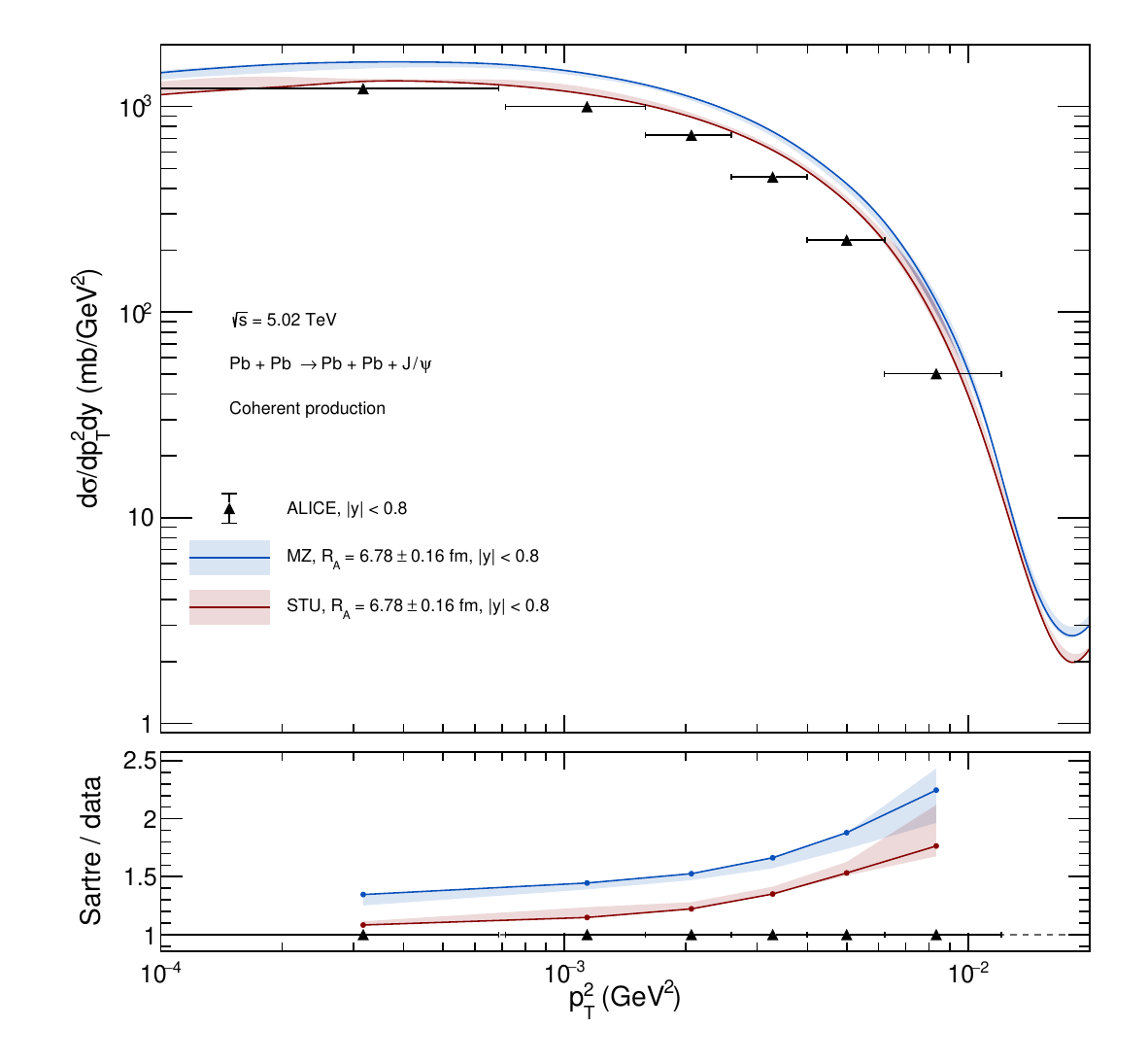}
    \caption{ALICE, sharp $B_{\min}$ cut.}
    \label{fig:pt-alice-radii}
\end{subfigure}
\hfill
\begin{subfigure}[b]{0.48\textwidth}
    \centering
    \includegraphics[width=\linewidth]{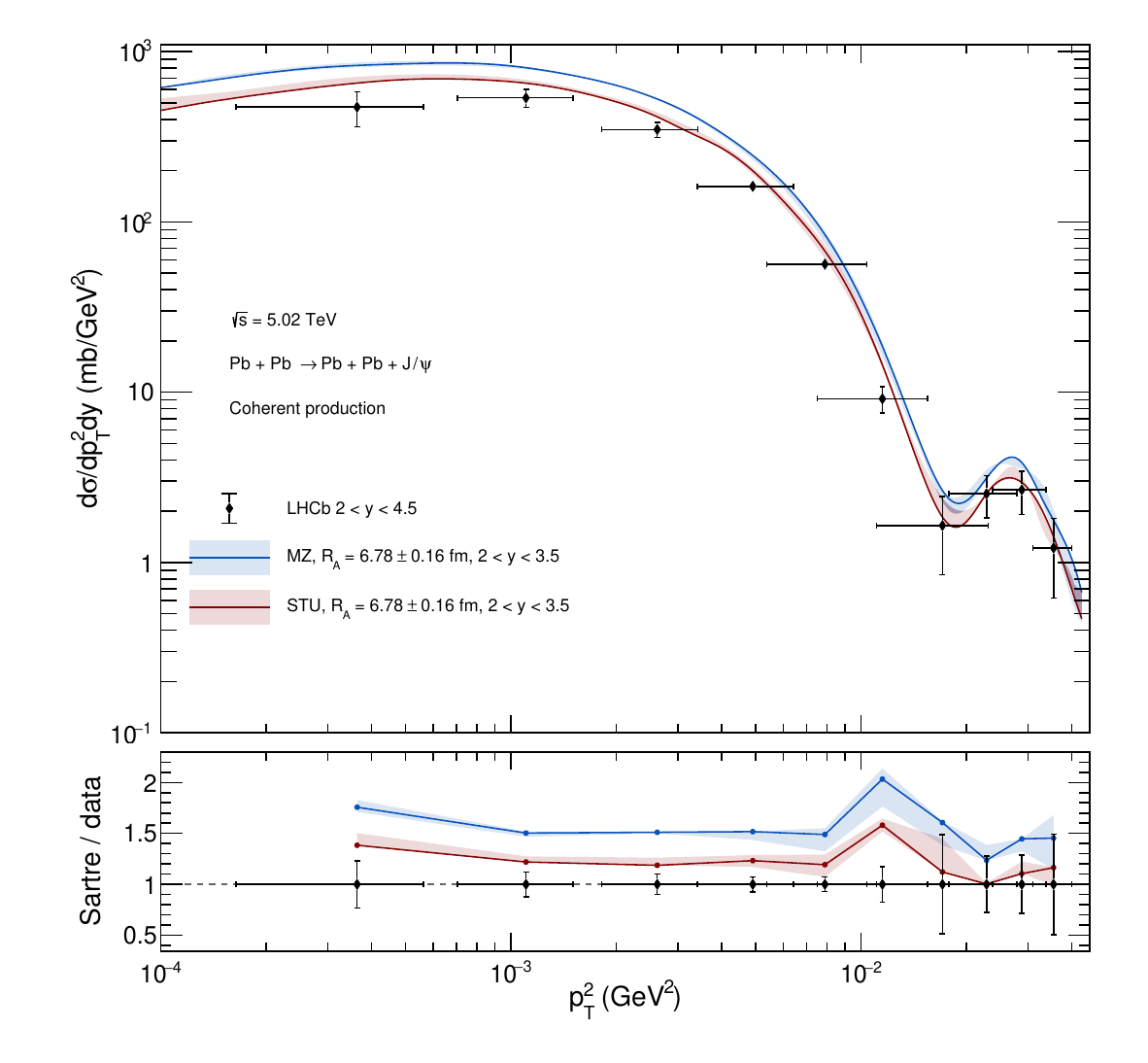}
    \caption{LHCb, sharp $B_{\min}$ cut.}
    \label{fig:pt-lhcb-radii}
\end{subfigure}
\\[1ex]
\begin{subfigure}[b]{0.48\textwidth}
    \centering
    \includegraphics[width=\linewidth]{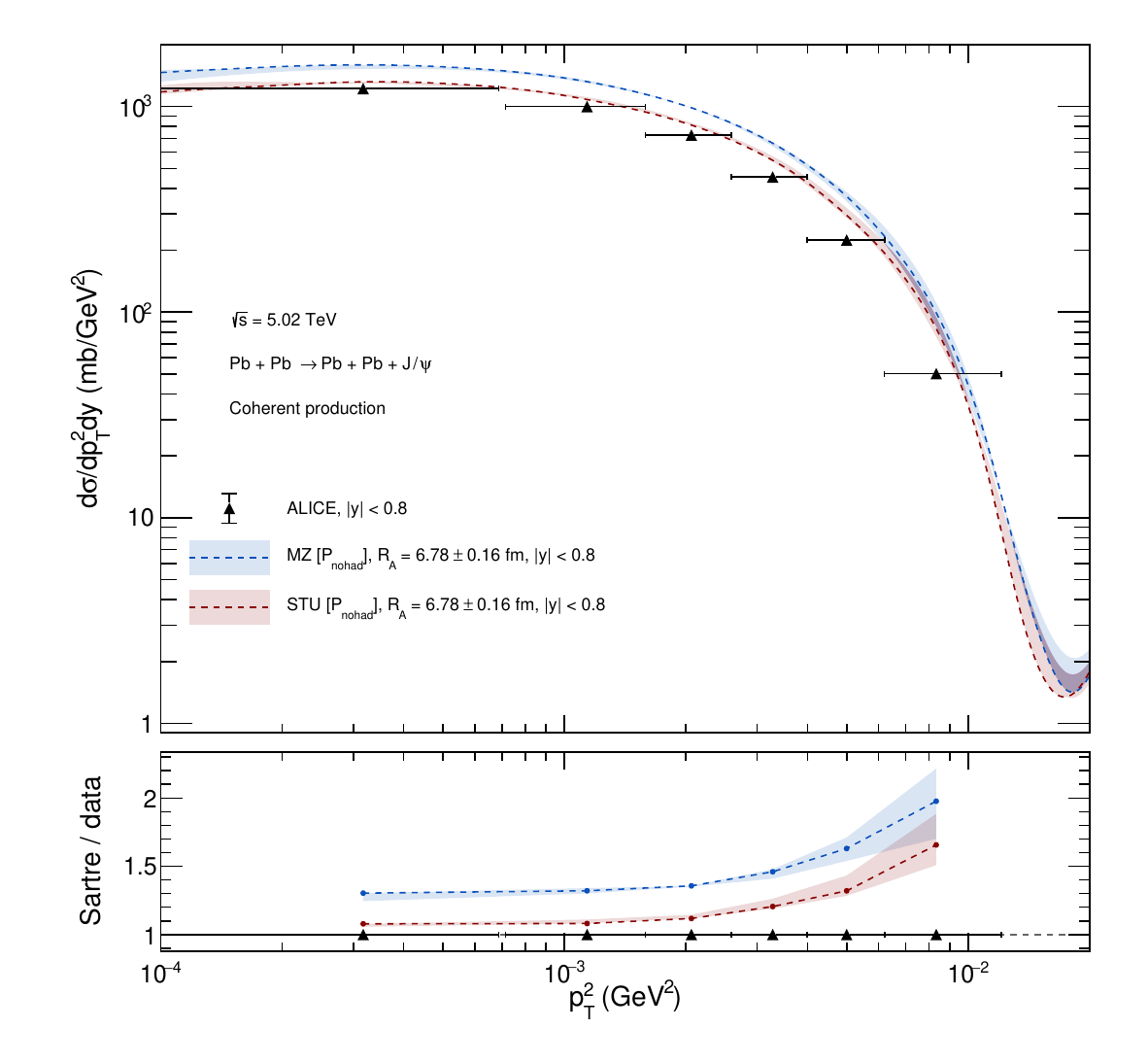}
    \caption{ALICE, Glauber $P_{\mathrm{nohad}}$.}
    \label{fig:pt-alice-radii-pnohad}
\end{subfigure}
\hfill
\begin{subfigure}[b]{0.48\textwidth}
    \centering
    \includegraphics[width=\linewidth]{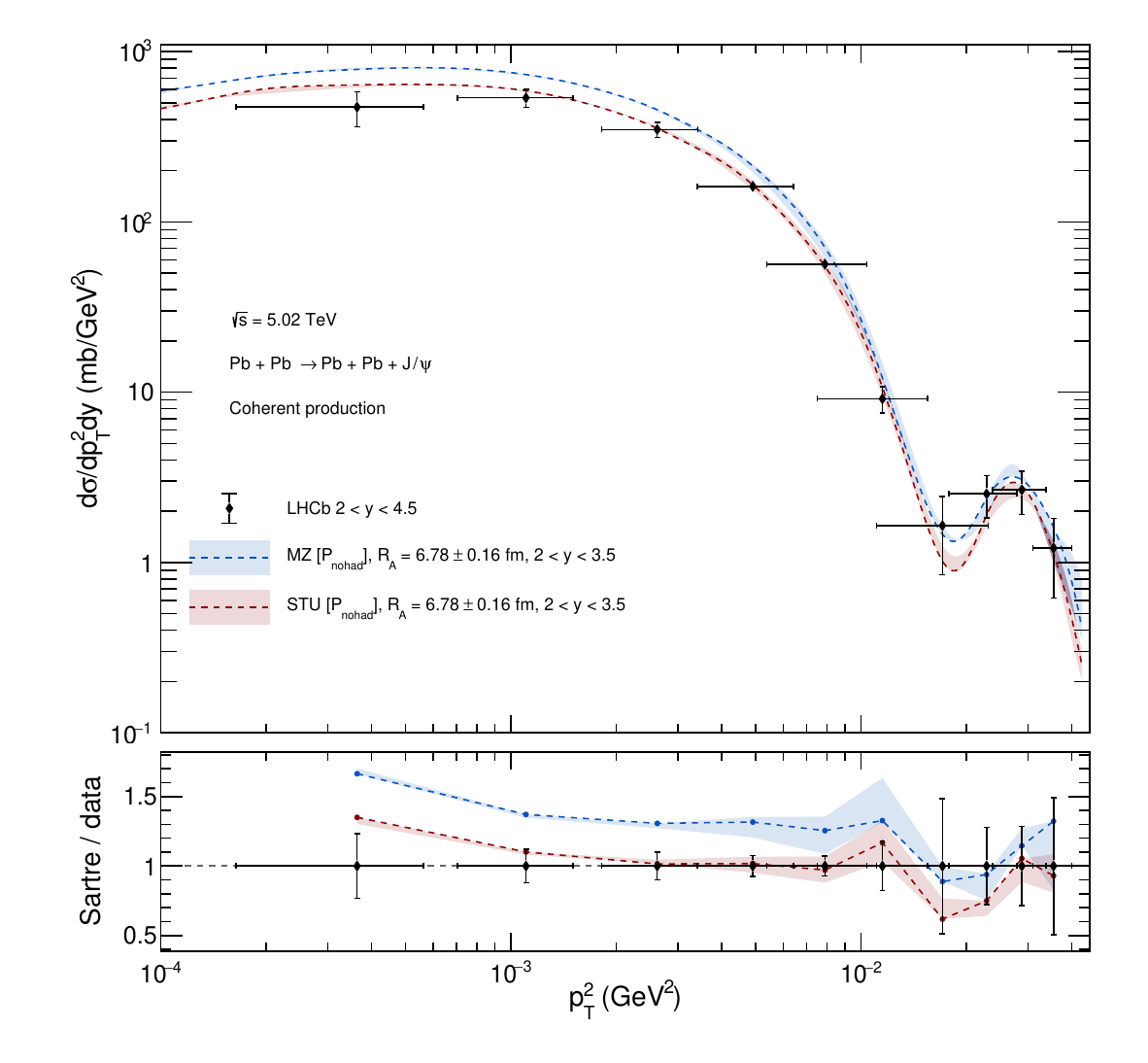}
    \caption{LHCb, Glauber $P_{\mathrm{nohad}}$.}
    \label{fig:pt-lhcb-radii-pnohad}
\end{subfigure}
\caption{As Fig.~\ref{fig:pt-5020}, but the bands show the variation of the Woods--Saxon radius of Pb from $R_A=6.62$ to $6.94$~fm, with the line at $6.78$~fm (see text). Top: sharp $B_{\min}$ cut. Bottom:
Glauber $P_{\mathrm{nohad}}$. Left: ALICE~\protect\cite{ALICE:2021tyx}.
Right: LHCb~\protect\cite{LHCb:2022ahs}.}
\label{fig:pt-5020-radii}
\end{figure*}

\begin{figure*}[p]
\centering
\begin{subfigure}[b]{0.48\textwidth}
    \centering
    \includegraphics[width=\linewidth]{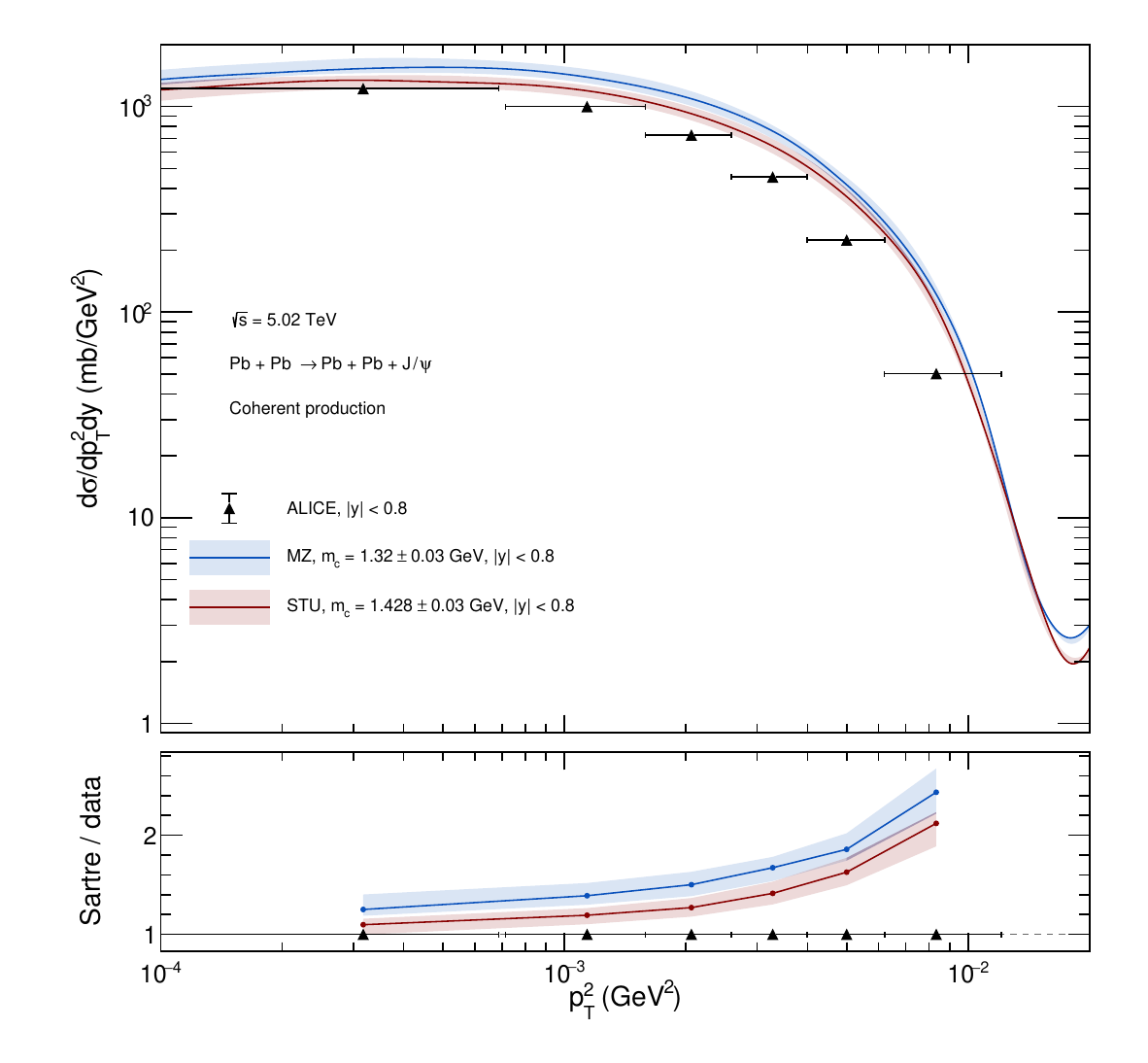}
    \caption{ALICE, sharp $B_{\min}$ cut.}
    \label{fig:pt-alice-mc}
\end{subfigure}
\hfill
\begin{subfigure}[b]{0.48\textwidth}
    \centering
    \includegraphics[width=\linewidth]{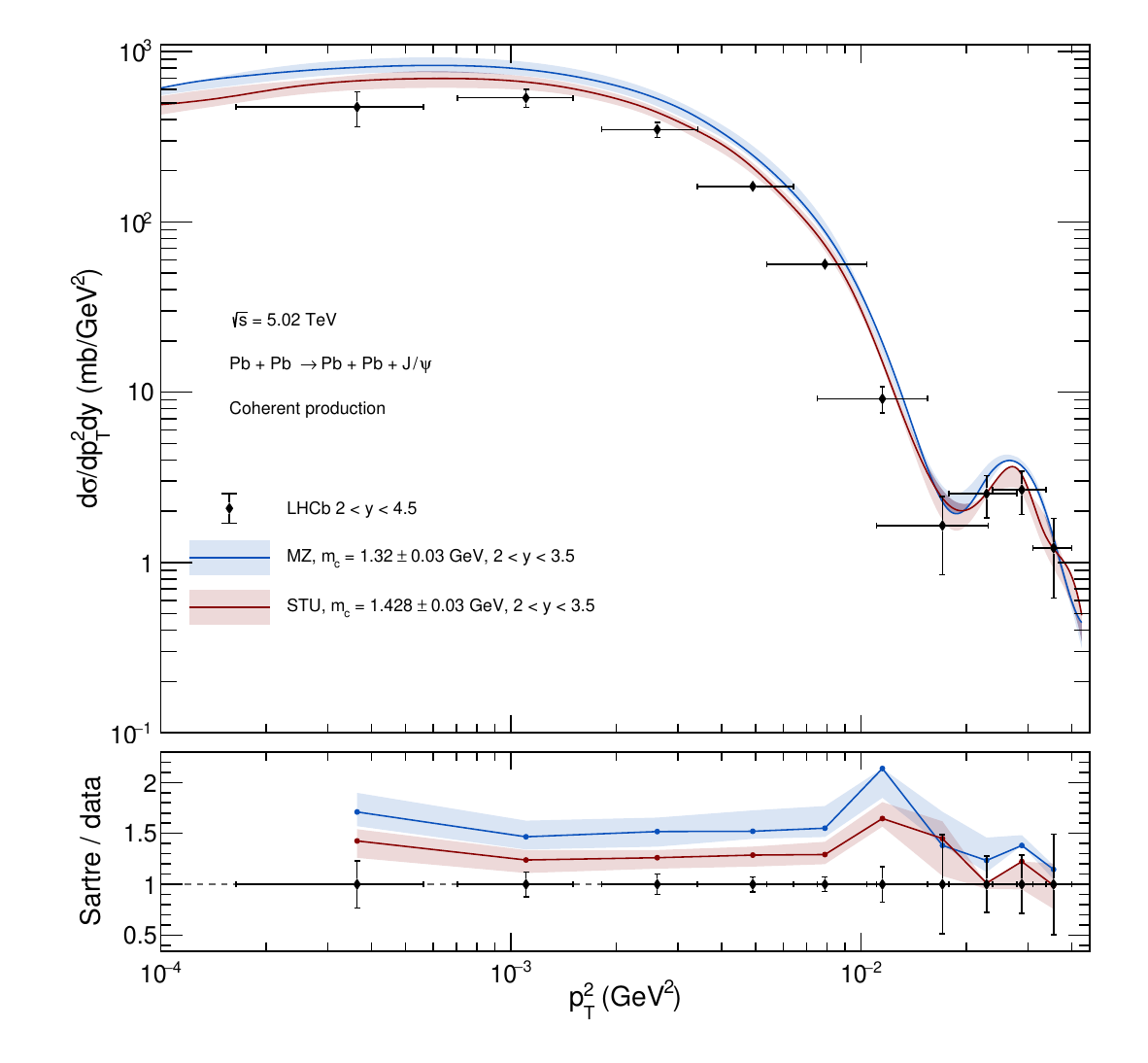}
    \caption{LHCb, sharp $B_{\min}$ cut.}
    \label{fig:pt-lhcb-mc}
\end{subfigure}
\\[1ex]
\begin{subfigure}[b]{0.48\textwidth}
    \centering
    \includegraphics[width=\linewidth]{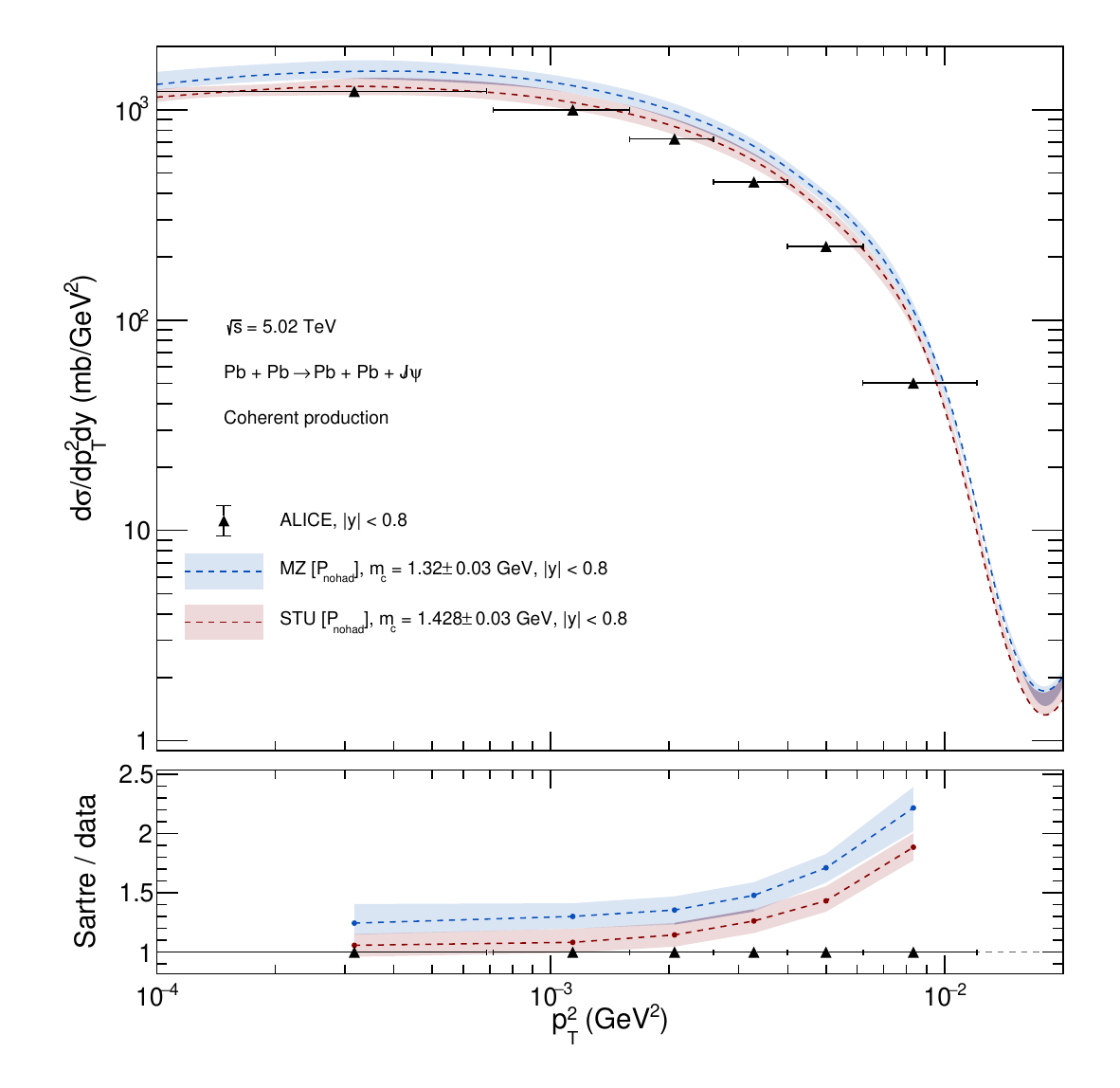}
    \caption{ALICE, Glauber $P_{\mathrm{nohad}}$.}
    \label{fig:pt-alice-mc-pnohad}
\end{subfigure}
\hfill
\begin{subfigure}[b]{0.48\textwidth}
    \centering
    \includegraphics[height = 7.5cm,width=\linewidth]{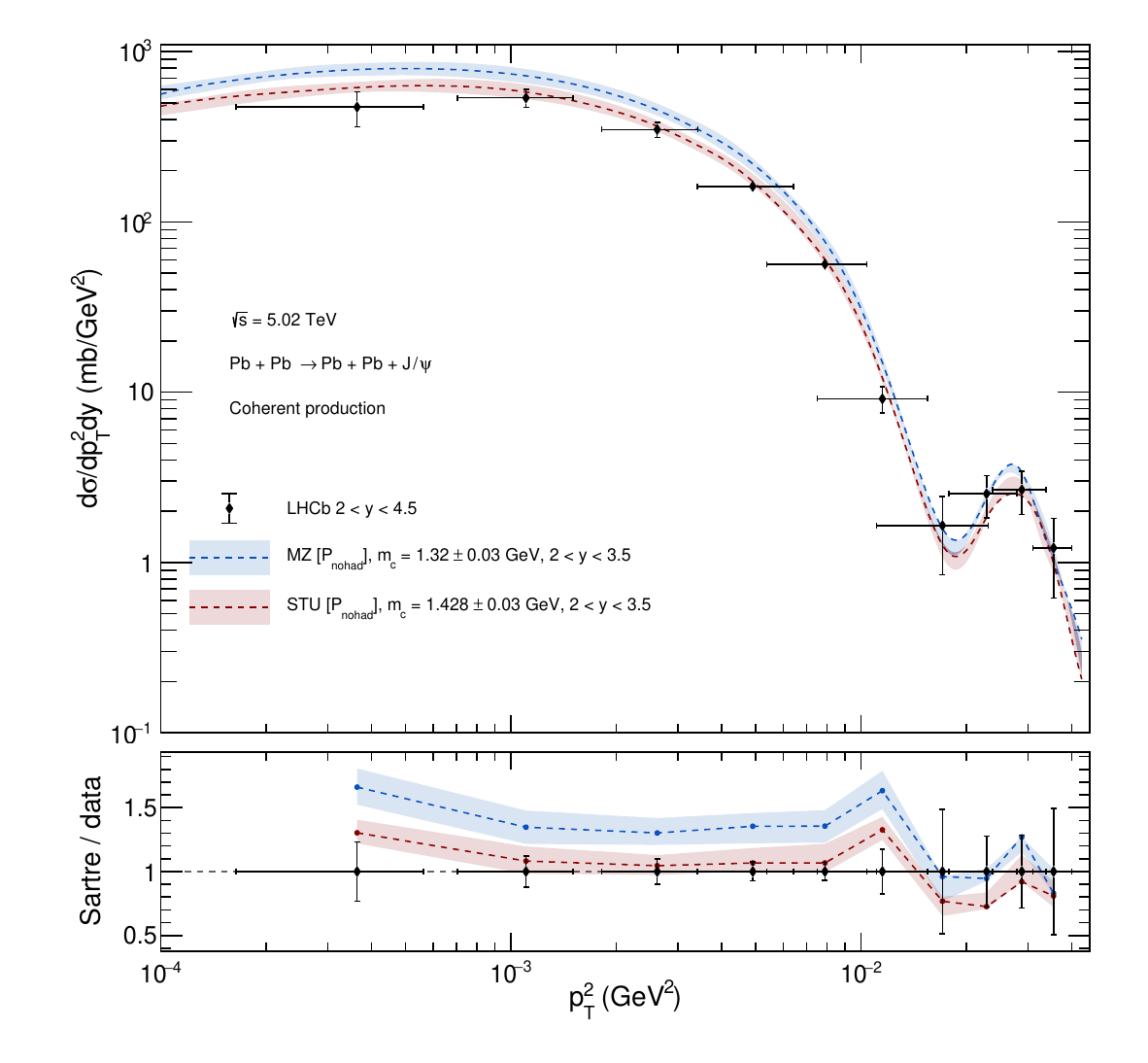}
    \caption{LHCb, Glauber $P_{\mathrm{nohad}}$.}
    \label{fig:pt-lhcb-mc-pnohad}
\end{subfigure}
\caption{As Fig.~\ref{fig:pt-5020}, but the bands show the variation of the
charm-quark mass, by $\pm0.03$~GeV around $m_c=1.321$~GeV (MZ) and $1.428$~GeV (STU). Top: sharp $B_{\min}$ cut. Bottom:
Glauber $P_{\mathrm{nohad}}$. Left: ALICE~\protect\cite{ALICE:2021tyx}.
Right: LHCb~\protect\cite{LHCb:2022ahs}.}
\label{fig:pt-5020-mc}
\end{figure*}

In Figs.~\ref{fig:pt-5020},~\ref{fig:pt-5020-radii} and~\ref{fig:pt-5020-mc} we show the transverse-momentum spectra for central rapidities with $|y|<0.8$ from ALICE and for forward rapidities with $2<y<3.5$ from LHCb. We see that the ALICE data exhibits a sharper drop with $p_T^2$ than the model, but is still reasonably well described. For the LHCb data the model reproduces the shape well. Since the calculation covers $2<y<3.5$ and the data $2<y<4.5$, the normalisations cannot be compared directly.  We again vary the cut-off $B_{\min}$ and $P_{\rm nohad}$, and the charm mass, and in addition we vary the nuclear radius. The neutron skin of $^{208}$Pb and exclusive $\pi^+\pi^-$ production at RHIC show that the gluonic radius of a nucleus can be larger than its charge radius. We therefore follow Ref.~\cite{Mantysaari:2022sux} and enlarge the Woods--Saxon radius of Pb from $6.62$ fm to $6.78$ and $6.94$~fm. In Fig.~\ref{fig:pt-5020-radii} the line shows $R_A=6.78$~fm and the band runs from the default $6.62$~fm up to $6.94$~fm.

The $p_T^2$-spectrum is sensitive to the nuclear geometry, where the first minimum depends on the size of the nucleus. With a hard sphere the first zero of the form factor is at $p_TR_A\simeq4.5$, which with an effective radius of around $7$~fm yields $p_T^2\simeq0.016$~GeV$^2$. Increasing $R_A$ therefore shifts the position of the dip to smaller $p_T^2$ and its depth is likewise changed. It hardly changes ${\rm d}\sigma/{\rm d}y$, however. At fixed $A$ the coherent peak becomes narrower, with a width in $p_T^2$ that scales like $1/R_A^2$, which alone would reduce the integrated cross section. The larger transverse area also raises the amplitude at $p_T=0$, since in the saturation regime the dipole scatters off more of the nucleus. The two effects nearly cancel.

\begin{figure}[htbp]
  \centering
  \begin{subfigure}{0.49\textwidth}
    \includegraphics[width=\textwidth]{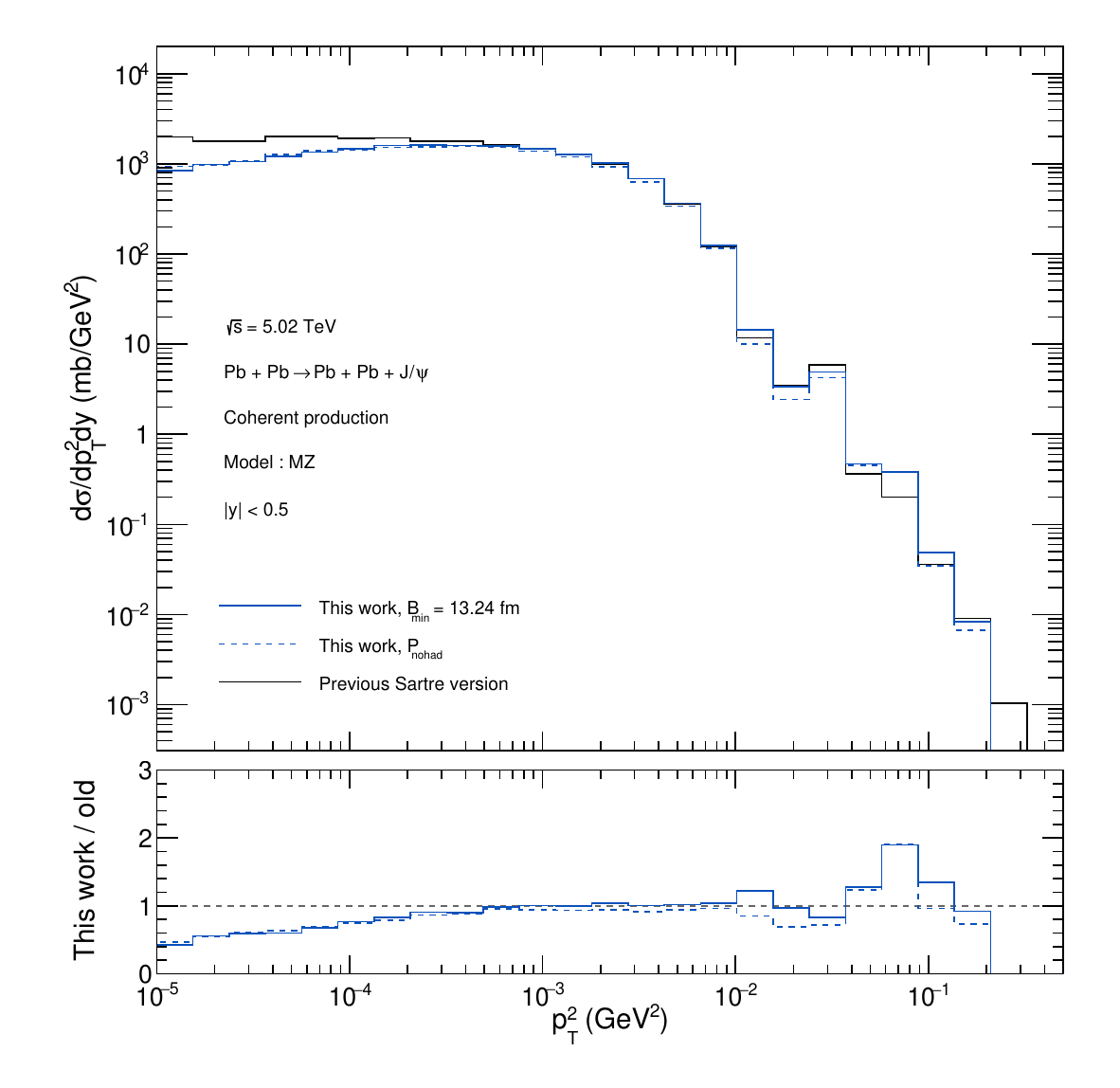}
    \caption{MZ, $|y|<0.5$.}
  \end{subfigure}
  \begin{subfigure}{0.49\textwidth}
    \includegraphics[height=7.6cm,width=\textwidth]{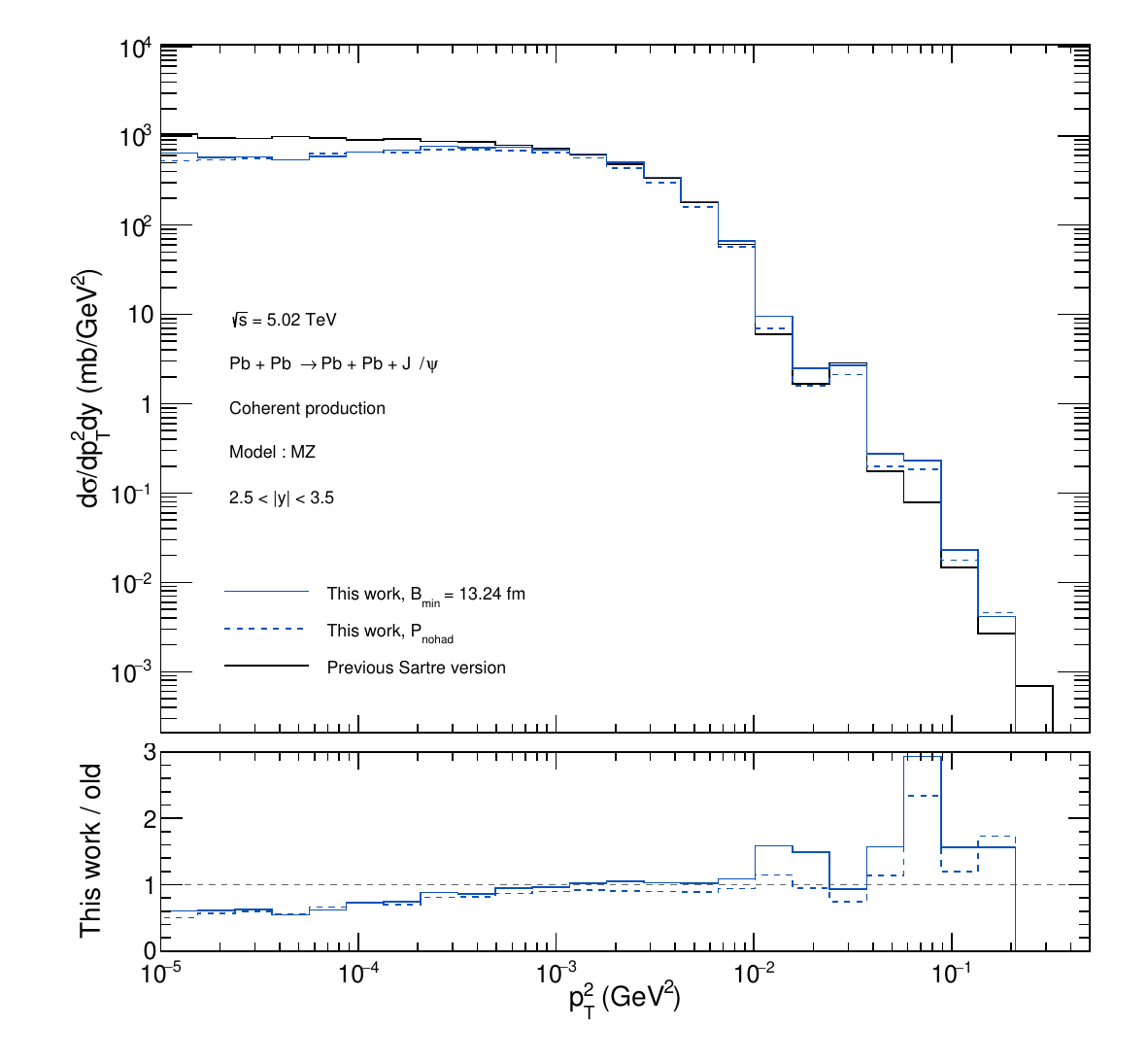}
    \caption{MZ, $2.5<|y|<3.5$.}
  \end{subfigure}
  \begin{subfigure}{0.49\textwidth}
    \includegraphics[width=\textwidth]{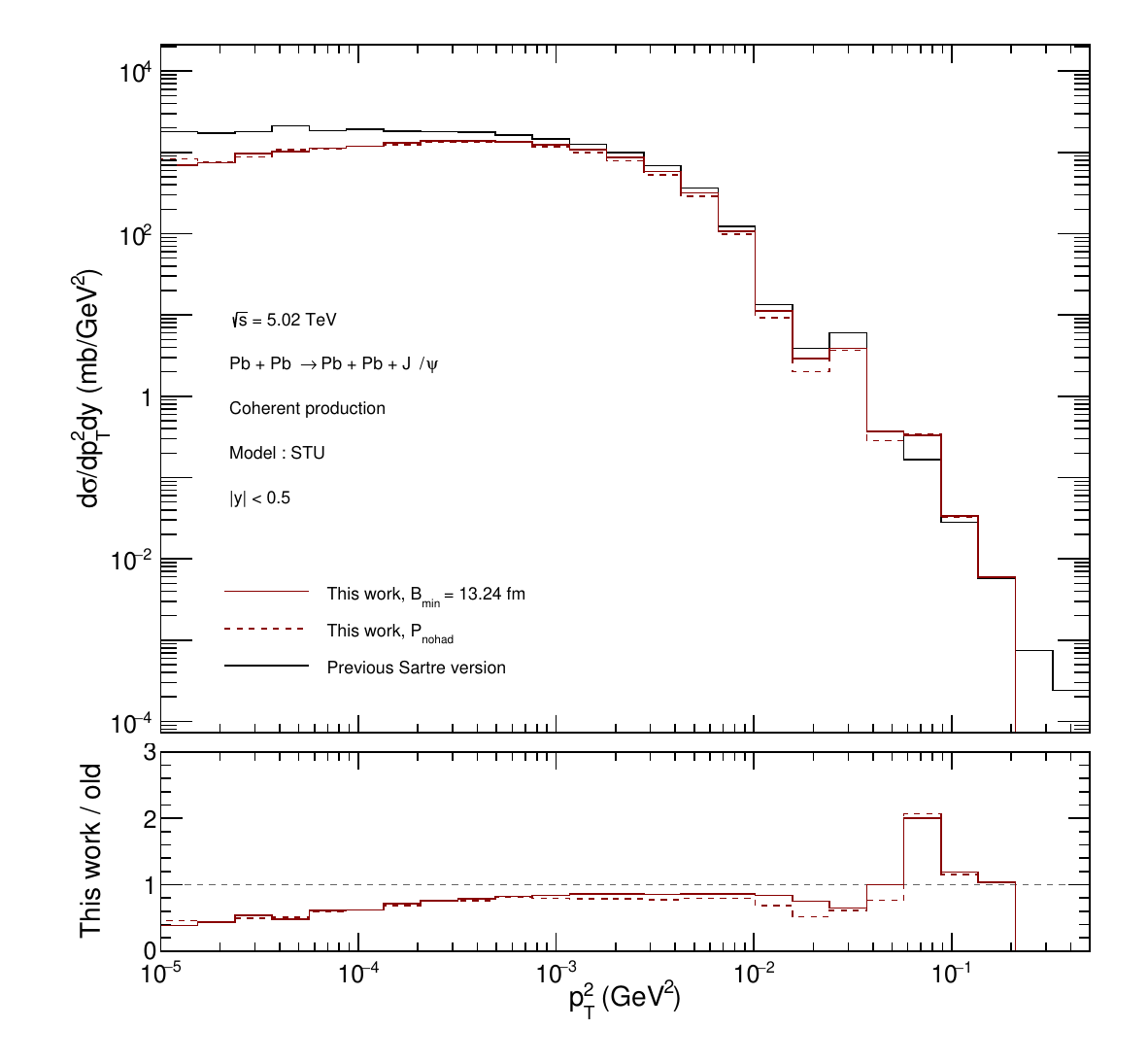}
    \caption{STU, $|y|<0.5$.}
  \end{subfigure}
  \begin{subfigure}{0.49\textwidth}
    \includegraphics[width=\textwidth]{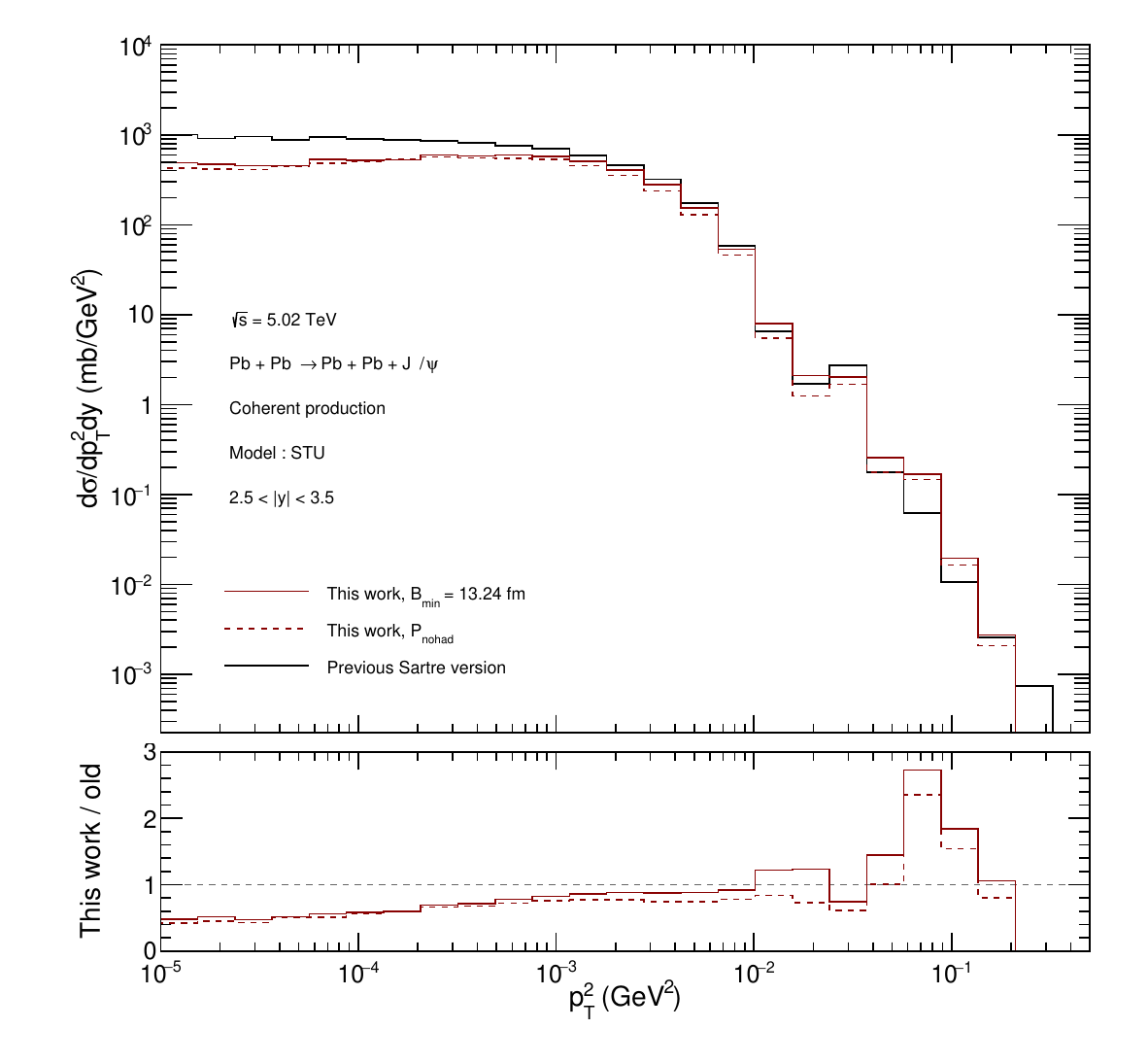}
    \caption{STU, $2.5<|y|<3.5$.}
  \end{subfigure}
  \caption{Coherent $J/\psi$ $p_T^2$-spectra in Pb+Pb UPCs at $\sqrt{s_{NN}}=5.02$~TeV from this work, with the sharp cut-off $B_{\min}=13.24$~fm (solid) and the Glauber $P_{\rm nohad}$ (dashed), compared with the previous version of \sartre, which uses the factorised form of Eq.~(\ref{eq:epa}) with $|t|=p_T^2$. The lower panels show the ratio of this work to the previous version.}
  \label{fig:oldnew}
\end{figure}

Figure~\ref{fig:oldnew} compares the new calculation with the previous version of \sartre \cite{Toll:2012mb,Toll:2013gda,Sambasivam:2019gdd}, which used the factorised form of Eq.~(\ref{eq:epa}) with $|t|=p_T^2$. This version had neither the photon transverse momentum nor the interference. Both versions use the same dipole amplitude. For $10^{-3}\lesssim p_T^2\lesssim10^{-2}$~GeV$^2$ they agree well. At smaller $p_T^2$ the new result is lower, by up to a factor of two in the lowest bin, because the two amplitudes interfere destructively. This also holds at forward rapidity. There the contribution with the harder photon is only a minor part of ${\rm d}\sigma/{\rm d}y$, but it has the larger photon--nucleus amplitude. Where its photon field reaches, $B\lesssim\gamma/\omega\approx10$--$30$~fm, its interference with the dominant contribution lowers the spectrum at $p_T^2\lesssim3\times10^{-4}$~GeV$^2$. Around the second diffractive minimum the new result is two to three times higher, since the photon transverse momentum smears out the minimum.

\subsubsection{Pb+Pb collisions at \texorpdfstring{$\sqrt{s_{NN}}=2.76$}{sqrt(sNN)=2.76} and \texorpdfstring{$5.36$}{5.36}~TeV}
\label{sec:res-pbpb-other}

\begin{figure*}[htbp]
\centering
\begin{subfigure}[b]{0.48\textwidth}
    \centering
    \includegraphics[width=\linewidth]{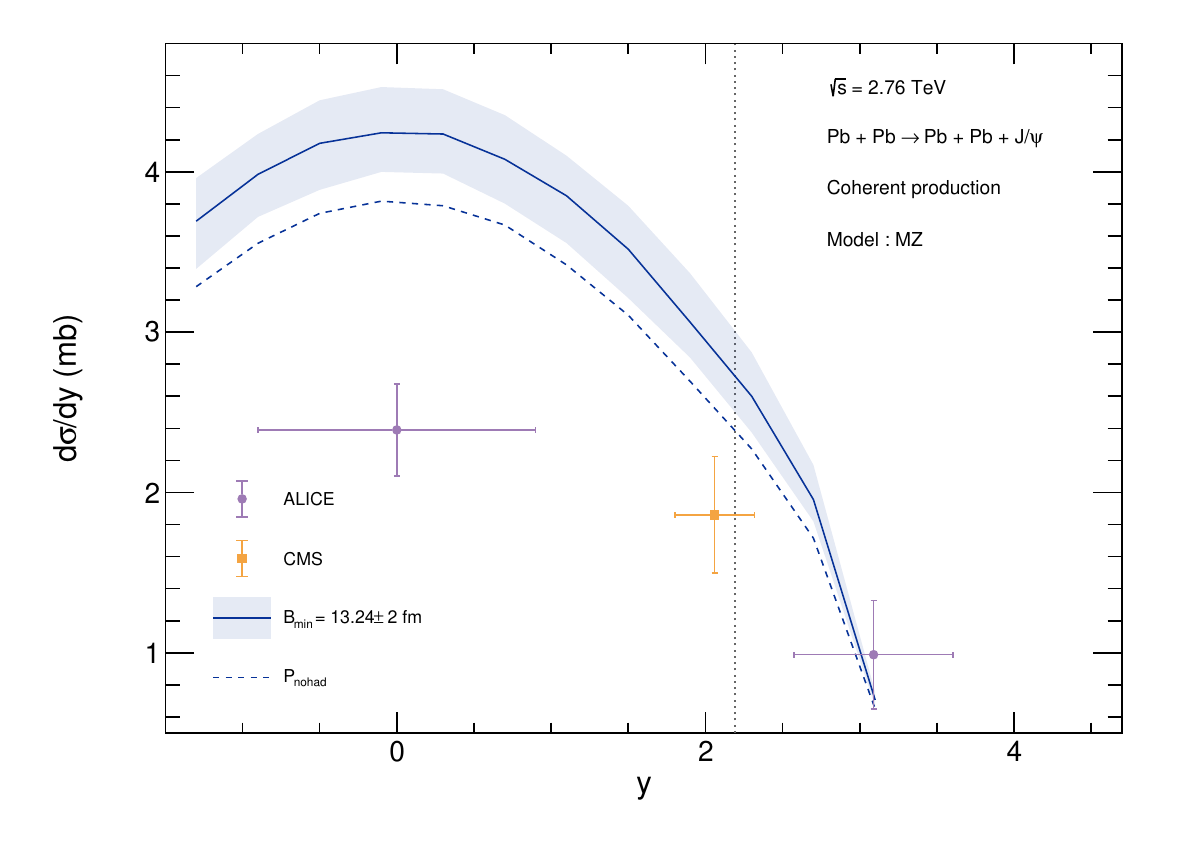}
    \caption{Ultra-peripheral condition (MZ).}
    \label{fig:dy-2760-MZ}
\end{subfigure}
\hfill
\begin{subfigure}[b]{0.48\textwidth}
    \centering
    \includegraphics[width=\linewidth]{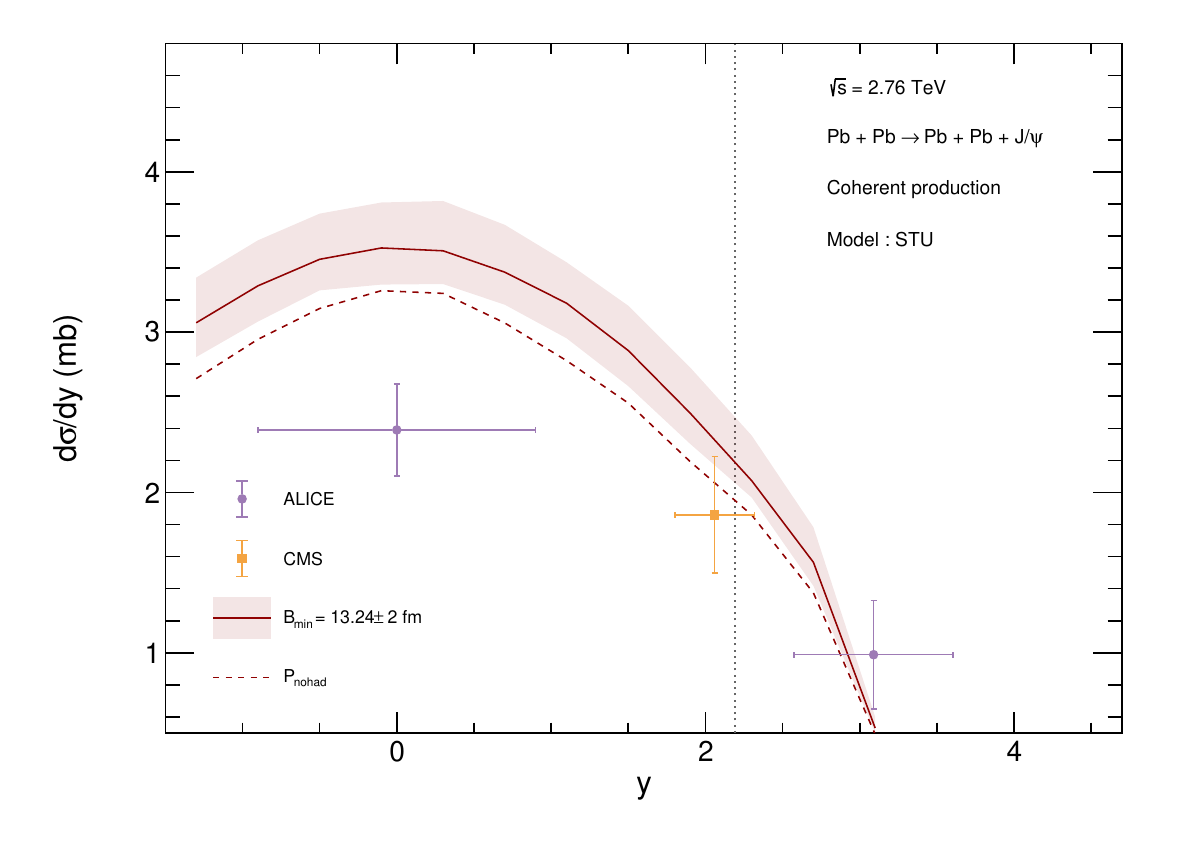}
    \caption{Ultra-peripheral condition (STU).}
    \label{fig:dy-2760-STU}
\end{subfigure}

\begin{subfigure}[b]{0.48\textwidth}
    \centering
    \includegraphics[width=\linewidth]{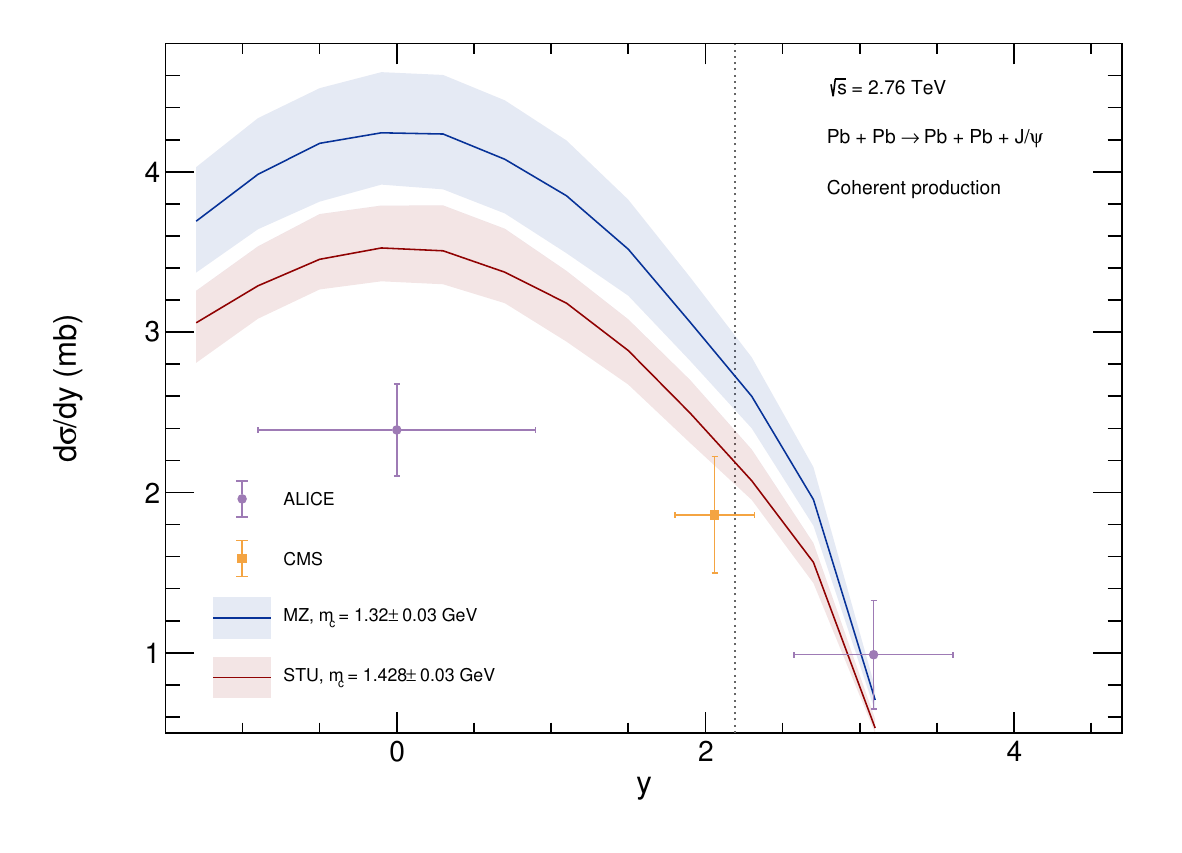}
    \caption{Charm-quark mass ($B$ cut-off).}
    \label{fig:dy-2760-models}
\end{subfigure}
\hfill
\begin{subfigure}[b]{0.48\textwidth}
    \centering
    \includegraphics[width=\linewidth]{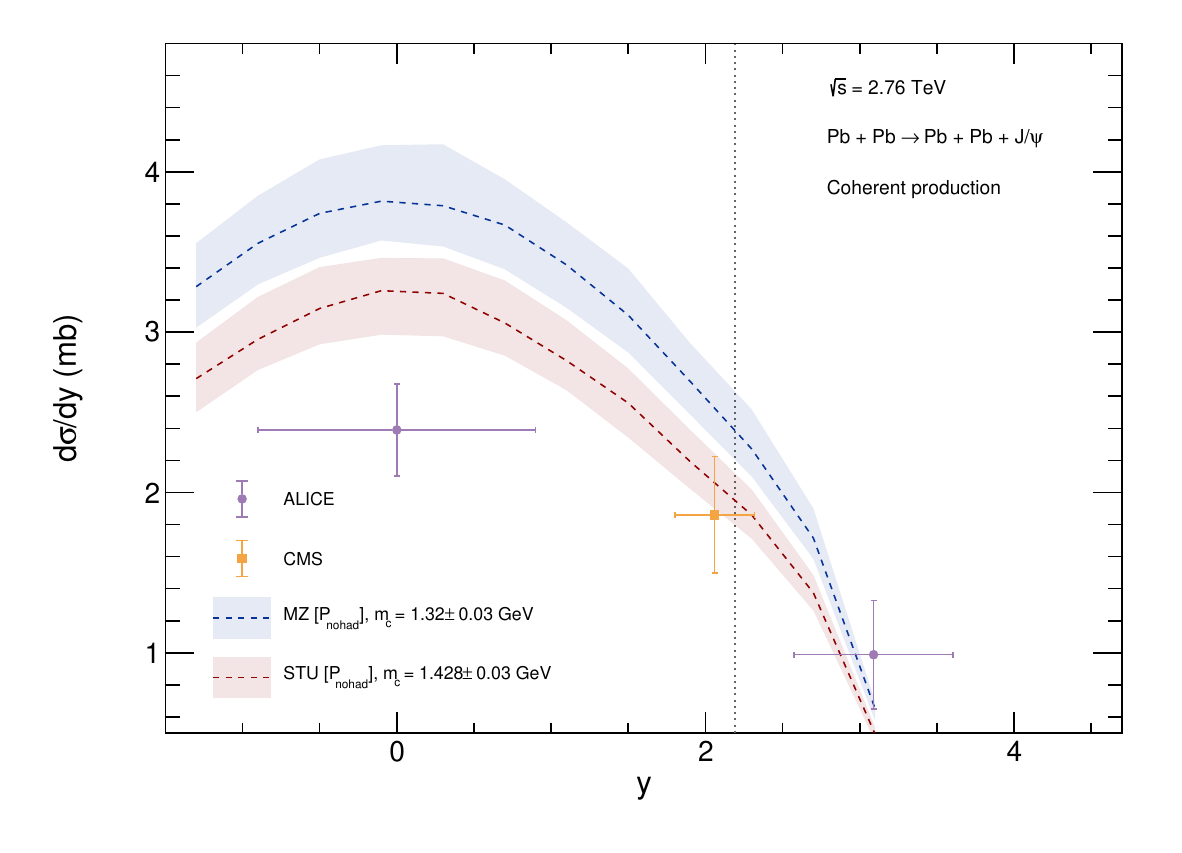}
    \caption{Charm-quark mass ($P_{\mathrm{nohad}}$).}
    \label{fig:dy-2760-Pnohad-models}
\end{subfigure}

\caption{Rapidity distribution of coherent $J/\psi$ photoproduction in
Pb+Pb UPCs at 2.76 TeV compared with
ALICE~\protect\cite{ALICE:2013wjo,ALICE:2012yye} and CMS~\protect\cite{CMS:2016itn} data. The dotted vertical lines mark $\xpom=0.01$ and beyond them the curves are an extrapolation.}
\label{fig:dy-2760}
\end{figure*}

\begin{figure*}[htbp]
\centering
\begin{subfigure}[b]{0.48\textwidth}
    \centering
    \includegraphics[width=\linewidth]{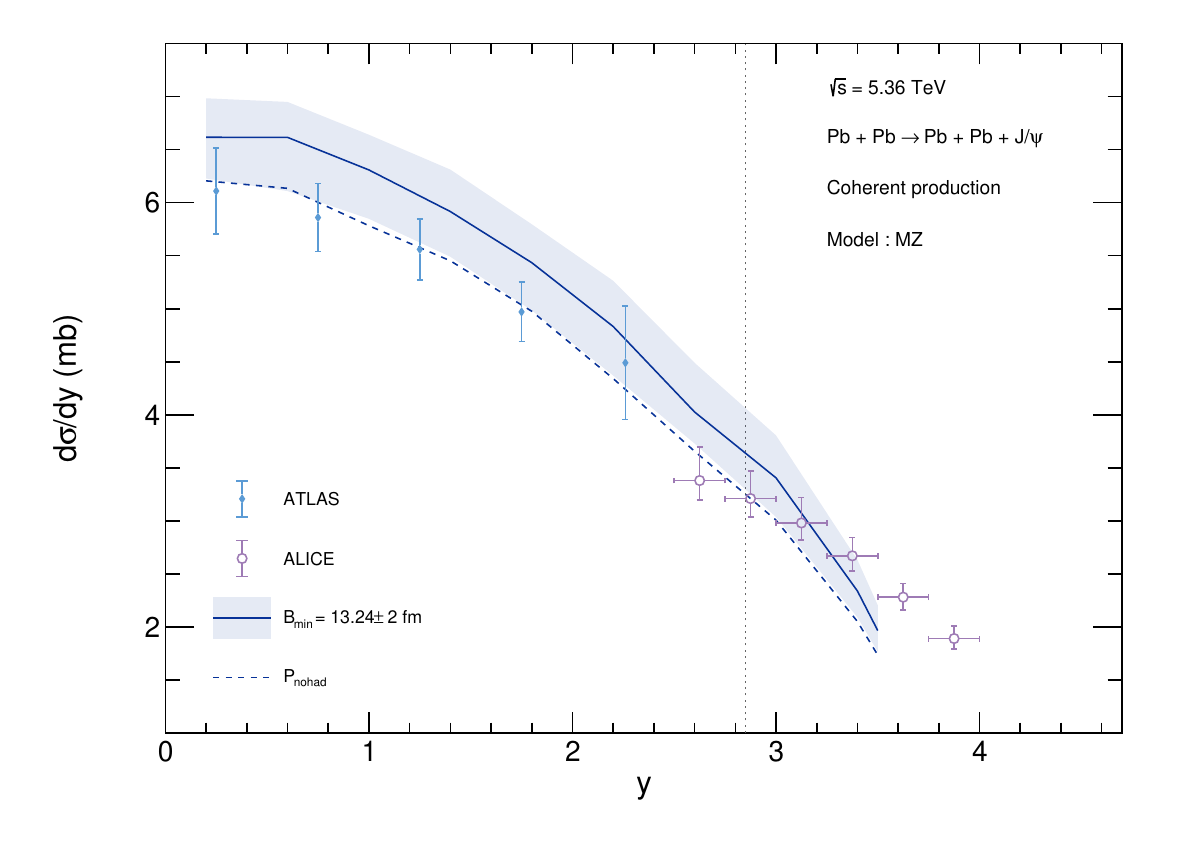}
    \caption{Ultra-peripheral condition (MZ).}
    \label{fig:dy-5360-MZ}
\end{subfigure}
\hfill
\begin{subfigure}[b]{0.48\textwidth}
    \centering
    \includegraphics[width=\linewidth]{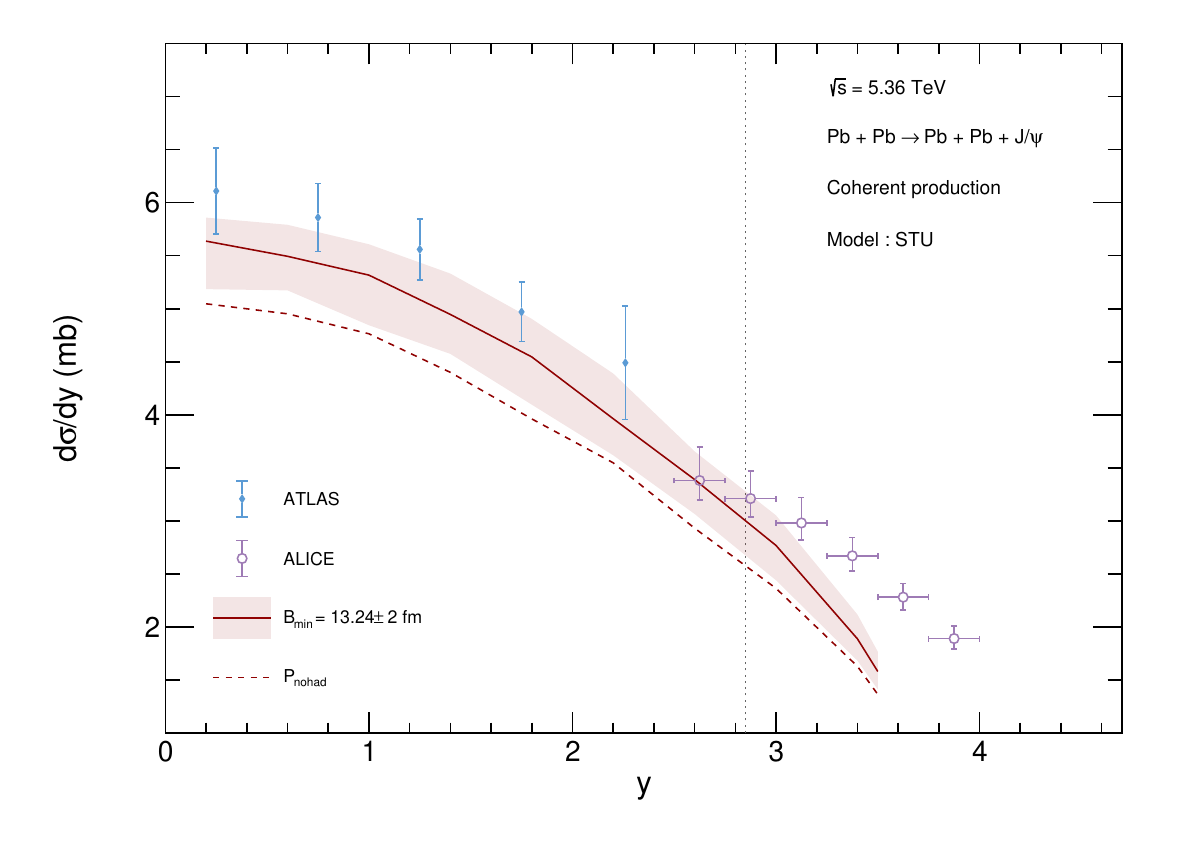}
    \caption{Ultra-peripheral condition (STU).}
    \label{fig:dy-5360-STU}
\end{subfigure}

\begin{subfigure}[b]{0.48\textwidth}
    \centering
    \includegraphics[width=\linewidth]{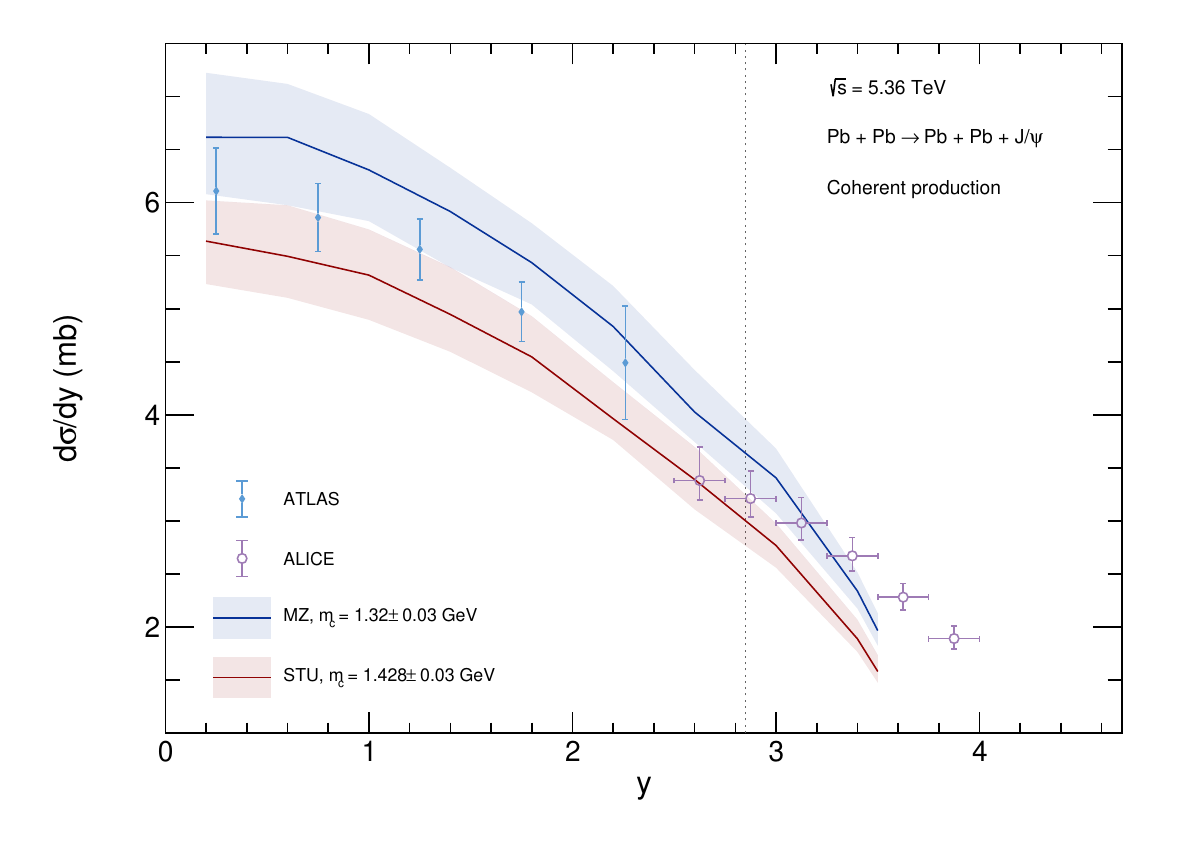}
    \caption{Charm-quark mass ($B$ cut-off).}
    \label{fig:dy-5360-models}
\end{subfigure}
\hfill
\begin{subfigure}[b]{0.48\textwidth}
    \centering
    \includegraphics[width=\linewidth]{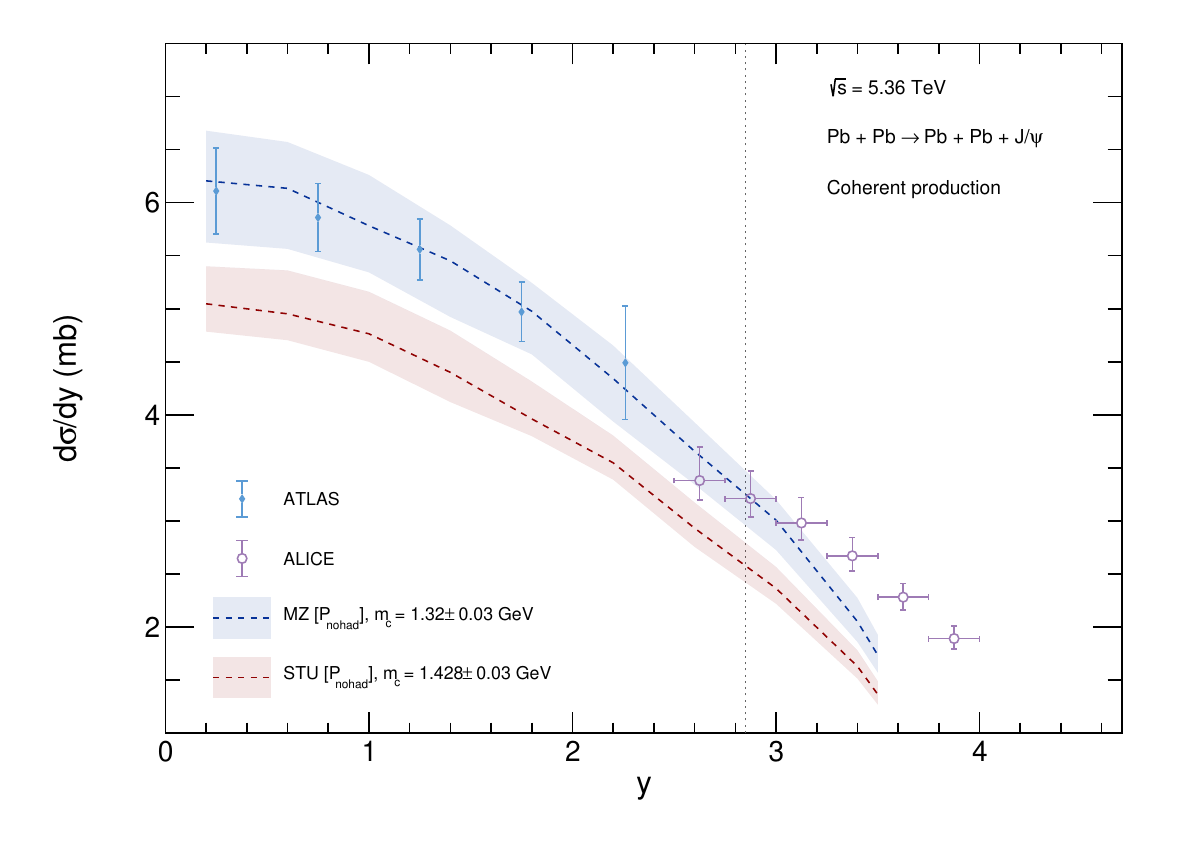}
    \caption{Charm-quark mass ($P_{\mathrm{nohad}}$).}
    \label{fig:dy-5360-Pnohad-models}
\end{subfigure}

\caption{Rapidity distribution of coherent $J/\psi$ photoproduction in
Pb+Pb UPCs at 5.36 TeV compared with ATLAS~\protect\cite{ATLAS:2025aav} and ALICE~\protect\cite{ALICE:2026mlg} data. The ALICE points are measured at $-4<y<-2.5$ and shown at positive rapidity. The dotted vertical lines mark $\xpom=0.01$ and beyond them the curves are an extrapolation.}
\label{fig:dy-5360}
\end{figure*}

Figures~\ref{fig:dy-2760} and~\ref{fig:dy-5360} show the same calculation at $\sqrt{s_{NN}}=2.76$ and
$5.36$~TeV. At $\sqrt{s_{NN}}=2.76$~TeV the model validity is for $|y|<2.2$, while for $\sqrt{s_{NN}}=5.36$ TeV it is $|y|<2.85$.
At larger rapidities the calculation describes the data at $5.36$~TeV, while at $2.76$~TeV the STU set is closer to the CMS point and MZ lies above it. At midrapidity, depending on the parameter set and ultra-peripheral condition, it lies 35--75\% above the ALICE point at $2.76$~TeV, while at $5.36$~TeV it agrees with ATLAS (note that this is the ATLAS measurement appearing in Fig. \ref{fig:dy-5020}, which was rescaled to the lower energy there).

\subsubsection{p+Pb collisions at \texorpdfstring{$\sqrt{s_{NN}}=5.02$}{sqrt(sNN)=5.02} and \texorpdfstring{$8.16$}{8.16}~TeV}
\label{sec:res-ppb}

\begin{figure*}[htbp]
\centering
\begin{subfigure}[b]{0.48\textwidth}
    \centering
    \includegraphics[width=\linewidth]{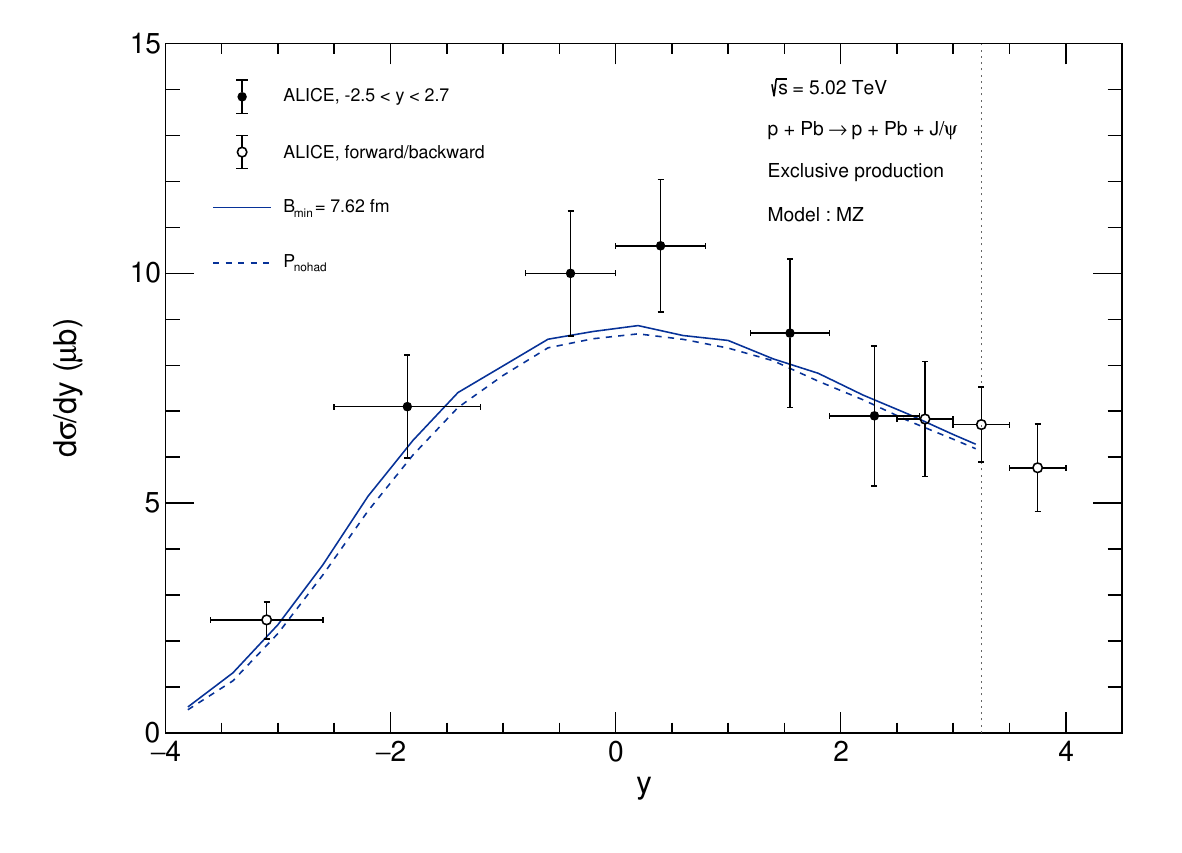}
    \caption{Ultra-peripheral condition (MZ).}
    \label{fig:dy-pPb-5020-MZ}
\end{subfigure}
\hfill
\begin{subfigure}[b]{0.48\textwidth}
    \centering
    \includegraphics[width=\linewidth]{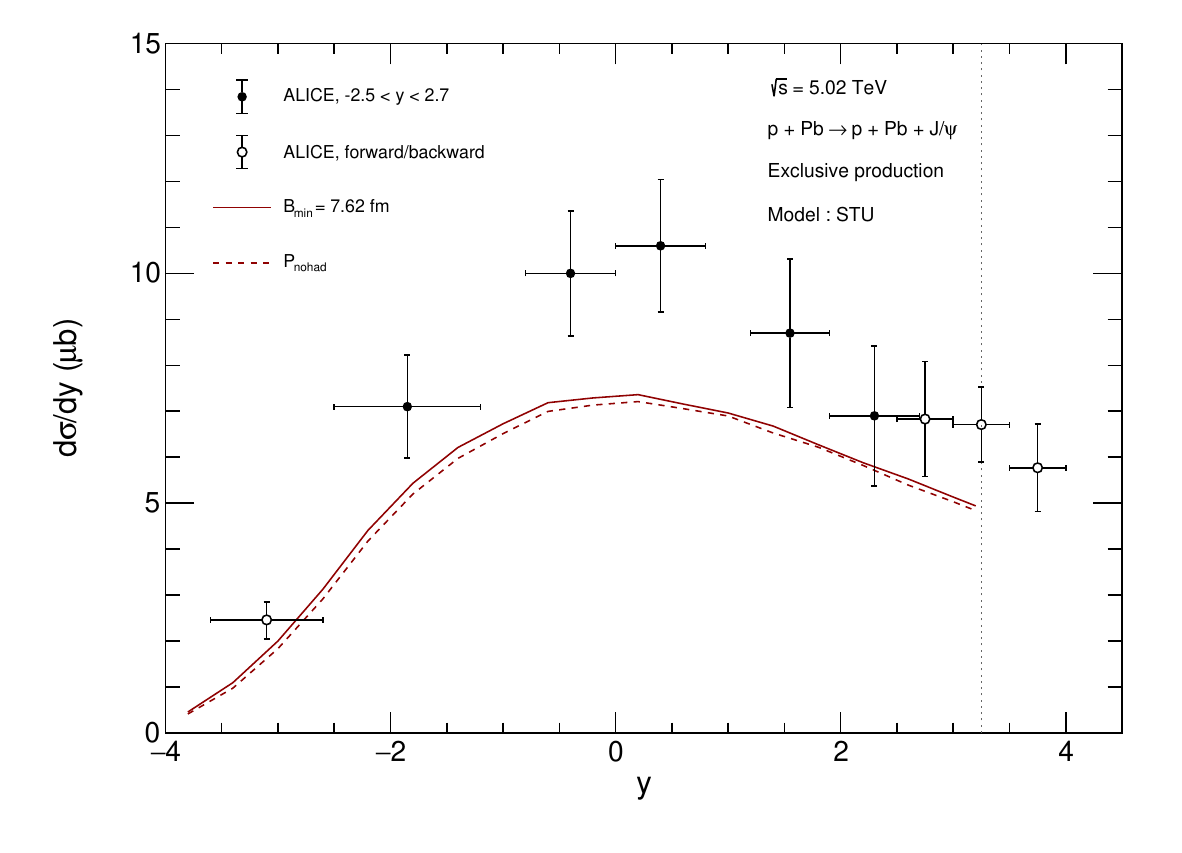}
    \caption{Ultra-peripheral condition (STU).}
    \label{fig:dy-pPb-5020-STU}
\end{subfigure}

\begin{subfigure}[b]{0.48\textwidth}
    \centering
    \includegraphics[width=\linewidth]{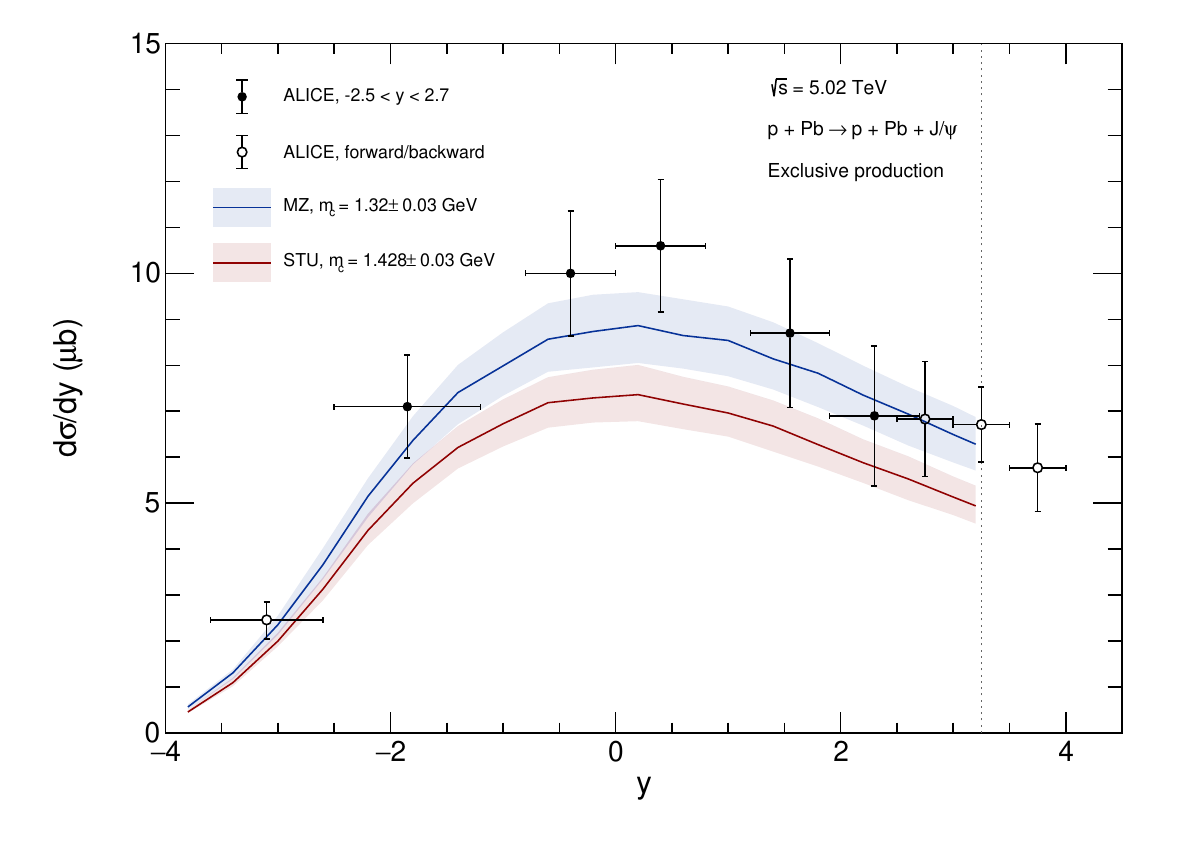}
    \caption{Charm-quark mass ($B$ cut-off).}
    \label{fig:dy-pPb-5020-models}
\end{subfigure}
\hfill
\begin{subfigure}[b]{0.48\textwidth}
    \centering
    \includegraphics[width=\linewidth]{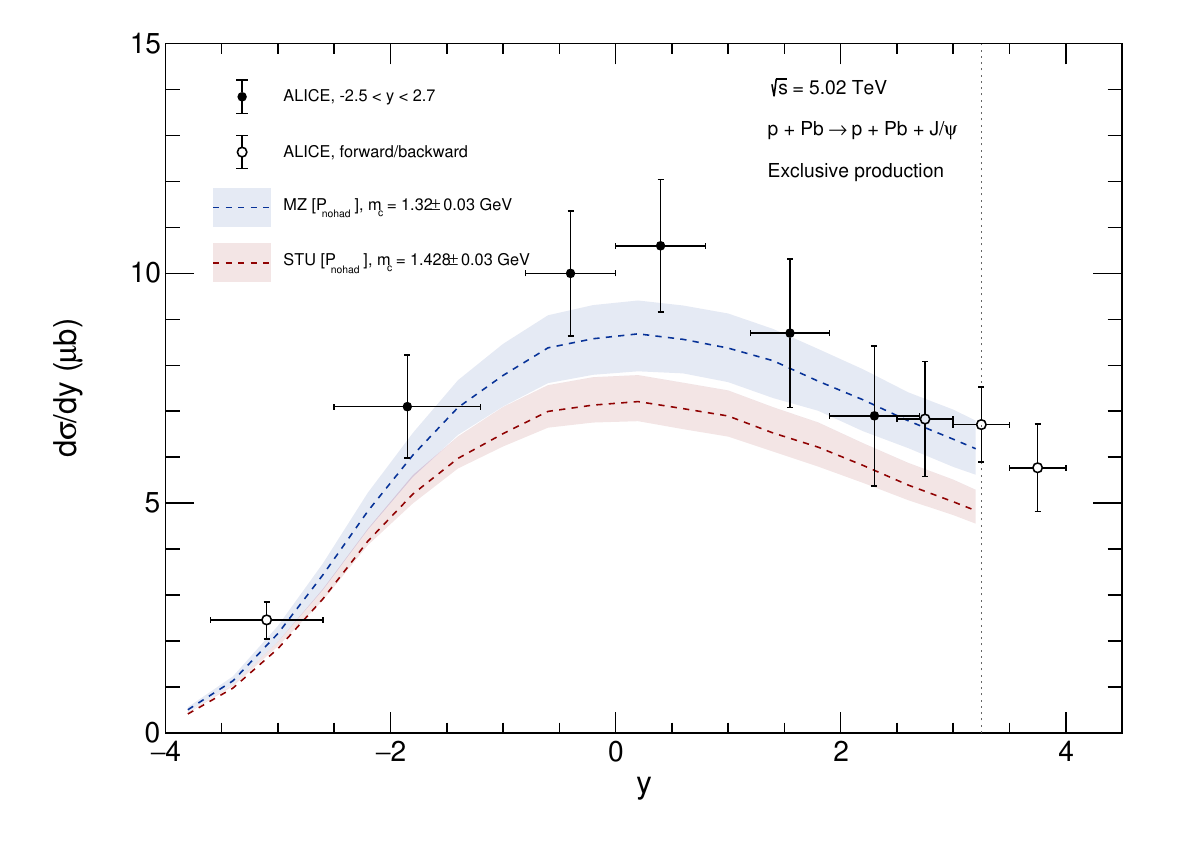}
    \caption{Charm-quark mass ($P_{\mathrm{nohad}}$).}
    \label{fig:dy-pPb-5020-Pnohad-models}
\end{subfigure}

\caption{Rapidity distribution of exclusive $J/\psi$ photoproduction in p+Pb UPCs at 5.02 TeV compared with ALICE~\protect\cite{ALICE:2018oyo,ALICE:2014eof}. The dotted vertical lines mark $\xpom=0.01$ and beyond them the curves are an extrapolation.}
\label{fig:dy-pPb-5020}
\end{figure*}

\begin{figure*}[htbp]
\centering
\begin{subfigure}[b]{0.48\textwidth}
    \centering
    \includegraphics[width=\linewidth]{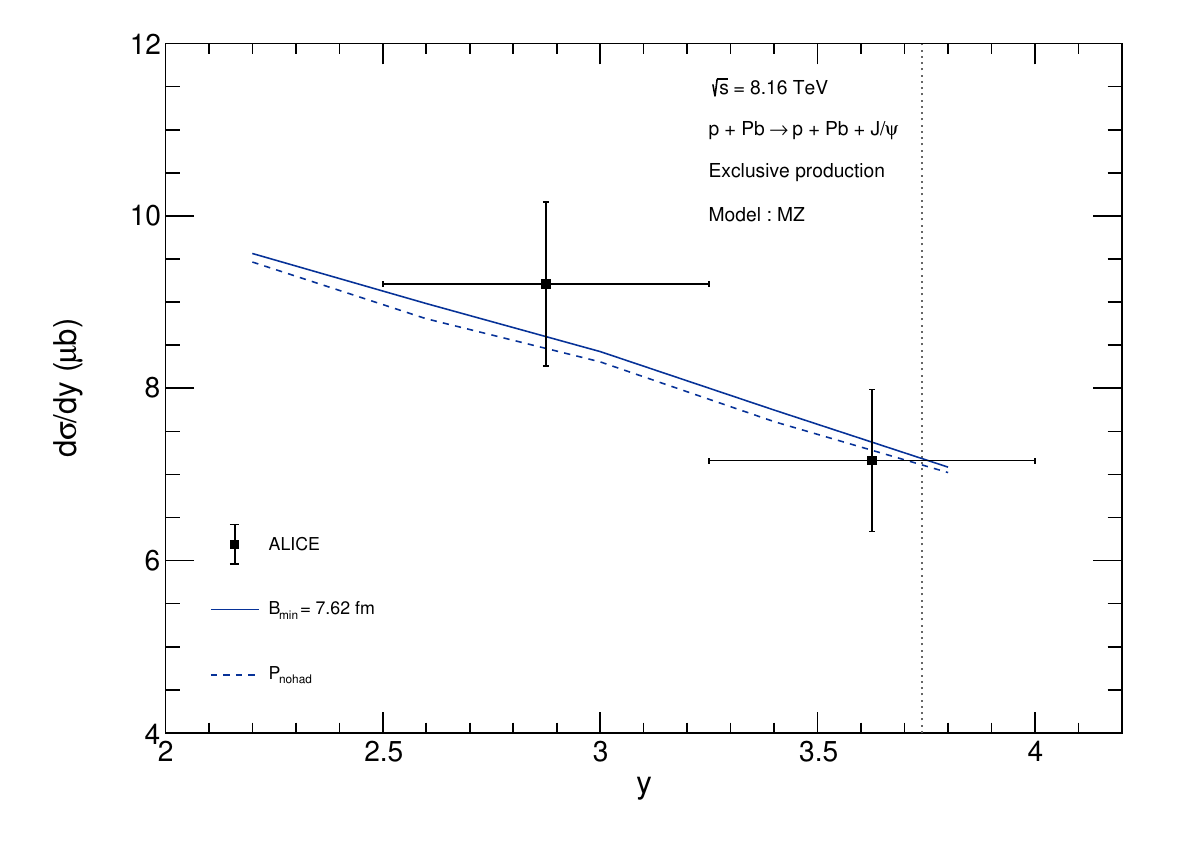}
    \caption{Ultra-peripheral condition (MZ).}
    \label{fig:dy-pPb-8160-MZ}
\end{subfigure}
\hfill
\begin{subfigure}[b]{0.48\textwidth}
    \centering
    \includegraphics[width=\linewidth]{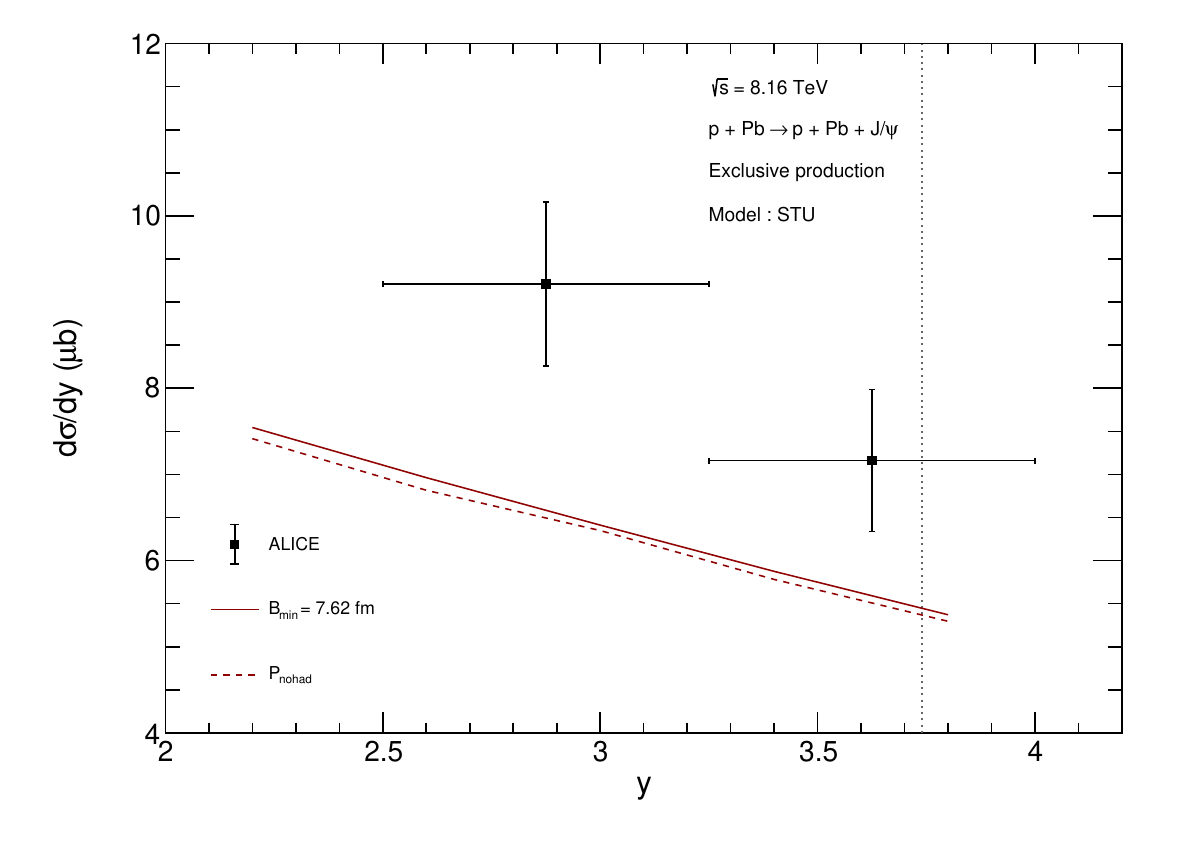}
    \caption{Ultra-peripheral condition (STU).}
    \label{fig:dy-pPb-8160-STU}
\end{subfigure}

\begin{subfigure}[b]{0.48\textwidth}
    \centering
    \includegraphics[width=\linewidth]{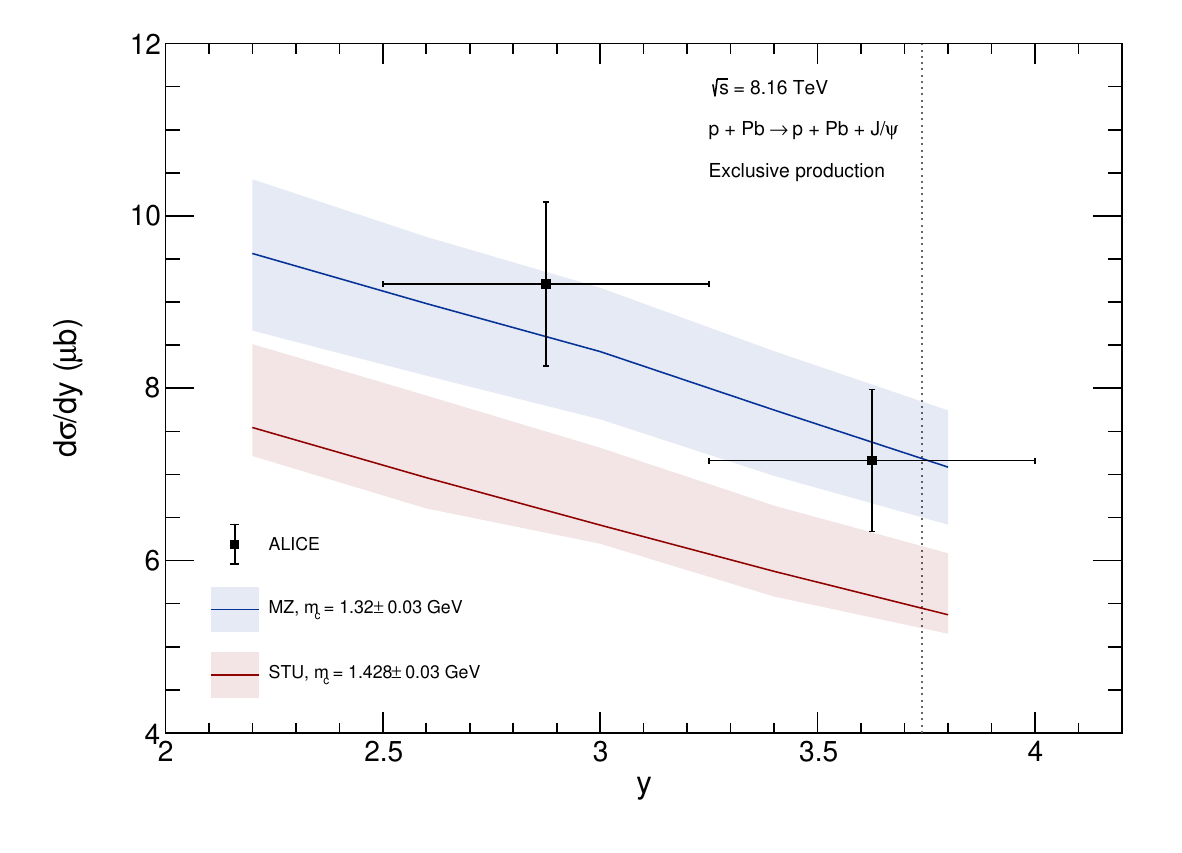}
    \caption{Charm-quark mass ($B$ cut-off).}
    \label{fig:dy-pPb-8160-models}
\end{subfigure}
\hfill
\begin{subfigure}[b]{0.48\textwidth}
    \centering
    \includegraphics[width=\linewidth]{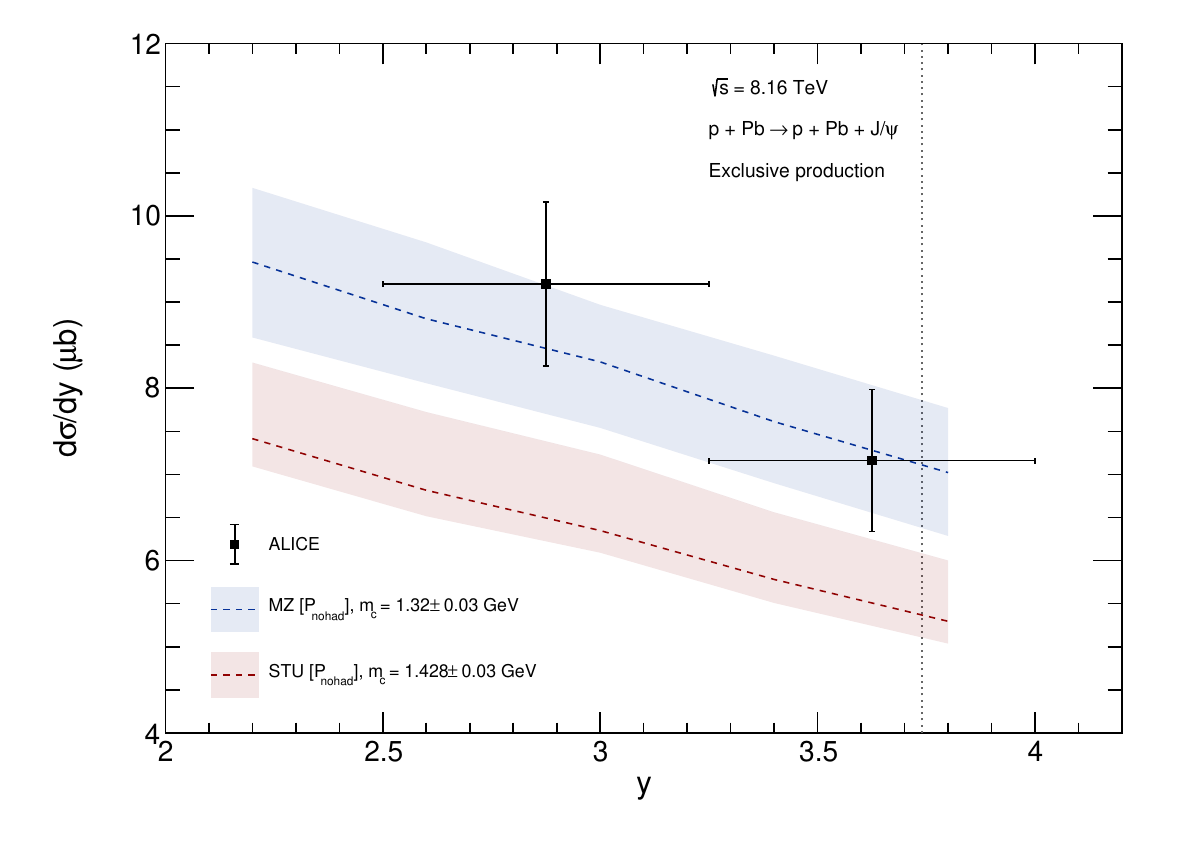}
    \caption{Charm-quark mass ($P_{\mathrm{nohad}}$).}
    \label{fig:dy-pPb-8160-Pnohad-models}
\end{subfigure}

\caption{Rapidity distribution of exclusive $J/\psi$ photoproduction in p+Pb UPCs at 8.16 TeV compared with ALICE~\protect\cite{ALICE:2023mfc}. The dotted vertical lines mark $\xpom=0.01$ and beyond them the curves are an extrapolation.}
\label{fig:dy-pPb-8160}
\end{figure*}

In p+Pb collisions we add the contributions at cross section level as in Eq.~\eqref{eq:incohsum}. These collisions mainly probe the proton, since the cross section is dominated by photons from the lead nucleus scattering off the proton. At $5.02$~TeV (Fig.~\ref{fig:dy-pPb-5020}) the distribution is clearly asymmetric. On the side where the photon from the lead is hard, the flux is small and the cross section falls steeply. On the other side it falls slowly. \sartre describes the data quite well, especially with the MZ parametrisation. Varying $m_{c}$ changes only the normalisation, by a few percent. Similarly at $\sqrt{s_{NN}}=8.16$~TeV in Fig.~\ref{fig:dy-pPb-8160} \sartre agrees with the ALICE measurements reasonably well.

\subsubsection{p+p collisions at \texorpdfstring{$\sqrt{s}=7$}{sqrt(s)=7} and 13~TeV}
\label{sec:res-pp}

\begin{figure*}[htbp]
\centering
\begin{subfigure}[b]{0.48\textwidth}
    \centering
    \includegraphics[width=\linewidth]{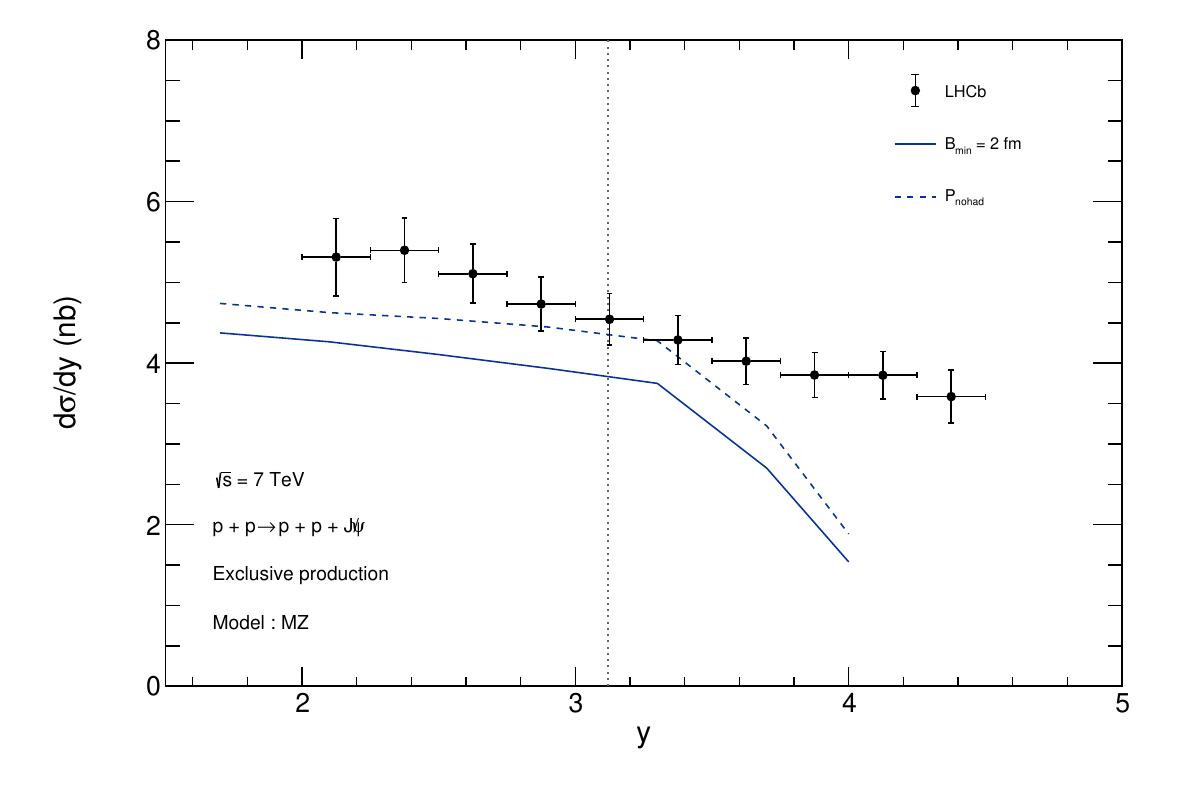}
    \caption{Ultra-peripheral condition (MZ).}
    \label{fig:dy-pp-7000-MZ}
\end{subfigure}
\hfill
\begin{subfigure}[b]{0.48\textwidth}
    \centering
    \includegraphics[width=\linewidth]{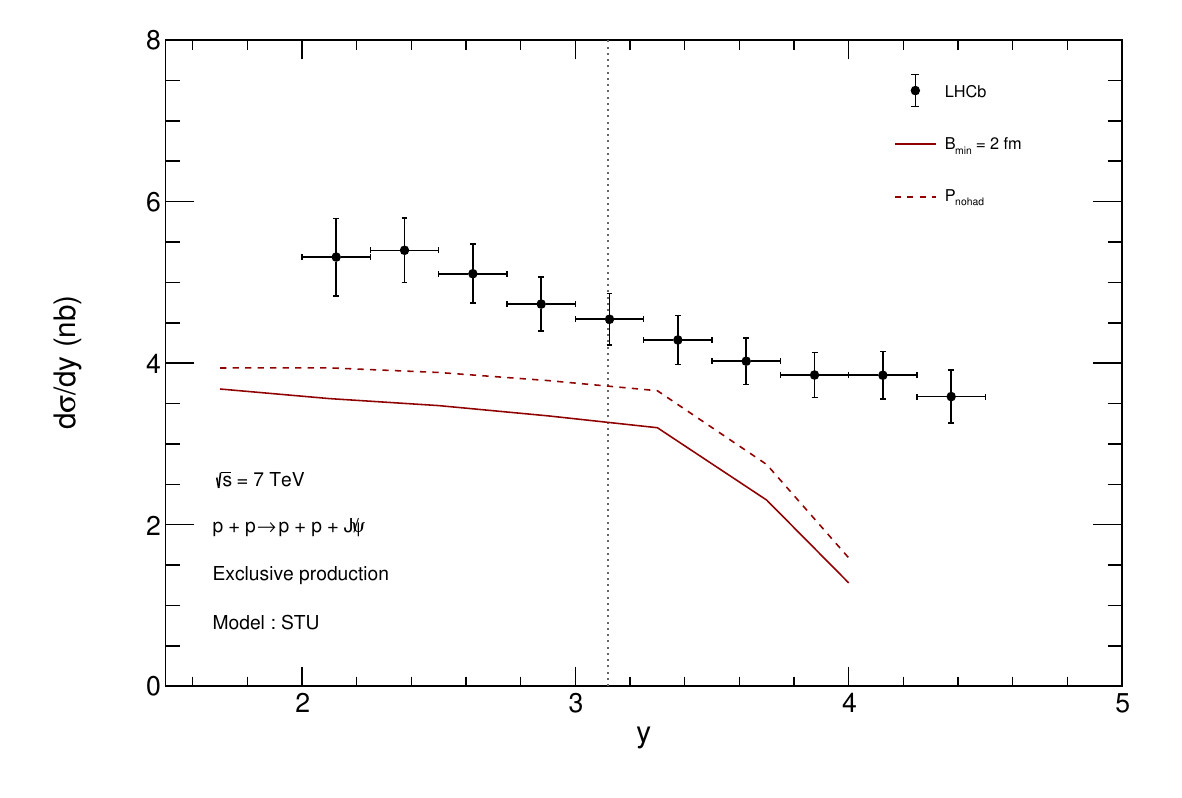}
    \caption{Ultra-peripheral condition (STU).}
    \label{fig:dy-pp-7000-STU}
\end{subfigure}

\begin{subfigure}[b]{0.48\textwidth}
    \centering
    \includegraphics[width=\linewidth]{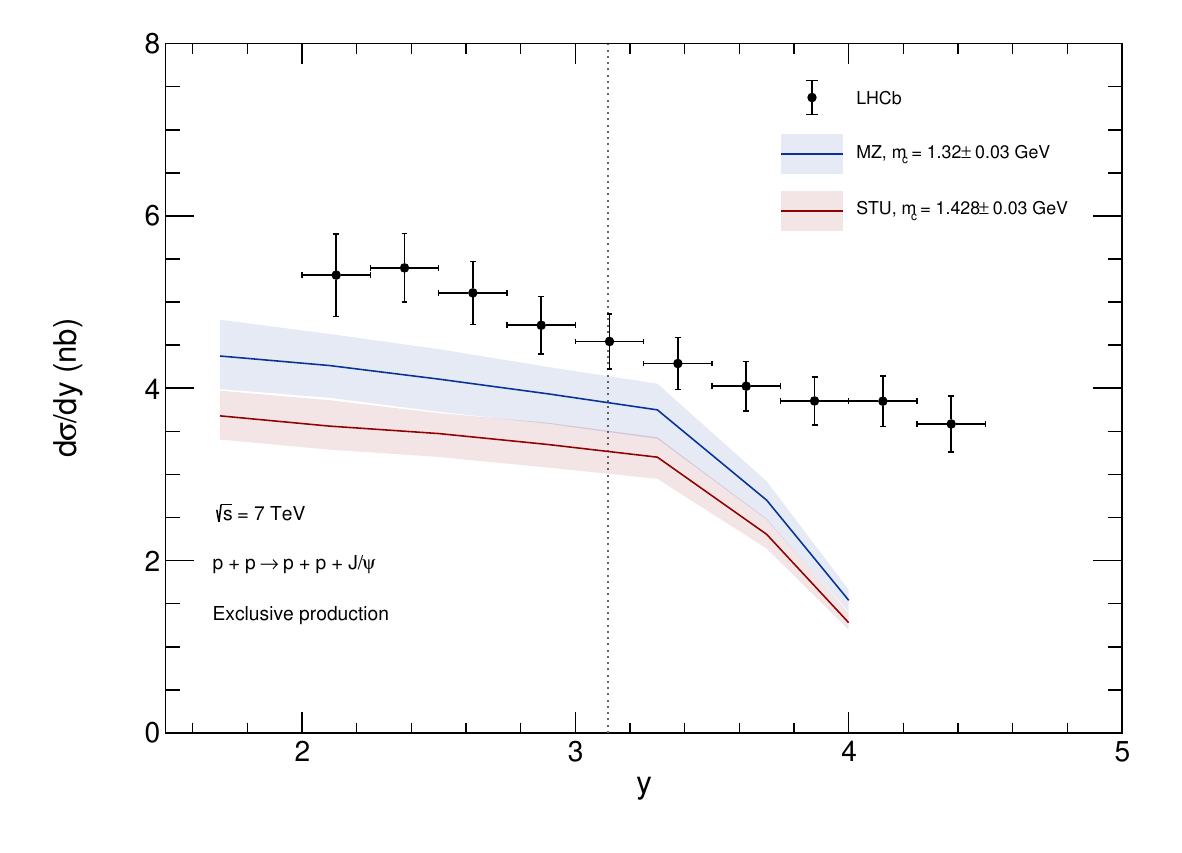}
    \caption{Charm-quark mass ($B$ cut-off).}
    \label{fig:dy-pp-7000-models}
\end{subfigure}
\hfill
\begin{subfigure}[b]{0.48\textwidth}
    \centering
    \includegraphics[width=\linewidth]{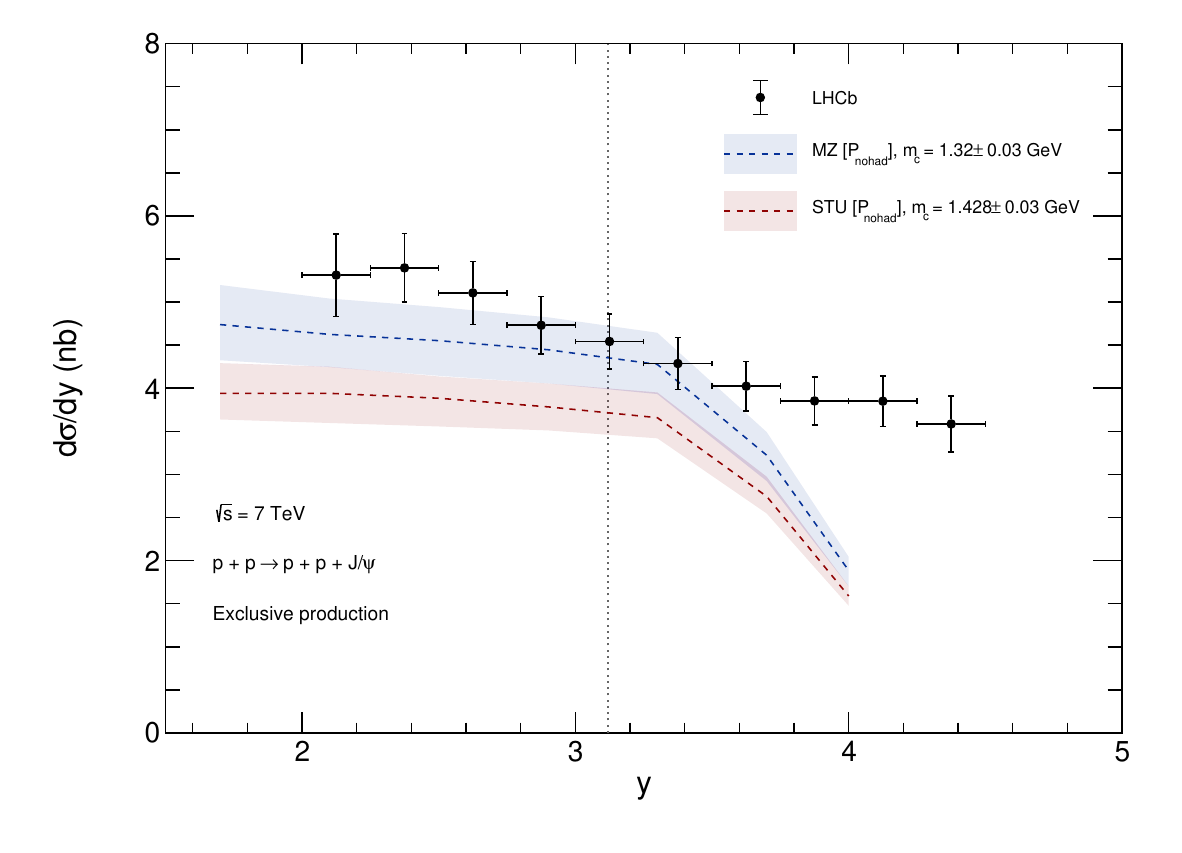}
    \caption{Charm-quark mass ($P_{\mathrm{nohad}}$).}
    \label{fig:dy-pp-7000-Pnohad-models}
\end{subfigure}
\caption{Rapidity distribution of exclusive $J/\psi$ photoproduction in p+p UPCs at 7 TeV compared with LHCb~\protect\cite{LHCb:2014acg}. The dotted vertical lines mark $\xpom=0.01$ and beyond them the curves are an extrapolation.}
\label{fig:dy-pp-7000}
\end{figure*}

\begin{figure*}[htbp]
\centering
\begin{subfigure}[b]{0.48\textwidth}
    \centering
    \includegraphics[width=\linewidth]{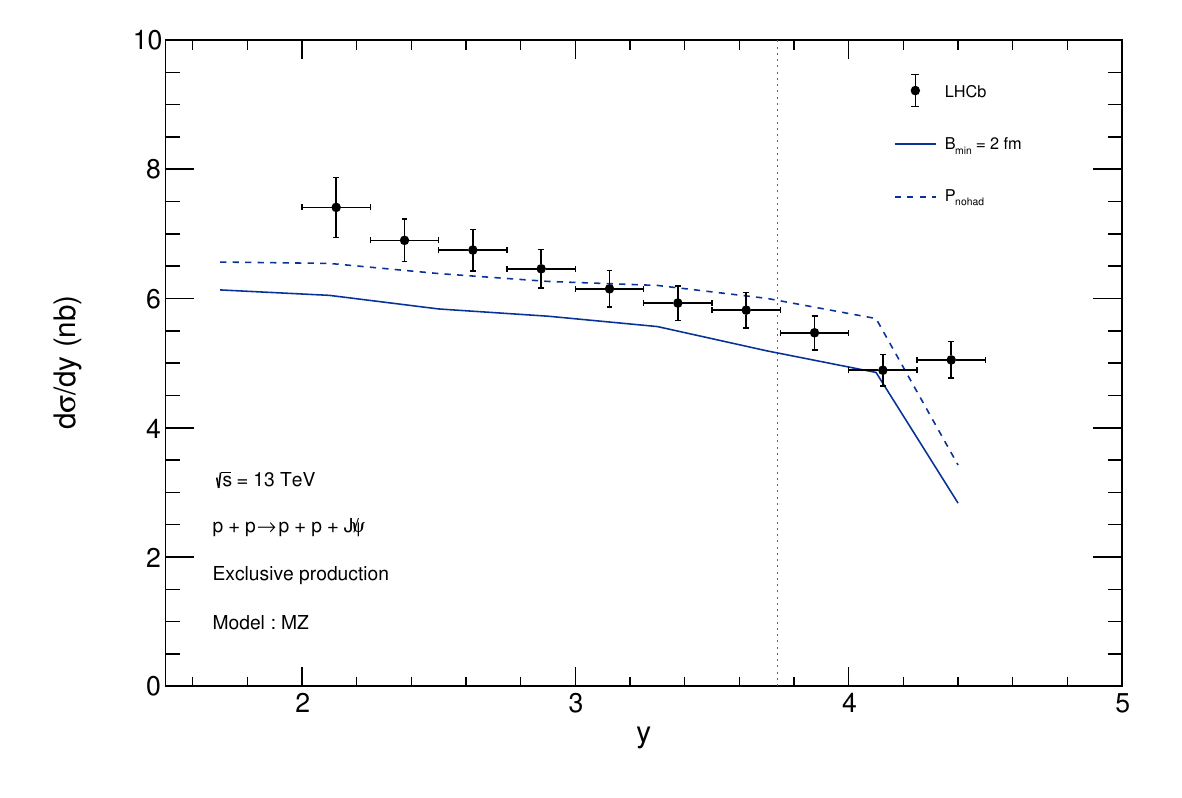}
    \caption{Ultra-peripheral condition (MZ).}
    \label{fig:dy-pp-13000-MZ}
\end{subfigure}
\hfill
\begin{subfigure}[b]{0.48\textwidth}
    \centering
    \includegraphics[width=\linewidth]{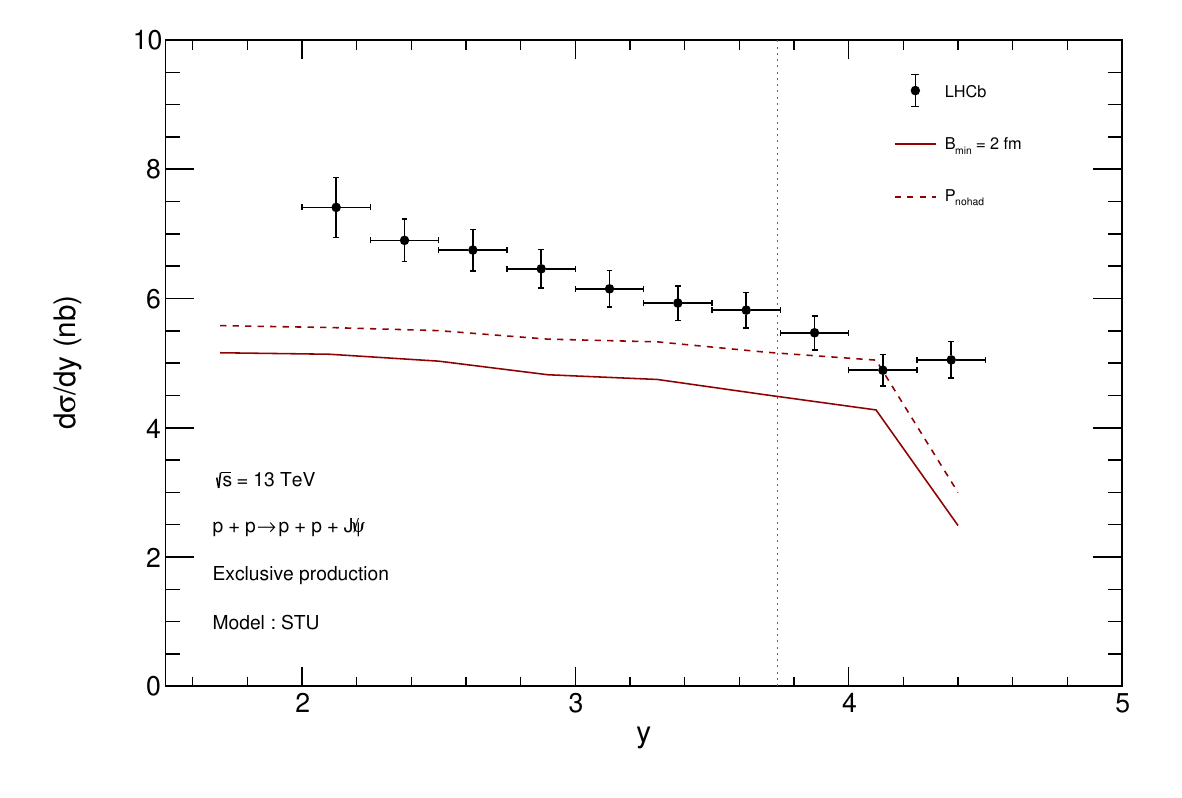}
    \caption{Ultra-peripheral condition (STU).}
    \label{fig:dy-pp-13000-STU}
\end{subfigure}

\begin{subfigure}[b]{0.48\textwidth}
    \centering
    \includegraphics[width=\linewidth]{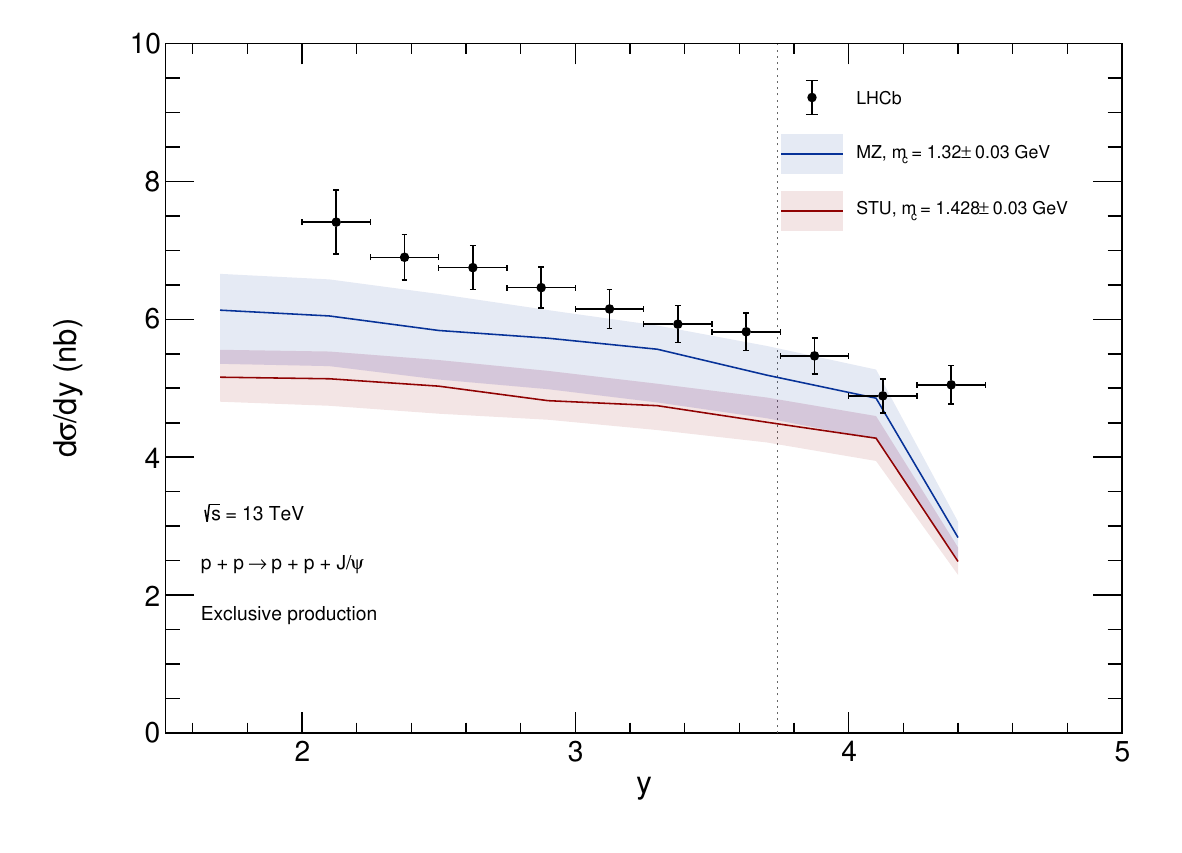}
    \caption{Charm-quark mass ($B$ cut-off).}
    \label{fig:dy-pp-13000-models}
\end{subfigure}
\hfill
\begin{subfigure}[b]{0.48\textwidth}
    \centering
    \includegraphics[width=\linewidth]{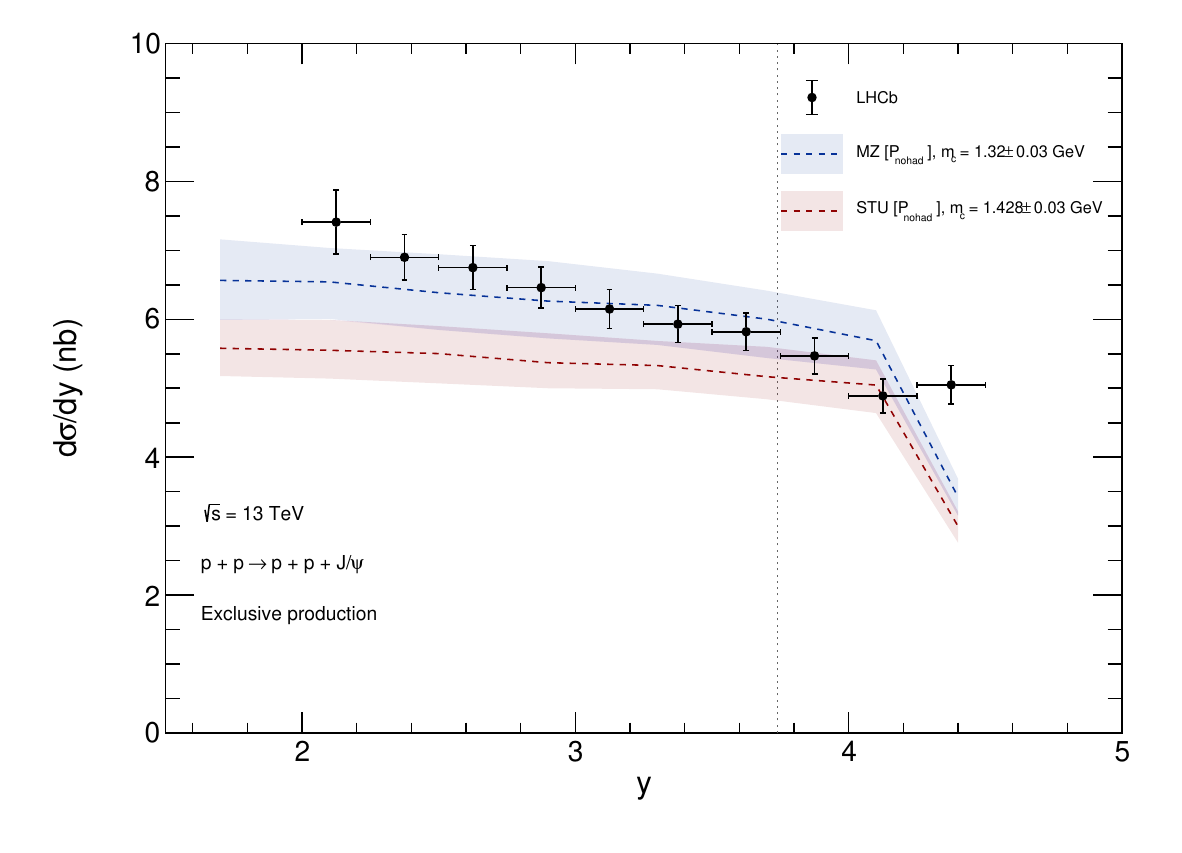}
    \caption{Charm-quark mass ($P_{\mathrm{nohad}}$).}
    \label{fig:dy-pp-13000-Pnohad-models}
\end{subfigure}

\caption{Rapidity distribution of exclusive $J/\psi$ photoproduction in
p+p UPCs at 13 TeV compared with LHCb~\protect\cite{LHCb:2024pcz}. The dotted vertical lines mark $\xpom=0.01$ and beyond them the curves are an extrapolation.}
\label{fig:dy-pp-13000}
\end{figure*}

In Figs.~\ref{fig:dy-pp-7000} and~\ref{fig:dy-pp-13000} we compare with p+p measurements, using the proton survival factor of Eq.~\eqref{eq:pnohad}. The model limit is $|y|<3.1$ at $7$~TeV and $|y|<3.7$ at $13$~TeV. With the MZ parameters and the Glauber $P_{\rm nohad}$, the calculation stays within about 10\% of the data, while STU comes out 15--25\% lower because of its larger charm mass. The sharp drop at $y\gtrsim3.3$ (7~TeV) and $y\gtrsim4.1$ (13~TeV) is where the dominant contribution exceeds the table range.

\subsubsection{Au+Au collisions at \texorpdfstring{$\sqrt{s_{NN}}=200$}{sqrt(sNN)=200}~GeV}
\label{sec:res-auau}

\begin{figure*}[htbp]
\centering
\begin{subfigure}[b]{0.48\textwidth}
    \centering
    \includegraphics[width=\linewidth]{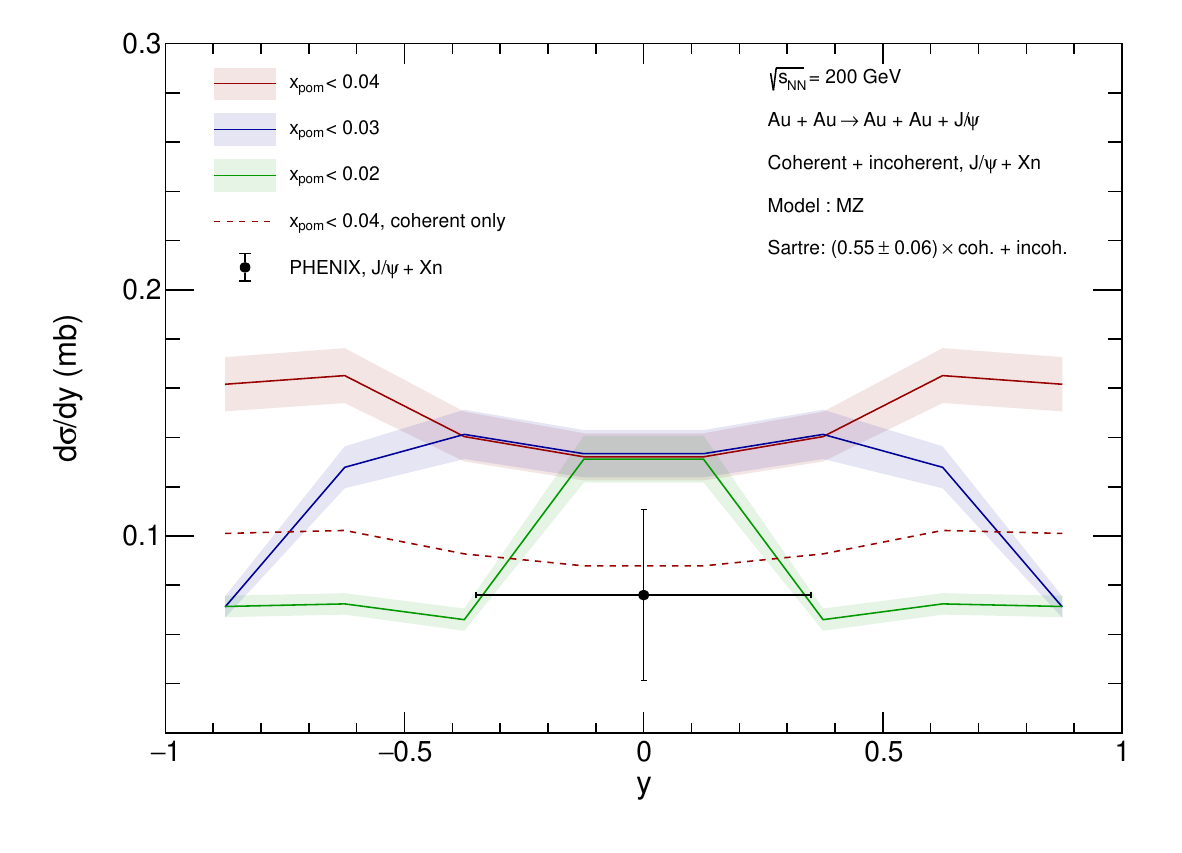}
    \caption{MZ.}
    \label{fig:au-dy-MZ}
\end{subfigure}
\hfill
\begin{subfigure}[b]{0.48\textwidth}
    \centering
    \includegraphics[width=\linewidth]{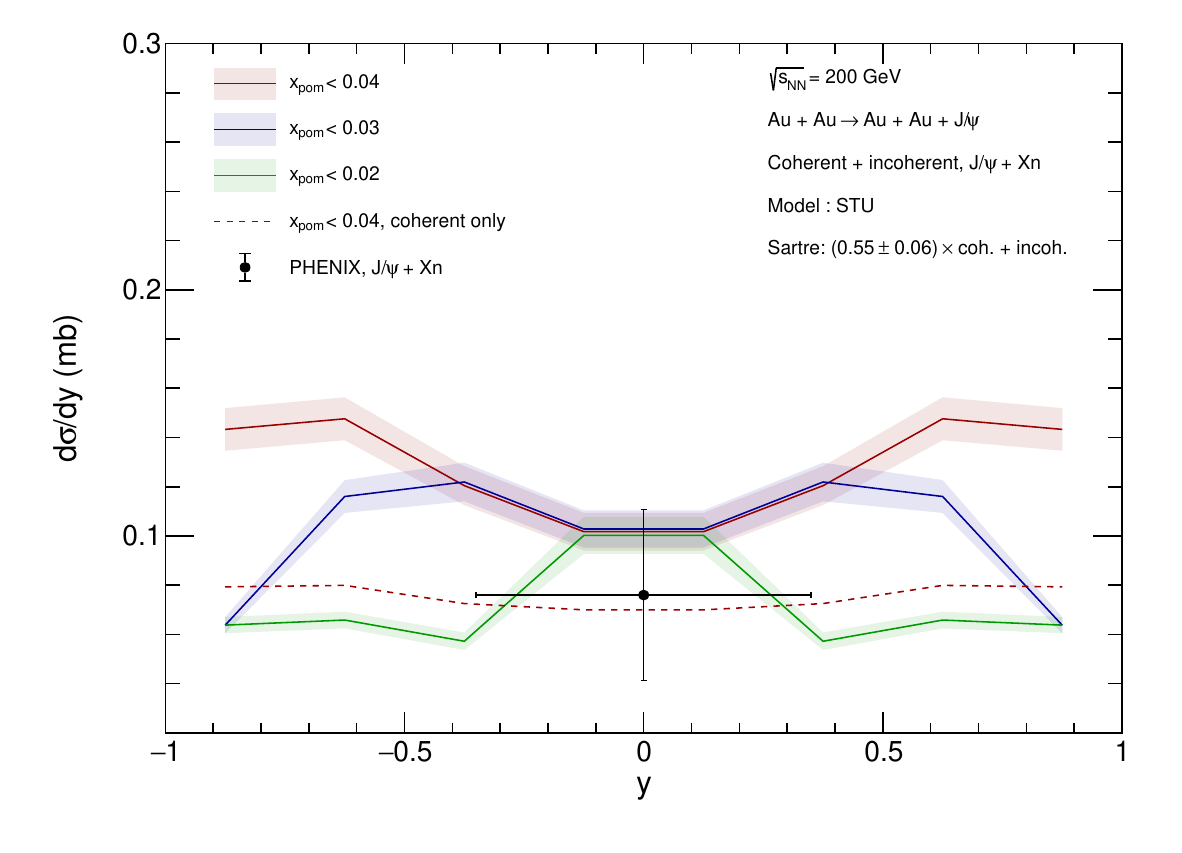}
    \caption{STU.}
    \label{fig:au-dy-STU}
\end{subfigure}
\caption{Rapidity distribution of $J/\psi$ photoproduction with at least one forward neutron in Au+Au UPCs at $\sqrt{s_{NN}}=200$~GeV, for the MZ~(\subref{fig:au-dy-MZ}) and STU~(\subref{fig:au-dy-STU}) parameter sets with the sharp cut-off $B_{\min}=2R_A=12.74$~fm, compared with PHENIX~\protect\cite{PHENIX:2009xtn}. The solid curves show $0.55\times$coherent $+$ incoherent production, since $55\pm6\%$ of the coherent events and nearly all incoherent events are accompanied by a forward neutron. The bands show the $\pm0.06$ uncertainty on the coherent fraction. The dashed curve shows the coherent contribution ($0.55\times$coherent) alone for $\xpom<0.04$. The dipole-amplitude tables are extrapolated up to $\xpom=0.02$, $0.03$ and $0.04$, which cover $|y|<0.26$, $0.66$ and $0.95$. The incoherent contribution uses the Glauber $P_{\mathrm{nohad}}$.}
\label{fig:au-dy}
\end{figure*}

\begin{figure*}[tbp]
\centering
\begin{subfigure}[b]{0.45\textwidth}
    \centering
    \includegraphics[width=\linewidth]{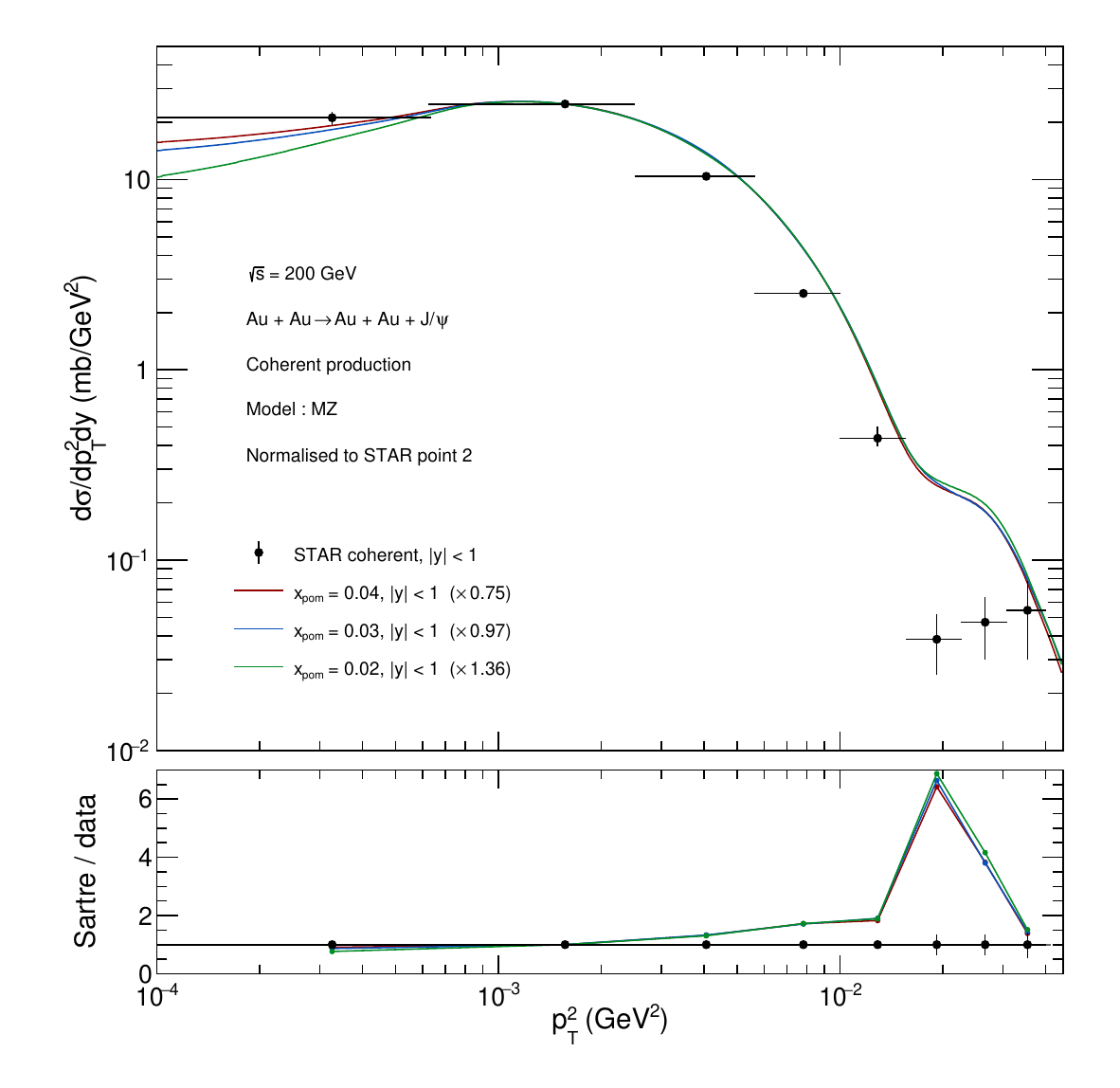}
    \caption{Coherent, $B$ cut-off.}
    \label{fig:au-coh-MZ}
\end{subfigure}
\hfill
\begin{subfigure}[b]{0.45\textwidth}
    \centering
    \includegraphics[width=\linewidth]{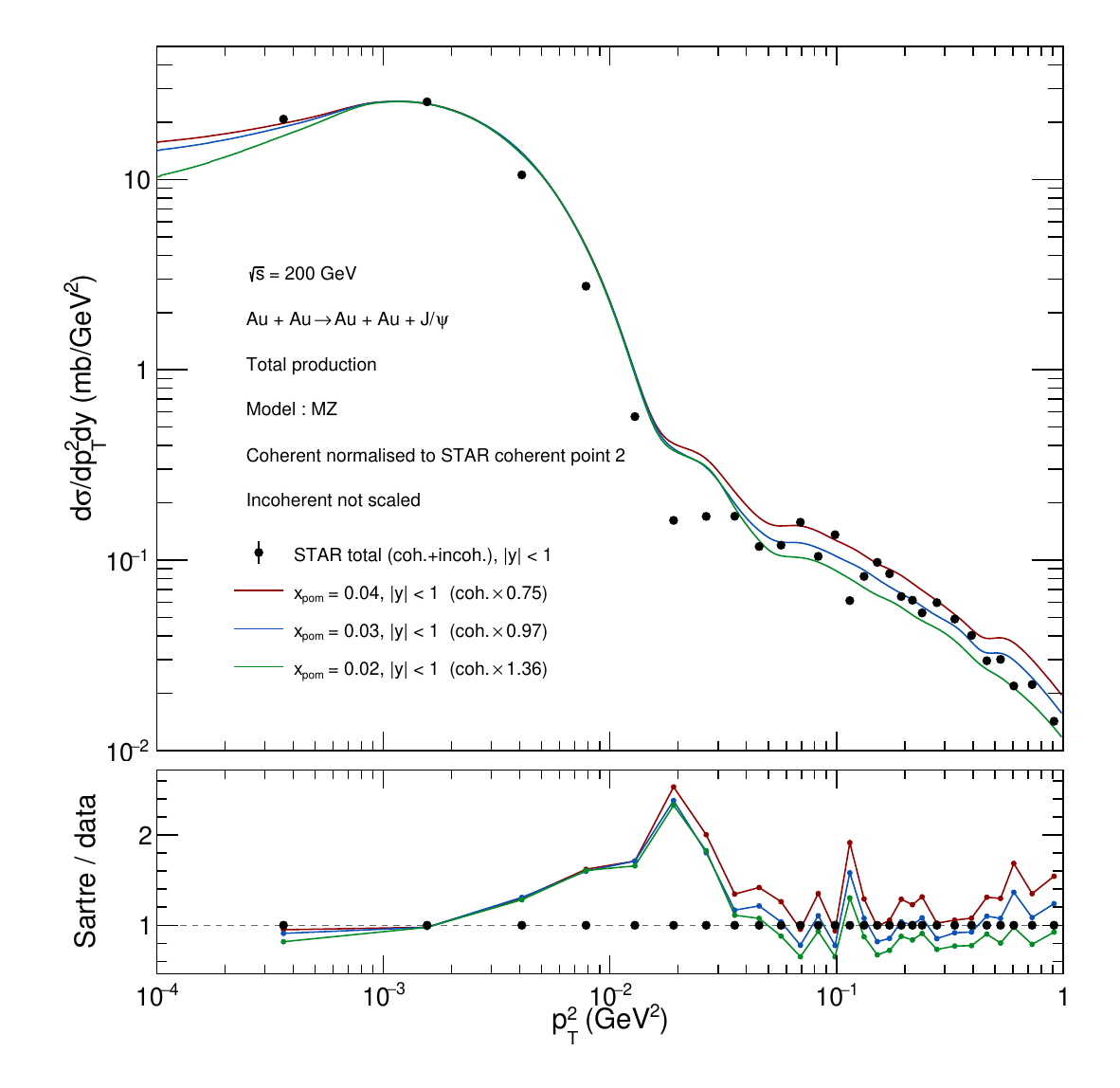}
    \caption{Coherent + incoherent, $B$ cut-off.}
    \label{fig:au-tot-MZ}
\end{subfigure}
\medskip
\begin{subfigure}[b]{0.45\textwidth}
    \centering
    \includegraphics[width=\linewidth]{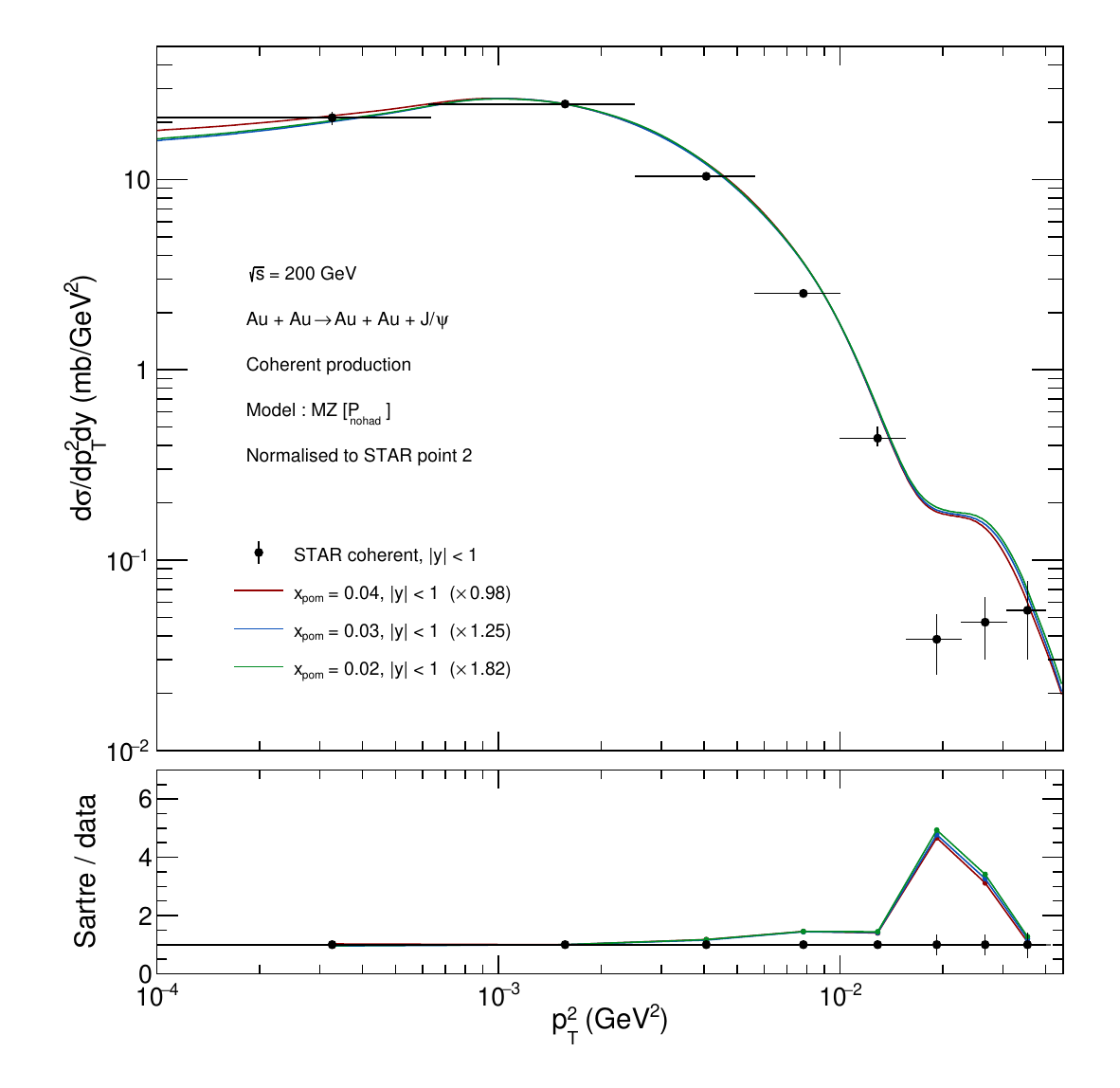}
    \caption{Coherent, $P_{\mathrm{nohad}}$.}
    \label{fig:au-coh-Pnohad-MZ}
\end{subfigure}
\hfill
\begin{subfigure}[b]{0.45\textwidth}
    \centering
    \includegraphics[width=\linewidth]{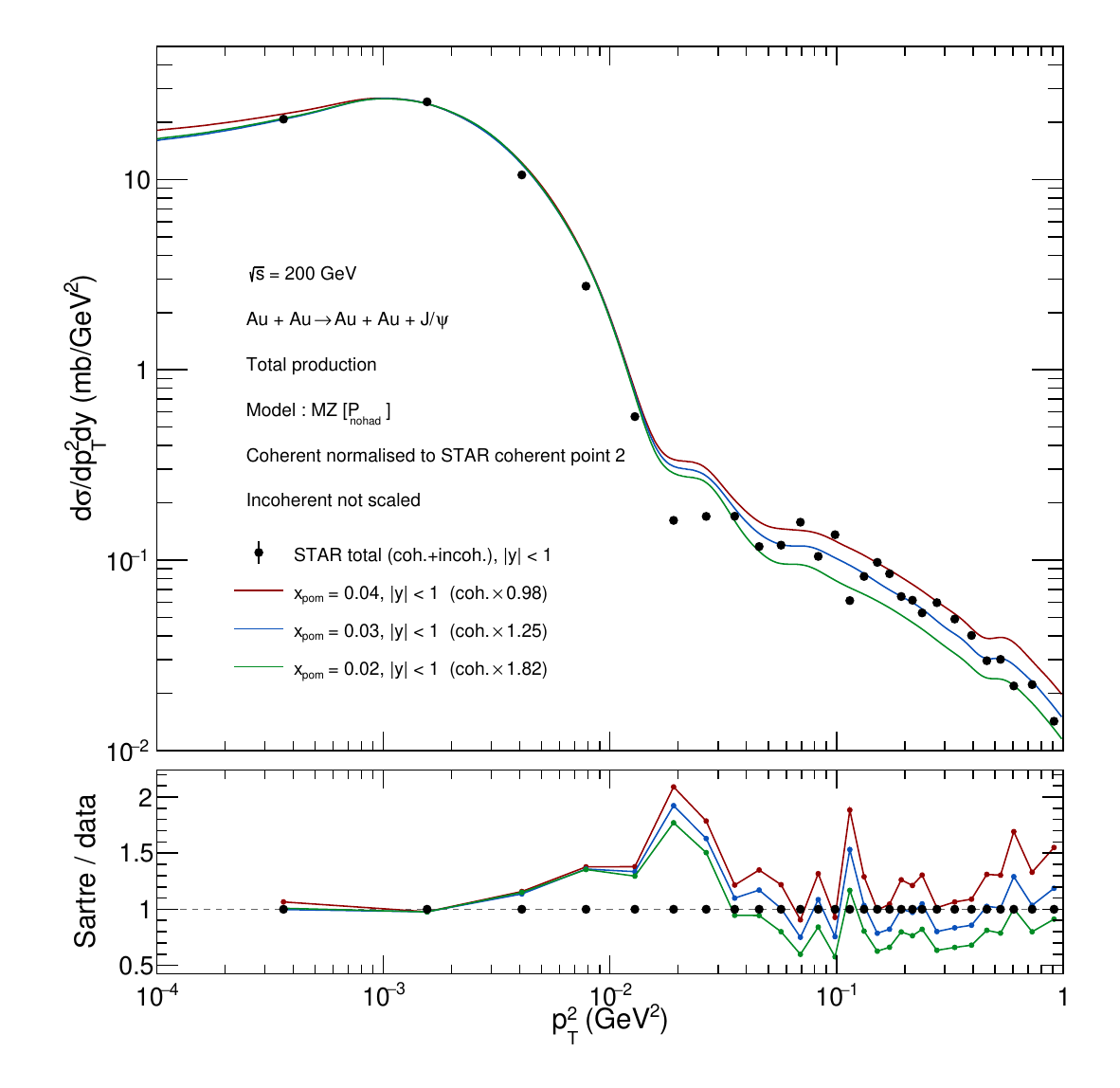}
    \caption{Coherent + incoherent, $P_{\mathrm{nohad}}$.}
    \label{fig:au-tot-Pnohad-MZ}
\end{subfigure}
\caption{Transverse momentum spectra of $J/\psi$ photoproduction in Au+Au UPCs at $\sqrt{s_{NN}}=200$~GeV for $|y|<1$ with the MZ parameter set, with tables extrapolated up to $\xpom=0.02$, $0.03$ and $0.04$. (\subref{fig:au-coh-MZ}),(\subref{fig:au-coh-Pnohad-MZ})~Coherent production compared with preliminary STAR data~\protect\cite{Schmidke:2021upc}. (\subref{fig:au-tot-MZ}),(\subref{fig:au-tot-Pnohad-MZ})~Coherent +
incoherent production compared with STAR data~\protect\cite{STAR:2023vvb}. Top: sharp $B_{\min}$ cut. Bottom: Glauber $P_{\mathrm{nohad}}$. The coherent \sartre contributions are normalised to the second bin of the STAR coherent $p_T^2$-spectrum, with the factors given in the legends. The incoherent contribution in (b) and (d) is not rescaled, and in all panels it uses the Glauber $P_{\mathrm{nohad}}$.}
\label{fig:au-pt-MZ}
\end{figure*}

\begin{figure*}[tbp]
\centering
\begin{subfigure}[b]{0.45\textwidth}
    \centering
    \includegraphics[width=\linewidth]{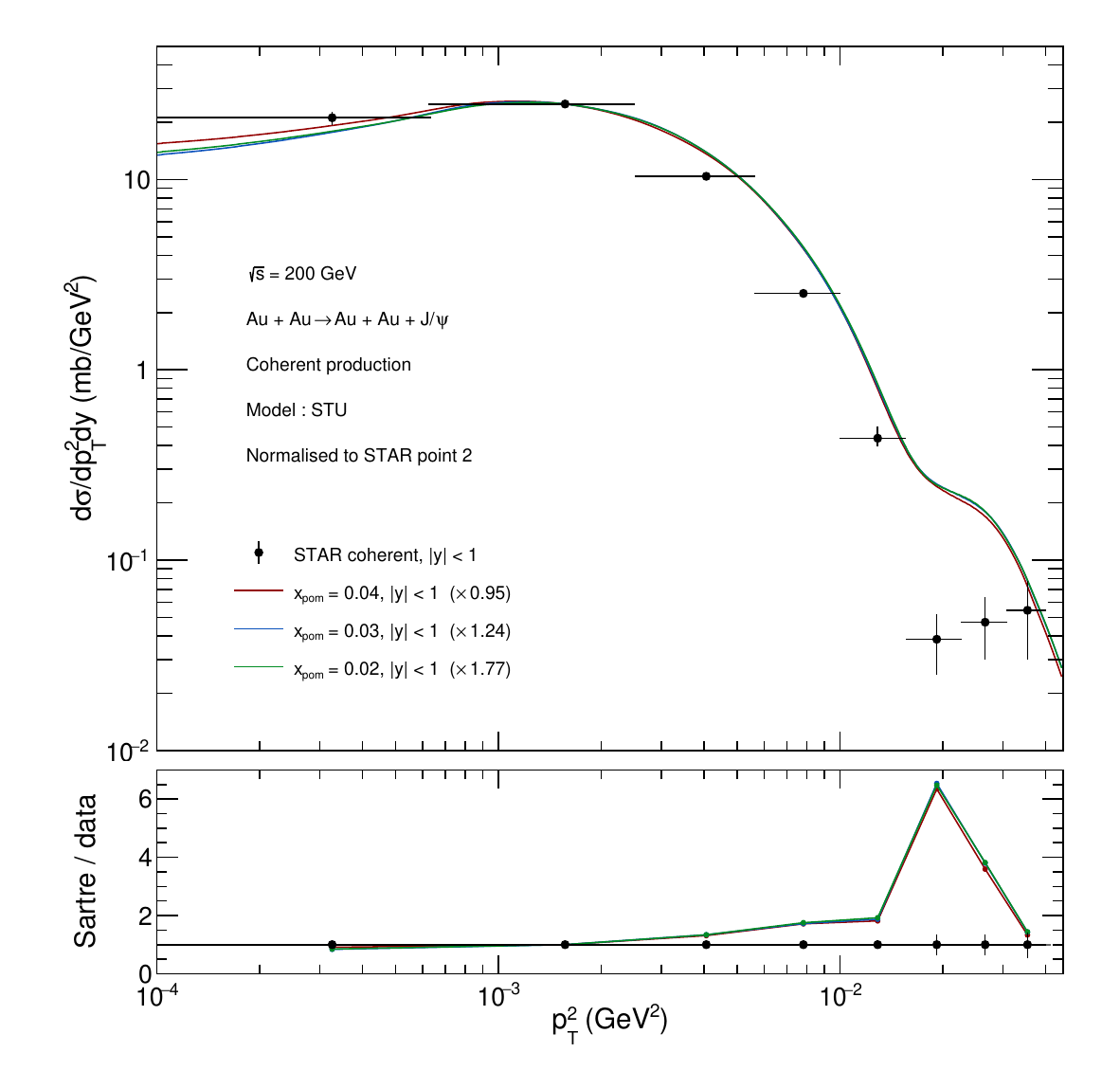}
    \caption{Coherent, $B$ cut-off.}
    \label{fig:au-coh-STU}
\end{subfigure}
\hfill
\begin{subfigure}[b]{0.45\textwidth}
    \centering
    \includegraphics[width=\linewidth]{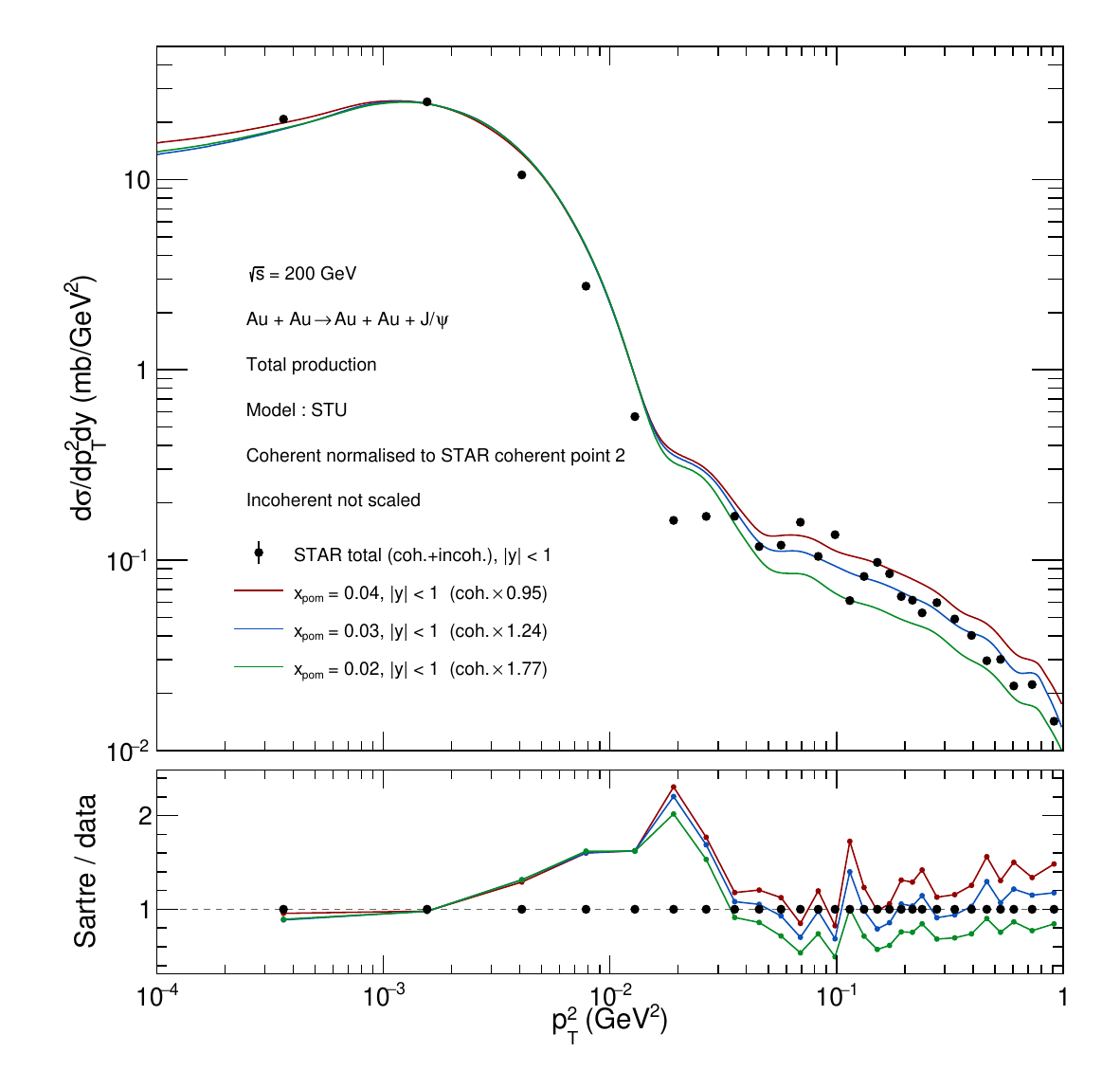}
    \caption{Coherent + incoherent, $B$ cut-off.}
    \label{fig:au-tot-STU}
\end{subfigure}
\medskip
\begin{subfigure}[b]{0.45\textwidth}
    \centering
    \includegraphics[width=\linewidth]{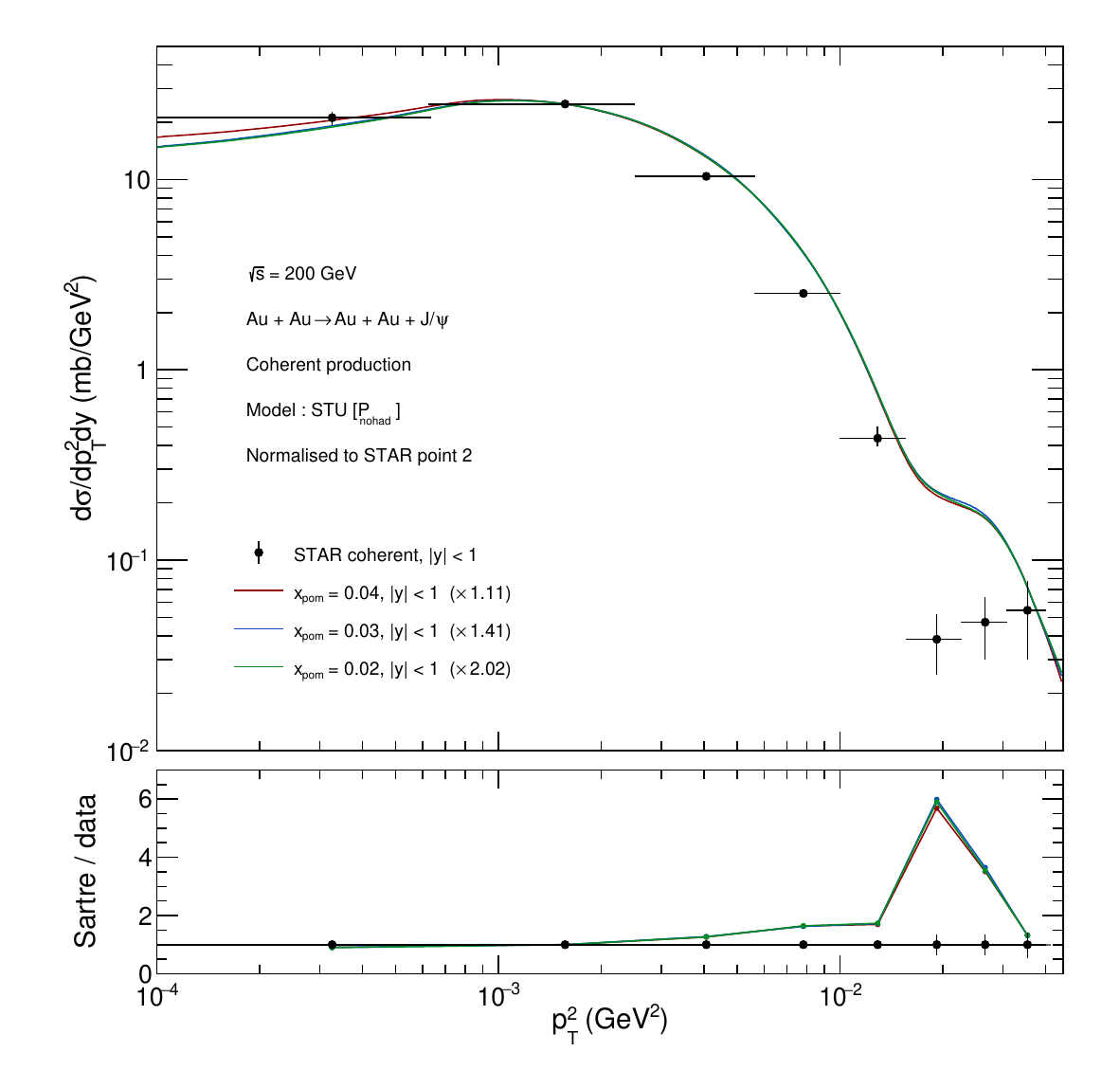}
    \caption{Coherent, $P_{\mathrm{nohad}}$.}
    \label{fig:au-coh-Pnohad-STU}
\end{subfigure}
\hfill
\begin{subfigure}[b]{0.45\textwidth}
    \centering
    \includegraphics[width=\linewidth]{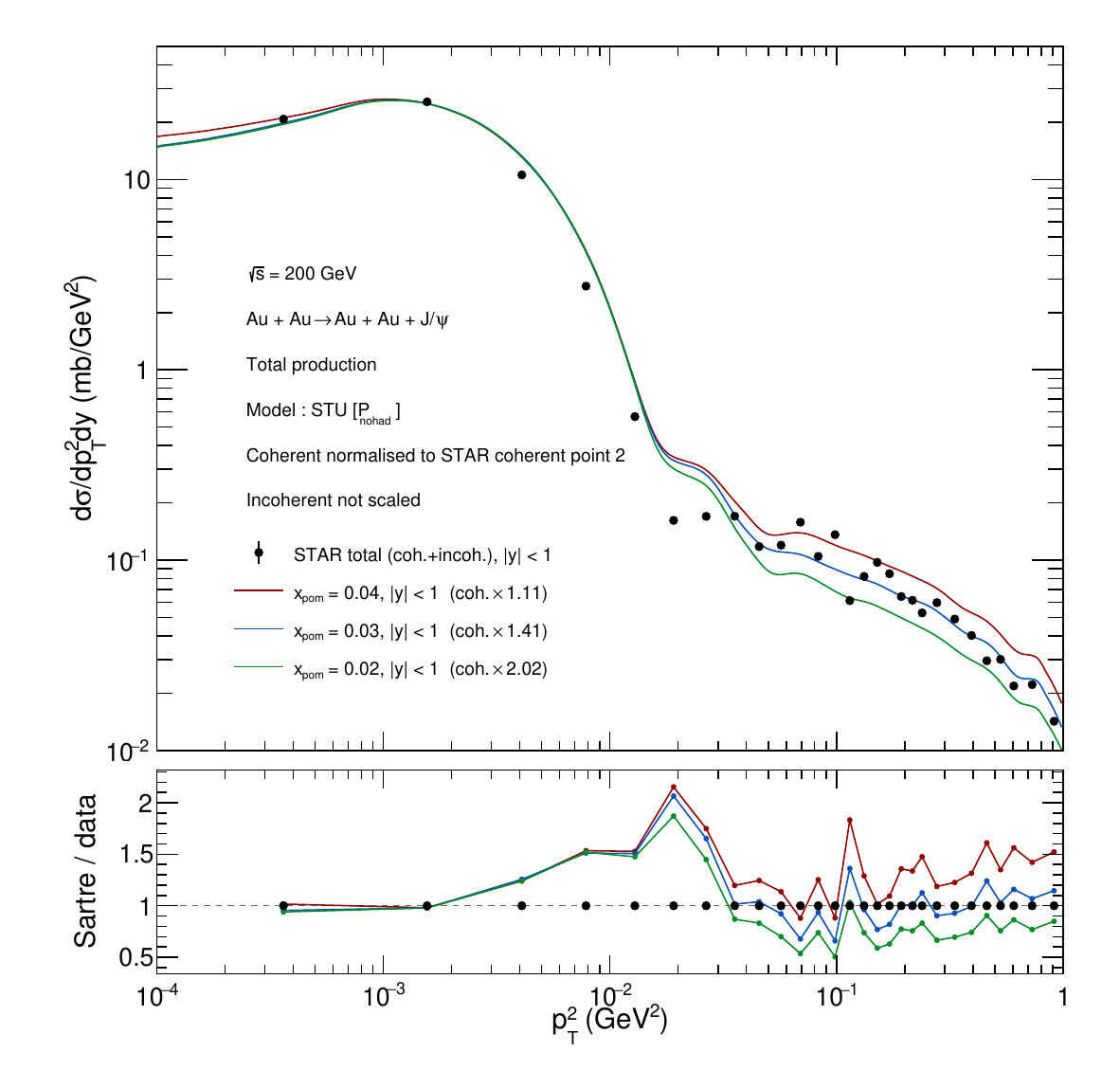}
    \caption{Coherent + incoherent, $P_{\mathrm{nohad}}$.}
    \label{fig:au-tot-Pnohad-STU}
\end{subfigure}
\caption{As Fig.~\ref{fig:au-pt-MZ}, but for the STU parameter set.}
\label{fig:au-pt-STU}
\end{figure*}

At RHIC energies $J/\psi$ production probes the gold nucleus at
$\xpom\simeq0.015$ already at $y=0$, outside the region where the dipole model is constrained. In order to make comparisons we therefore extend the $\xpom$ region up to $\xpom=0.02$,
$0.03$ and $0.04$ (see Eq.~\eqref{eq:xvar}).
At these values the length $1/(2m_p\xpom)$ of Eq.~\eqref{eq:xvar} is smaller than the diameter of the gold nucleus, already at midrapidity where $\xpom\simeq0.015$, and the frozen-dipole approximation becomes unreliable. These results are therefore an extrapolation, both in the gluon density and in this approximation. The $p_T^2$ spectra measured at the STAR experiment are reported in the interval $|y|<1$. In Fig.~\ref{fig:au-dy}, we plot the rapidity distribution for different $\xpom$ cuts at $\sqrt{s_{NN}}=200$ GeV and compare with the PHENIX measurement.

Even at $\xpom<0.04$ the calculation covers only $|y|<0.95$. The PHENIX measurement~\cite{PHENIX:2009xtn} requires at least one forward neutron and does not separate coherent from incoherent production. Only $55\pm6\%$ of coherent $J/\psi$ events are accompanied by such neutrons, whereas incoherent events break up the target and are almost always accompanied by them. We therefore compare PHENIX with $0.55\times$coherent $+$ incoherent production in Fig.~\ref{fig:au-dy}. At $y=0$ the incoherent cross section is about one fourth of the full coherent one, or half of the coherent part with a forward neutron. Including it raises the prediction by almost 50\%. We obtain $0.13$~mb with MZ and $0.10$~mb with STU, compared with the measured $0.076\pm0.035$~mb, i.e.\ about $1.5\sigma$ and $0.7\sigma$ above the data. The coherent contributions ($0.55\times$coherent), $0.087$ and $0.068$~mb, agree with PHENIX, and the excess comes mainly from incoherent production. Away from midrapidity the incoherent contribution grows, as one of the two photon directions probes the nucleus at $\xpom$ well beyond $0.01$. Both the dipole amplitude and the hotspot parameters of the incoherent calculation are outside the range constrained by HERA.

The STAR data in Figs.~\ref{fig:au-pt-MZ} and~\ref{fig:au-pt-STU} are for $|y|<1$, per unit rapidity. As STAR has not published a separate coherent $p_T^2$ spectrum, we use the preliminary STAR data~\cite{Schmidke:2021upc} for the coherent comparison. At $p_T^2\lesssim0.01$~GeV$^2$, where incoherent production is negligible, they agree with the published total spectrum~\cite{STAR:2023vvb} to within a few percent, including the bin to which we normalise. No neutron correction is needed, as these spectra include all forward-neutron classes. As the upper limit on $\xpom$ is raised, the calculation covers more of this rapidity range. To compare the shapes, we therefore normalise the coherent contribution of each curve separately to the second $p_T^2$ bin of the STAR coherent spectrum. For $\xpom<0.04$, $0.03$ and $0.02$ this requires factors of 0.75, 0.97 and 1.36 for MZ and 0.95, 1.24 and 1.77 for STU with the sharp cut-off. The Glauber $P_{\rm nohad}$ raises them to 0.98, 1.25 and 1.82 for MZ and 1.11, 1.41 and 2.02 for STU. The factors grow as the limit is lowered, because the rapidity coverage shrinks. With the sharp cut-off, MZ is about 30\% too high, while STU agrees to within 5\%. With the Glauber $P_{\mathrm{nohad}}$, MZ agrees to within 5\%, and STU is about 10\% too low. In the total spectra, panels (b) and (d), the coherent contribution is multiplied by the same factors, while the incoherent contribution is shown without any normalisation factor. It can be seen that the incoherent cross section matches the data well.

\subsection{Exclusive \texorpdfstring{$\phi$}{phi} meson production at the LHC} \label{sec:phi}
As discussed in section \ref{sec:waveoverlap}, for light vector mesons there is no hard scale in the framework. However, the relatively large mass of the $\phi$ meson of $m_\phi\simeq 1$ GeV should be possible to simulate, but the meson mass does not appear in the wave overlap. Instead, a sufficiently large strange quark mass can keep the dipole small. The dipole models used in this paper \cite{Mantysaari:2018nng,Sambasivam:2019gdd} are fitted to inclusive electroproduction DIS, and the resulting light quark masses, including the strange quark, become very small in the fit (0.03 and 0.004 GeV, respectively), which makes the calculation soft. In \cite{Kowalski:2006hc}, all light quarks are given an effective mass of 0.14 GeV, similar to the pion mass, both in the fit to the inclusive data and in the vector-meson calculations, which keeps the dipoles small. The authors argue that at small $Q^2$, the light quark should be related to the confinement scale. In \cite{Dosch:1997nw} the authors suggest a different form for the effective mass of the strange quark by giving it a $Q^2$ dependence $m_{s, {\rm eff.}}(Q^2)=0.15+0.16(1-\min(Q^2/Q_0^2, 1))~{\rm GeV}$, with $Q_0^2=1.6~{\rm GeV}^2$, such that $m_s=0.31~{\rm GeV}$ in photoproduction.

In order to be able to describe $\phi$ meson production at the LHC, we therefore adopt a similar approach, where we use a different strange quark mass in photoproduction than in electroproduction. We keep all the dipole parameters fixed, and refit only the strange quark mass to exclusive $\phi$ production at HERA in photoproduction \cite{ZEUS:1996esk,ZEUS:1999ptu}. The result is $m_s^{\rm MZ, STU}=0.365$ GeV, coincidentally the same for both the STU and MZ parametrisations, while for the KMW parametrisation \cite{Kowalski:2006hc} it becomes $m_s^{\rm KMW}=0.314~{\rm GeV}$.

To fix $m_s$ we use the ZEUS ${\rm d}\sigma/{\rm d}t$ data at $W=70$~GeV for $0.14<|t|<0.44$~GeV$^2$~\cite{ZEUS:1996esk} and at $W=94$~GeV for $0.46<|t|<1.22$~GeV$^2$~\cite{ZEUS:1999ptu}, eight points in total. The normalisation of each data set is allowed to vary within its quoted uncertainty ($\pm25\%$ and $\pm15\%$), and the real-part and skewedness corrections of Sec.~\ref{sec:corrections} are included. Each time $m_s$ changes, we re-solve the $\phi$ wave function from Eq.~(\ref{eq:wfnorm}) with $\Gamma_{\phi\to e^+e^-}=1.27$~keV. This way the photon and the meson always use the same quark mass (Table~\ref{tab:bg}). The fit is good, with $\chi^2=4.5$ for MZ and $4.6$ for STU over the eight points, and $\Delta\chi^2=1$ gives $m_s=0.365^{+0.040}_{-0.042}$~GeV for both. We determine the KMW value in the same way, using the phase convention of Eq.~(\ref{eq:dipoleamp}).

\begin{figure}
    \centering
    \includegraphics[width=0.7\linewidth]{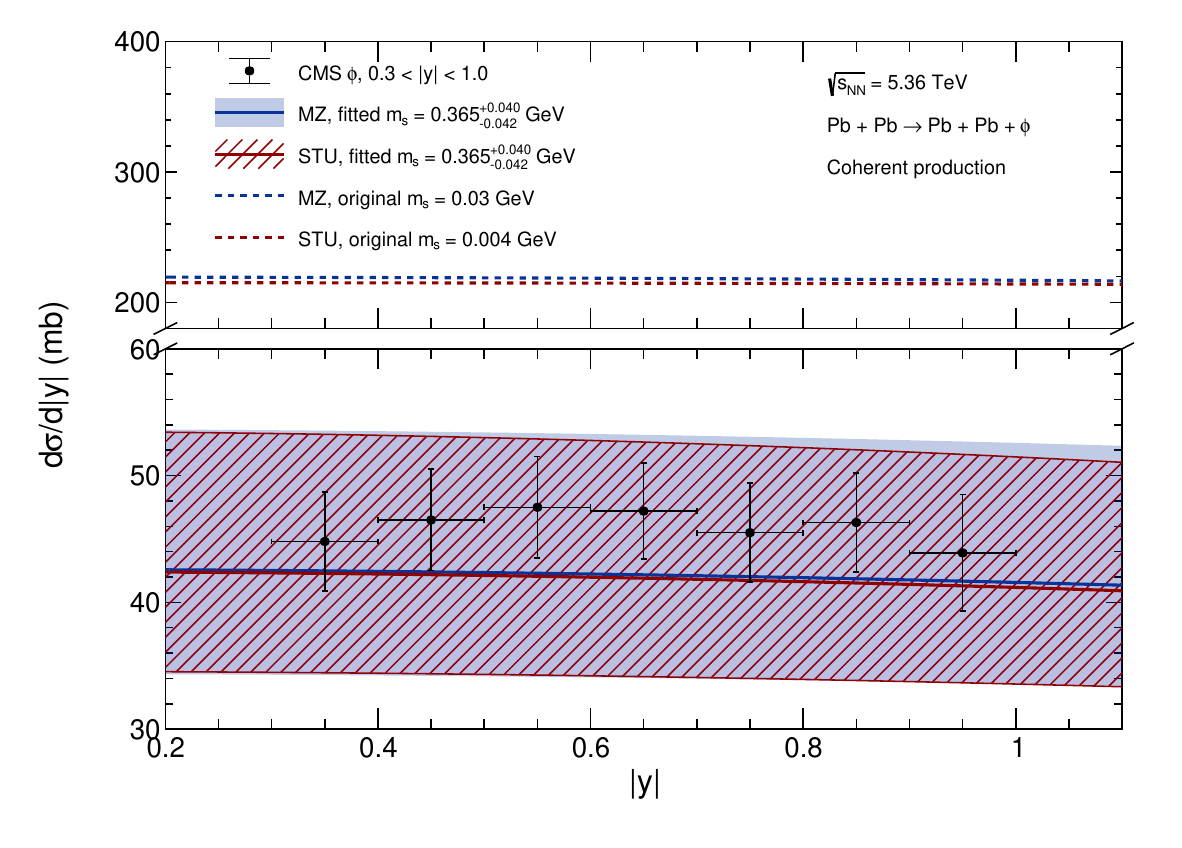}
    \caption{Comparison between \sartre\ and CMS data \protect\cite{CMS:2025lsm} for exclusive $\phi$ production for the default strange quark masses as well as the fitted effective mass in photoproduction.}
    \label{fig:phi}
\end{figure}

We show the resulting \sartre\ simulations in Fig.~\ref{fig:phi}, where we see that with the effective mass of $m_s=0.365$ GeV \sartre\ describes the data from CMS \cite{CMS:2025lsm} at $\sqrt{s_{NN}}=5.36~{\rm TeV}$ very well, while the light-quark masses from the inclusive fits give a cross section about a factor of 5 too large.

For the $\phi$ in Pb, the dipole amplitude is close to the black-disc limit, $N\simeq1$, for the dipole sizes selected by the wave-function overlap. The MZ and STU amplitudes are then practically identical, and since the fitted strange-quark masses also agree, the two curves with the fitted mass coincide. With the light-quark masses of the inclusive fits the overlaps differ, which gives the small difference between the two upper curves in Fig.~\ref{fig:phi}. The agreement with CMS therefore tests mainly the nuclear geometry and the normalisation of the $\phi$ wave function, and less the small-$x$ gluon density.

\section{Conclusions and Outlook}
\label{sec:conclusions}

We have extended the treatment of ultra-peripheral collisions in \sartre beyond the factorised equivalent-photon approximation. The amplitude is now a sum of two terms, one for each beam emitting the photon. Each term is built from the impact-parameter dependent photon field of one beam and the bSat dipole amplitude of the other. This brings in the transverse momentum of the photon and, for identical beams, the interference between the two terms. The same algorithm is used for Pb+Pb, Au+Au, p+Pb and p+p collisions, with the beam species determining the photon field, the dipole amplitude, the integration range and the ultra-peripheral condition. Since the calculation reduces to one-dimensional lookup tables, event generation is fast once the tables are made.

Compared with the factorised calculation, the interference lowers the coherent $p_T^2$ spectrum at the smallest $p_T^2$ by up to a factor of two. This also holds at forward rapidity, where the contribution with the harder photon is small in ${\rm d}\sigma/{\rm d}y$ but has the larger photon--nucleus amplitude. The photon transverse momentum smears out the diffractive minima, and around
the second one the new spectrum is two to three times higher than the
factorised one.

Without any tuning to UPC data, the calculation agrees near midrapidity with the ATLAS data at $5.36$~TeV and the ATLAS extrapolation to $5.02$~TeV, and at larger rapidities with the CMS, ALICE and LHCb data, while it lies 35--75\% and 15--50\% above the ALICE midrapidity cross sections at $2.76$ and $5.02$~TeV. It reproduces the shape of the LHCb $p_T^2$ spectrum at $5.02$~TeV, including the diffractive minimum. Beyond $\xpom=0.01$ the dipole amplitude is extrapolated, and at the most forward rapidities the dominant contribution needs $\xpom$ beyond the table range and is missing. The calculation therefore falls below the data there.

Of the inputs that HERA does not fix, the ultra-peripheral condition and the charm-quark mass mainly change the normalisation, while a larger nuclear radius moves the coherent peak to smaller $p_T$ and leaves ${\rm d}\sigma/{\rm d}y$ almost unchanged.

For Au+Au at $200$~GeV the dipole amplitude has to be extrapolated to $\xpom\approx0.015$ already at midrapidity. With the forward-neutron requirement, the coherent contribution agrees with PHENIX, and adding incoherent production, which PHENIX does not separate, keeps the calculation within $1.5\sigma$ of the measurement. Compared with STAR, the calculation describes the incoherent spectrum without any normalisation, while the normalised coherent spectrum falls like the data but has a shallower first diffractive minimum. In p+Pb collisions the calculation describes the ALICE data, and in p+p collisions it stays within about 10\% of the LHCb data at 7 and 13~TeV with the MZ parameters, while STU lies 15--25\% lower. The main limitation of the calculation is the dipole amplitude at $\xpom>0.01$, which HERA does not constrain. Results in that region, which covers forward rapidities at the LHC and most of the RHIC kinematics, should be regarded as indicative.

For $\phi$ production, which has no hard scale in photoproduction, we keep the dipole parameters fixed and refit the strange-quark mass to HERA $\phi$ photoproduction data, which gives $m_s=0.365^{+0.040}_{-0.042}$~GeV for both the MZ and STU parameter sets. With this effective mass, \sartre\ describes the coherent $\phi$ cross section measured by CMS in Pb+Pb collisions at $5.36$~TeV very well, whereas the light-quark masses from the inclusive fits overestimate it by a factor of about five.

The practical value of this work is having this calculation inside an event generator. Experiments can produce completely exclusive events, with the photon transverse momentum and the interference already included, and they can apply their own acceptance and cuts immediately, without having to compare with integrated predictions. This is most important at the lowest $p_T$ where the shape of the coherent peak is altered and acceptance corrections are most difficult. The same code handles Pb+Pb, Au+Au, p+Pb and p+p collisions with one dipole model, which is also the model used in \sartre for e+p and e+A collisions. UPC
measurements at the LHC and RHIC and future measurements at the EIC can therefore be described within a single framework.

In future work we plan to simulate the forward-neutron classes (0n0n, 0nXn and XnXn) for all the UPC processes in this paper. The amplitude $\mathcal{M}^j$ keeps the polarisation index of the photon. Summing $|\mathcal{M}^j|^2$ over $j$ gives the unpolarised cross section, but the same amplitudes also determine the azimuthal modulation of the decay products from linearly polarised photons observed by STAR~\cite{STAR:tomography}, which we also plan to include.

\section*{Acknowledgments}
We are grateful to Heikki M\"{a}ntysaari, Farid Salazar and Bj\"{o}rn Schenke for valuable discussions. The work of Vaidehi Nattoja is supported by the Department of Science and Technology, India, under DST/INSPIRE Fellowship 2021/IF210380. Tobias Toll was supported by the Anusandhan National Research Foundation (ANRF), Department of Science and Technology, Government of India [grant number CRG/2022/002507]. The authors thank IIT Delhi and its Department of Physics.

\section*{References}

\raggedbottom

\bibliographystyle{unsrturl}
\bibliography{ref}

\end{document}